%% file: myMain_final.tex
\documentclass[pdflatex,sn-mathphys-num]{sn-jnl}

\usepackage{graphicx}%
\usepackage{multirow}%
\usepackage{amsmath,amssymb,amsfonts}%
\usepackage{amsthm}%
\usepackage{mathrsfs}%
\usepackage[title]{appendix}%
\usepackage{xcolor}%
\usepackage{textcomp}%
\usepackage{manyfoot}%
\usepackage{booktabs}%
\usepackage{algorithm}%
\usepackage{algorithmicx}%
\usepackage{algpseudocode}%
\usepackage{listings}%
\usepackage{tabularx}
\usepackage{ragged2e}
\usepackage{makecell}
\usepackage{float}
\usepackage{array}
\usepackage{longtable}
\usepackage{booktabs}

\usepackage{myPreamble}    

\theoremstyle{thmstyleone}%
\theoremstyle{thmstyletwo}%

\theoremstyle{thmstylethree}%

\begin{document}
\title[Article Title]{Integrated Quantum Key Distribution: Devices to Networks}

\author[1,3]{\fnm{Yanni} \sur{Ou}}\email{yanni.ou@bupt.edu.cn}  
\equalcont{These authors contributed equally to this work.}
\author[2]{\fnm{Xin} \sur{Hua}}\email{huaxin@noeic.com}  
\equalcont{These authors contributed equally to this work.}

\author[1,3]{\fnm{Shang} \sur{Gao}}\email{gs@bupt.edu.cn} 
\author[2]{\fnm{Xu} \sur{Yan}}\email{yanxu@noeic.com} 
\author[1,3]{\fnm{Qianhui} \sur{Guo}}\email{gqh@bupt.edu.cn} 
\author[1,3]{\fnm{Xun} \sur{Zhu}}\email{junexun@bupt.edu.cn} 
\author[2]{\fnm{Yanxin} \sur{Han}}\email{hanyanxin@noeic.com} 
\author[1,3]{\fnm{Zhikai} \sur{Lu}}\email{lzk2020@bupt.edu.cn} 
\author[1,3]{\fnm{Kai} \sur{Jin}}\email{jinkai@bupt.edu.cn} 

\author*[2]{\fnm{Xi} \sur{Xiao}}\email{xiaoxi@noeic.com} 
\author*[1,3]{\fnm{Kun} \sur{Xu}}\email{xukun@bupt.edu.cn} 



\affil*[1]{\orgdiv{State Key Laboratory of Information Photonics and
Optical Communications, the Department of Electronic Engineering}, \orgname{Beijing
University of Posts and Telecommunications}, \orgaddress{\city{Beijing}, \postcode{100876}, \country{China}}}

\affil[2]{\orgdiv{National Information Optoelectronics Innovation Center (NOEIC)}, \orgname{China Information and Communication Technologies Group Corporation (CICT)}, \orgaddress{\city{Wuhan}, \postcode{430074}, \country{China}}}

\affil*[3]{\orgdiv{Beijing Key Laboratory of Optical Quantum Information Network}, \orgname{Beijing University of Posts and Telecommunications}, \orgaddress{\city{Beijing}, \postcode{100876}, \country{China}}}


\abstract{\input{my0_Abstract}}




\maketitle

\section{Introduction}\label{sec-1}
\input{my1_Introduction}

\section{Integrated QKD Evolution}\label{sec-2}
\input{my2_Integrated_QKD_Evolution}

\subsection{Integrated DV-QKD}\label{subsec-2.1}
\input{my2.1_Integrated_DV-QKD}

\subsection{Integrated High-Dimensional DV-QKD}\label{subsec-2.2}
\input{my2.1.2_High-D_DV-QKD}

\subsection{Integrated CV-QKD}\label{subsec-2.3}
\input{my2.2_Integrated_CV-QKD}

\subsection{Comparative Analysis of Integrated DV- and CV-QKD}\label{subsec-2.4}
\input{my2.3_Comparative_Analysis_of_Integrated_DV-_and_CV_-_QKD}

\subsection{Material Platforms for QKD Integration}\label{subsec-2.5}
\input{my2.4_Material_platforms_for_QKD_integration}

\subsection{\textcolor{black}{Practical Security of Integrated QKD Systems}}\label{subsec-2.6}
\input{my2.5_Practical_Security_of_Integrated_QKD_Systems}

\subsection{\textcolor{black}{Transition from chip-level QKD demonstration to field-deployable QKD terminal}}\label{subsec-2.7}

\input{my2.6_Transition_from_chip-level_QKD_demonstration_to_field-deployable_QKD_terminal}

\section{Physical-Layer Incorporation of QKD in Optical Networks}\label{sec-3}
\input{my3_QKD_in_Network-PHY}

\subsection{Point-to-Point Integrated-QKD Field-Trial in Optical Networks}\label{subsec-3.1}
\input{my3.0_QKD_Field-Trial}

\subsection{QKD in Optical Core and Metro Networks}\label{subsec-3.1}
\input{my3.1_QKD_in_Core}

\input{my3.1_QKD_in_Metro}

\subsection{QKD in Optical Access Networks}\label{subsec-3.2}
\input{my3.2_QKD_in_PON}

\section{Control-Layer Incorporation of QKD in Optical Networks}\label{sec-4}
\input{my4.1.1_SDN_Control_of_QKD_Nodes}

\section{Discussion and Conclusion}\label{sec-5}
\input{my5_Discussion_and_Conclusion}


\bmhead{Acknowledgments}
Y.Ou acknowledges the support from Fundamental Research Funds for the Central Universities (Grant No. IPOC2026ZR03).  X.Hua acknowledges the support from the Department of Science and Technology of Hubei province (Grant No. 2024BAB005). 

\bibliography{myRef/myReferences,myRef/1Intro,myRef/2.1Two-dimensional_QKD,myRef/2.2High-dimensional_QKD,myRef/2.3Material_Platforms,myRef/2.5Security,myRef/3.1Core,myRef/3.1Metro,myRef/3.2PON-DS,myRef/3.2PON-US,myRef/4.1SDN-Control,myRef/4.2Opt-of-QKD-ON}


\end{document}

%% file: my0_Abstract.tex

Quantum key distribution (QKD) is widely recognized as a foundational technology for future quantum-secure communications systems and networks. Though substantial progress has been achieved in QKD protocols, system implementations and field demonstrations, the practical realization of large-scale QKD networks still requires solutions that are compact, scalable, manufacturable, and compatible with existing optical communication infrastructure. Integrated photonics provide a compelling technological pathway toward these objectives by enabling the miniaturization,
functional consolidation, and mass production of quantum communication hardware components. In recent years, advances in photonic integration have expanded QKD research from chip-level quantum-state preparation and measurement toward packaged systems, field-deployed transmission experiments, and network-level demonstrations. Meanwhile, the growing diversity of QKD protocols and photonic integration material platforms has led to a rapid evolving technological landscape, in which different approaches exhibit distinct capabilities, limitations,
and deployment suitability. This review provides a comprehensive overview of integrated QKD technologies from device-, system-, and network-level perspectives. We first survey representative implementations across major QKD protocol families and photonic integration platforms, and then analyze the trade-offs among different material platforms. We further review recent advances in quantum-classical coexistence over practical optical networks. Particular attention is paid to the transition from standalone QKD devices toward network-oriented quantum communication infrastructures, including transmission-system deployment, multi-user interconnection, and network control-plane orchestration. We conclude by discussing the key technical challenges and emerging research opportunities that will shape the next stage of integrated QKD development, outlining a pathway toward scalable, interoperable, reconfigurable and compatible quantum-secure optical communication networks.

%% file: my1_Introduction.tex

Quantum key distribution (QKD) is one of the most mature applications of quantum information science, enabling two distant parties to establish secret keys with security rooted in the laws of quantum mechanics rather than computational assumptions \cite{gisin2002quantum,xu2020secure}. Since the proposal of BB84 in 1984 \cite{bennett1984quantum}, \textcolor{black}{QKD has evolved into two principal categories: discrete-variable (DV) protocols, and continuous-variable (CV) protocols based on optical-field quadrature measurements \cite{grosshans2002continuous}. Complementary architectures and security frameworks have also emerged, notably measurement-device-independent (MDI) QKD, which removes detector-side-channel vulnerabilities, and twin-field (TF) QKD, which improves the rate–distance scaling through single-photon interference at an untrusted intermediate node \cite{lo2012measurement,lucamarini2018overcoming}. These advances have substantially improved the transmission distance, secret-key rate, implementation security, and practical deployability of QKD \cite{pirandola2020advances}.} Large-scale field trials and quantum networks have further demonstrated its compatibility with existing communication infrastructures \cite{peev_secoqc_2009,chen2021integrated}.

Despite these achievements, the widespread deployment of QKD remains constrained by the size, cost, power consumption, and complexity of conventional systems assembled from discrete optical components. Practical QKD implementations require a variety of photonic functionalities, including light generation, state preparation, modulation, interference, filtering, and detection, which traditionally occupy substantial physical space and demand careful stabilization. These challenges have motivated the adoption of photonic integration technologies capable of reducing system footprint while improving stability, manufacturability, and scalability \cite{wang2020integrated,elshaari2020hybrid}. \textcolor{black}{The same photonic building blocks can also support related multiparty quantum communication tasks, including quantum secret sharing, conference key agreement, and quantum digital signatures \cite{xiao2025experimental,fu2015long,du2025experimental,lu2025repeater,yin2023experimental,du2025chip}. Integrated photonic networks have further been used to investigate quantum Byzantine agreement \cite{jing2024experimental}. These applications have distinct protocol and security requirements, but illustrate how advances in QKD-oriented devices may contribute to a broader quantum communication infrastructure.}

Over the past two decades, integrated photonics has fundamentally transformed the landscape of QKD. Early demonstrations focused on integrating individual functionalities such as interferometric circuits and quantum-state encoders onto planar lightwave circuits and semiconductor platforms \cite{bonfrate2001asymmetric,Ma:16}. The emergence of silicon photonics subsequently enabled compact and complementary metal–oxide–semiconductor (CMOS)-compatible QKD transmitters and receivers, leading to increasingly sophisticated chip-scale implementations \cite{sibson2017integrated}. Recent progress has extended beyond standalone devices toward heterogeneous integration, fully packaged systems, field-deployed demonstrations, and the coexistence of quantum and classical communications on shared optical infrastructures \cite{PhysRevX.8.021009,paraiso2021photonic,dolphin2023npj,hua2026coexistence}. \textcolor{black}{These advances motivate the progression from integrated QKD components and circuits toward packaged systems capable of operating in optical networks.}

\textcolor{black}{In this review, integrated QKD refers specifically to QKD implementations that employ photonic integrated circuits (PICs) for one or more quantum-optical functions. We distinguish component-level integration, in which an individual function is realized on chip, from circuit-level integration of multiple functions in a transmitter, receiver, or relay. Packaging a PIC with optical and electrical interfaces constitutes module-level integration; combining such modules with the electronics, control, and post-processing needed for key generation constitutes system-level integration. We use incorporation into optical networks in a separate sense: the transmission of QKD signals alongside classical traffic and the integration of QKD resources into network architectures and control planes. Because demonstrations combining PIC-based QKD with these network functions remain limited, Sections~\ref{sec-3} and \ref{sec-4} also discuss selected studies using non-PIC QKD equipment. These studies illustrate deployment requirements and architectural constraints, including coexistence, switching, resource allocation, and key management, that future PIC-based QKD systems must address; they are identified as network demonstrations rather than demonstrations of photonic-integrated QKD.}

\begin{figure}[!b]
\centering
\includegraphics[width=0.99\textwidth]{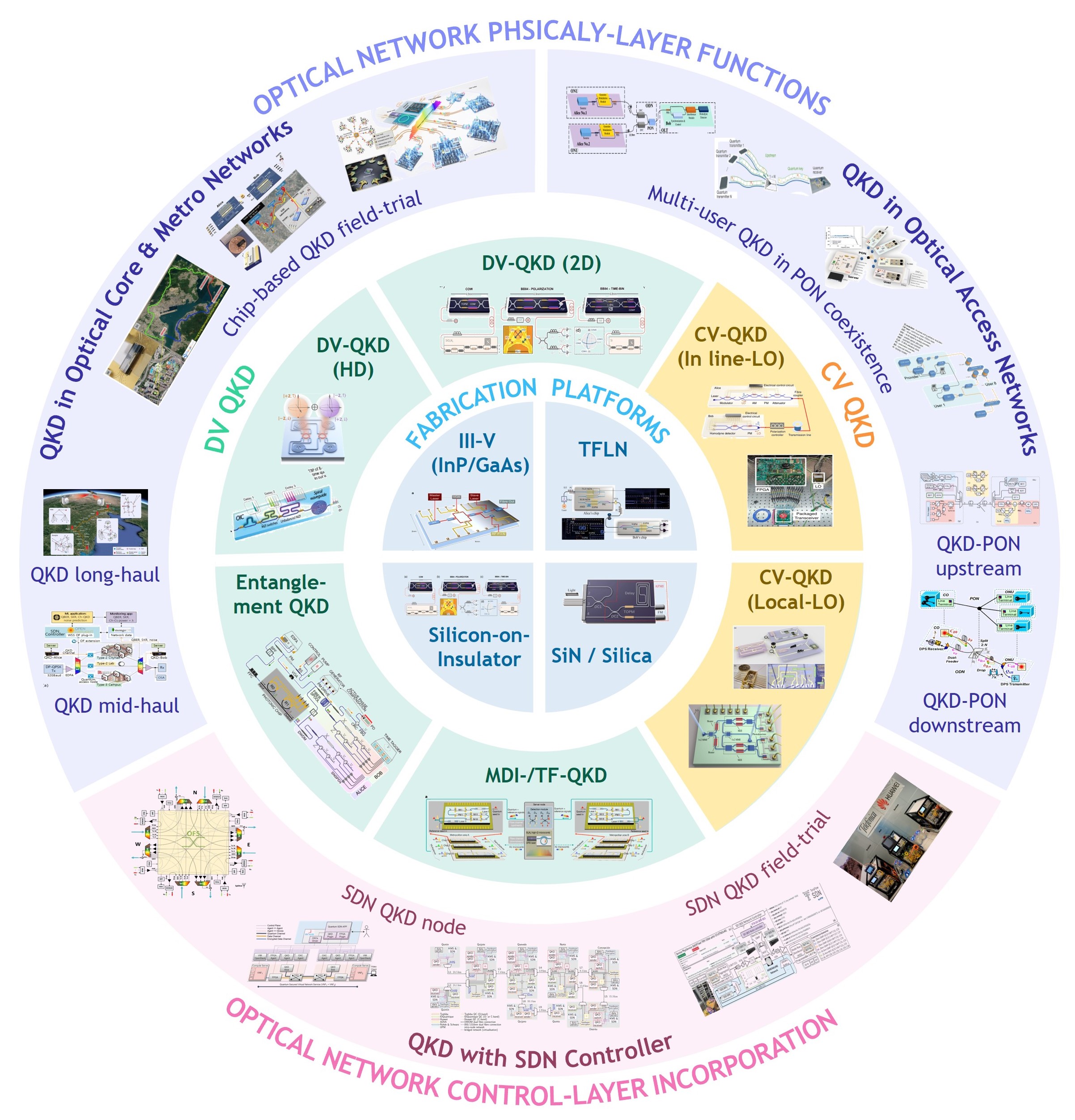}
\caption{Summary of different QKD technologies, fabrication platforms and their system and network incorporation. The QKD technologies are divided into 2 main categories of DV- and CV-QKD. The QKD fabrication platforms are included 4 main categories based on different materials. The incorporation of different QKD technologies into networks are divided into 2 main categories based on the general network architecture of physical-layer and control-layer of optical networks.}
\label{fig:OutlinePic}
\end{figure}

In parallel, the diversity of QKD protocols and photonic platforms has created a rich technological landscape. DV-QKD and CV-QKD impose distinct requirements on photonic hardware, while material platforms such as silicon, silicon nitride (SiN), indium phosphide (InP), thin-film lithium niobate (TFLN), and heterogeneous integration each offer unique advantages and trade-offs in terms of modulation efficiency, optical loss, integration density, and detector compatibility. Understanding these differences is essential for identifying suitable architectures for future large-scale quantum-secure networks.

Meanwhile, with continued advances in QKD integration technologies and system performance, incorporating integrated QKD into existing optical communication networks has become a major application-oriented research direction for enhancing network security in the quantum era. Rather than deploying QKD as an isolated security infrastructure or a dedicated network, practical QKD evolution increasingly requires convergence with mainstream optical networks across multiple levels, including device implementation, transmission-system compatibility, network architecture, and control-plane orchestration. This transition raises a series of open challenges to be addressed to enable scalable, cost-effective, and network-compatible quantum-secure communications.

At the device level, although photonic integration has improved the compactness, scalability, and manufacturability of QKD components, chip-based QKD has not yet fully matured into product-level modules. Nevertheless, in recent years, chip-based QKD systems have been validated in realistic optical-network transmission scenarios \cite{PhysRevX.8.021009,heo2025chip,Wang2026HongKQ}. Their field-transmission performance provides valuable feedback for the technical refinement of equipment-level packaging, productization pathways, and compatibility with conventional optical-communication hardware form factors. At the transmission and system levels, the coexistence of QKD channels with dynamic classical optical traffic over shared fiber infrastructures has been gradually explored \cite{vokic_differential_2020}, and is now progressing towards validation under more practical noise and crosstalk conditions induced by full-power, multi-channel, and reconfigurable classical optical signals \cite{ou2018FieldTrialMachine,wang_integration_2025,wang_seamless_2026}. Moreover, beyond single-user-pair transmission, the performance of multi-user QKD systems enabled by time-division multiplexing, wavelength-division multiplexing, and other resource-sharing mechanisms is also under investigation \cite{Pan_QAN_2025,xu_integrated_2024,huang_experimental_2020}. At the network-architecture level, to meet scalable QKD networking requirements, multi-vendor and multi-technology QKD studies have been conducted \cite{peev_secoqc_2009,sasaki_field_2011}, together with investigations of optical switching, routing, and topology-specific optimization for ring, star, and point-to-multipoint access architectures \cite{brunner_demonstration_2023}. At the control and management level, the introduction of QKD further demands the joint optimization of quantum and classical wavelength/spectrum resources, network-wide QKD monitoring, dynamic QKD path provisioning, key-resource scheduling, and coordination between QKD transmission and classical service encryption, as demonstrated in \cite{aguado2019EngineeringSoftwareDefined,lopez2020DemonstrationSoftware,moreolo2024ContinuousVariableQuantum,martin2024MadQCIHeterogeneous}. Further investigation of these challenges is essential for transforming QKD from a standalone secure-communication technology into a practical, network-compatible security capability for future optical communication infrastructures.

In this review, we provide a comprehensive overview of integrated QKD from devices to networks, as summarized in Fig. \ref{fig:OutlinePic}. We begin at the hardware-level by tracing the evolution of integrated QKD and reviewing representative implementations of both DV-QKD and CV-QKD devices with multiple approaches across different photonic platforms, as indicated in Section \ref{sec-2}. We then compare the strengths and limitations of major material systems for quantum-state encoding and decoding, highlighting their suitability for different QKD architectures, \textcolor{black}{and discuss practical security issues associated with integrated devices, as well as packaging and electronic requirements for deployable QKD terminals.} Moving from devices to network transmission, \textcolor{black}{we discuss field demonstrations employing PIC-based QKD where available, alongside selected non-PIC studies that establish requirements for physical-layer coexistence and deployment in optical networks, as shown in Section~\ref{sec-3}.} We further examine control-layer incorporation of QKD into optical networks in Section \ref{sec-4}, with particular attention to SDN-enabled abstraction, monitoring, orchestration, and joint optimization of QKD and classical optical resources. Finally, Section~\ref{sec-5} identifies main challenges and future directions toward scalable, cost-effective, and network-compatible quantum-secure optical communication systems, and concludes the paper.

%% file: my2_Integrated_QKD_Evolution.tex
QKD has progressed from early demonstrations of individual photonic components to sophisticated chip-scale systems capable of real-world deployment. Early efforts established the feasibility of integrating essential QKD functionalities, such as interferometric circuits and electro-optic modulators, onto photonic platforms \cite{bonfrate2001asymmetric,Ma:16}. The subsequent emergence of silicon photonics enabled compact and scalable transmitters with CMOS-compatible fabrication, leading to fully integrated state preparation and encoding modules for practical QKD protocols \cite{sibson2017integrated}. Continued advances in photonic integration, packaging, and system engineering further expanded integration to receiver-side functionalities and field-deployable systems operating over metropolitan-scale networks \cite{PhysRevX.8.021009,paraiso2021photonic,dolphin2023npj}. More recently, research has explored heterogeneous integration, novel transmitter–receiver architectures, multidimensional quantum-state encoding, and seamless coexistence with classical communication channels \cite{avesani2021full,dolphin2023npj,hua2026coexistence}. Collectively, these developments have established integrated photonics as a key enabling technology for scalable, manufacturable, and cost-effective quantum-secure communication systems.

%% file: my2.1_Integrated_DV-QKD.tex
\begin{figure}[h]
\centering
\includegraphics[width=0.99\textwidth]{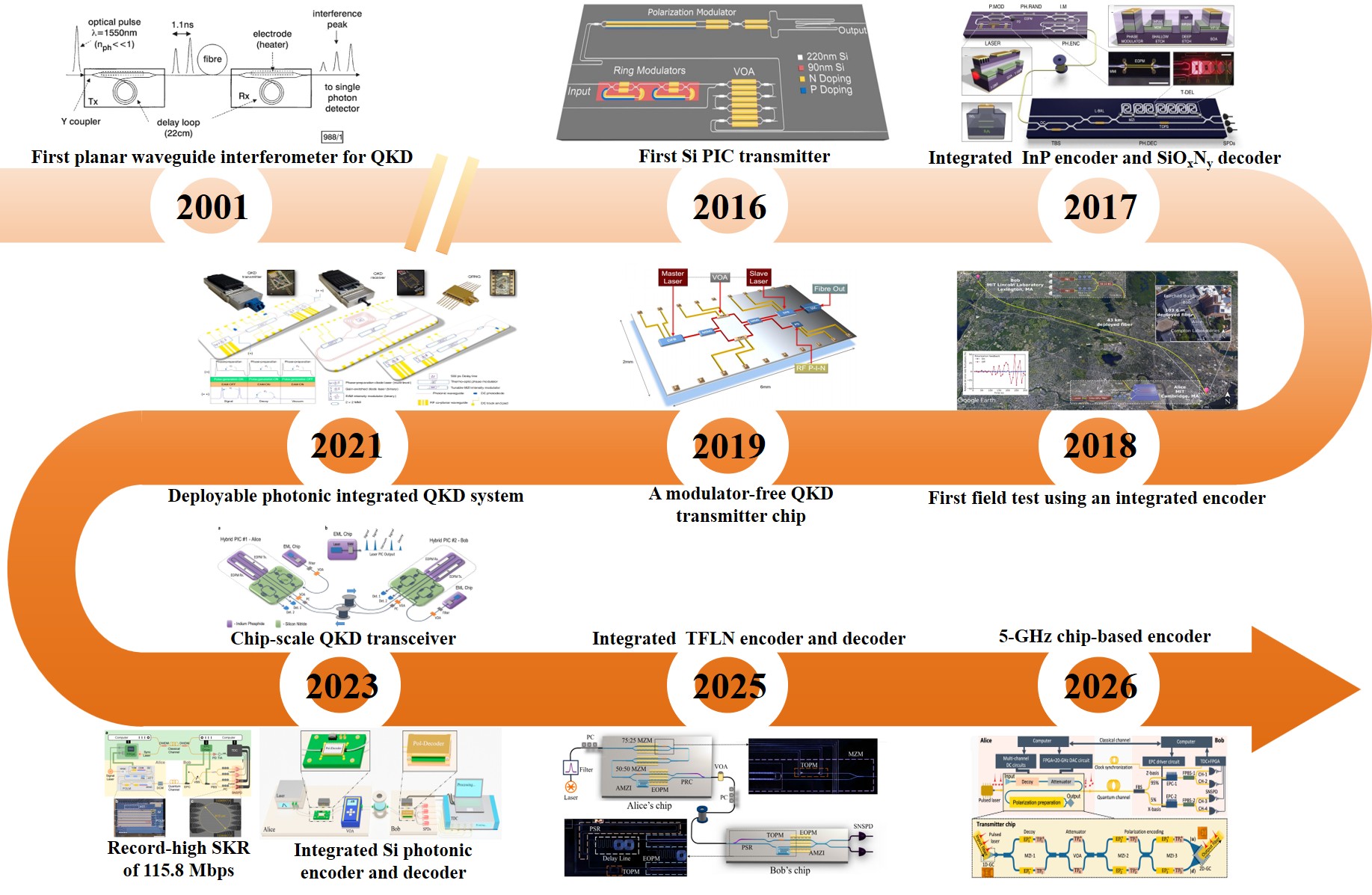}
\caption{Selected milestones in integrated DV-QKD, spanning early waveguide-based demonstrations and chip-scale transmitters~\cite{bonfrate2001asymmetric,Ma:16,NC_2017}, field-deployable and fully packaged systems~\cite{PhysRevX.8.021009,paraiso2021photonic,dolphin2023npj}, and recent advances including novel encoding architectures~\cite{paraiso2019modulator}, record-high secure key rates~\cite{li2023high}, silicon-integrated encoder–decoder systems~\cite{Wei:23}, thin-film lithium niobate platforms~\cite{Lin:25}, and high-speed silicon implementations~\cite{zhang20265}.}\label{fig_DV}
\end{figure}

DV-QKD encodes information into discrete physical degrees of freedom of single photons or weak coherent pulses, including polarization, time-bin, phase, and path. Information is carried by quantum states defined within these degrees of freedom, which can be prepared in well-defined basis states or their coherent superpositions. Exploiting these intrinsically quantum properties of light, DV-QKD enables information-theoretically secure key distribution based on the fundamental laws of quantum mechanics. Owing to its rigorous security framework, and mature protocol ecosystem, DV-QKD remains the most extensively studied and commercially deployed QKD paradigm. Recent advances in integrated photonics have driven the evolution of DV-QKD from discrete-component laboratory demonstrations to compact, high-performance, and field-deployable systems. Fig.~\ref{fig_DV} highlights representative milestones in the evolution of integrated DV-QKD, while Table~\ref{lab_DV} summarizes key demonstrations and their performance metrics across different photonic platforms, encoding schemes, and levels of integration.

\footnotesize
\setlength{\tabcolsep}{2pt}

\newcolumntype{M}[1]{>{\RaggedRight\arraybackslash}m{#1}}

\begin{longtable}{@{}
M{1.6cm}
M{1.5cm}
M{1.5cm}
M{1.0cm}
M{1.3cm}
M{1.2cm}
M{1.3cm}
M{1.4cm}
}

\caption{Performance summary of representative integrated DV-QKD systems.}
\label{lab_DV}\\

\toprule

\shortstack[t]{\textbf{Year Ref.}} &
\shortstack[t]{\textbf{Encoder}} &
\shortstack[t]{\textbf{Decoder}} &
\shortstack[t]{\textbf{Protocol}} &
\shortstack[t]{\textbf{On-chip}\\\textbf{Source}} &
\shortstack[t]{\textbf{Clock}\\\textbf{Rate}\\\textbf{(GHz)}} &
\shortstack[t]{\textbf{Distance}\\\textbf{/Loss}} &
\shortstack[t]{\textbf{SKR}\\\textbf{(kbps)}} \\
\midrule
\endfirsthead

\multicolumn{8}{c}
{\tablename\ \thetable\ (continued)}\\

\toprule

\shortstack[t]{\textbf{Year Ref.}} &
\shortstack[t]{\textbf{Encoder}} &
\shortstack[t]{\textbf{Decoder}} &
\shortstack[t]{\textbf{Protocol}} &
\shortstack[t]{\textbf{On-chip}\\\textbf{Source}} &
\shortstack[t]{\textbf{Clock}\\\textbf{Rate}\\\textbf{(GHz)}} &
\shortstack[t]{\textbf{Distance}\\\textbf{/Loss}} &
\shortstack[t]{\textbf{SKR}\\\textbf{(kbps)}} \\
\midrule
\endhead

\midrule
\multicolumn{8}{r}{Continued on next page}\\
\endfoot

\bottomrule
\endlastfoot

2004 \cite{Honjo:04} & $-$ & SiO$_2$ & DPS & $-$ & 1 & 20~km & 3.08 \\
\midrule
2005 \cite{Takesue_2005} & $-$ & SiO$_2$ & DPS & $-$ & 1 & 105~km & 0.21 \\
\midrule
2008 \cite{Tanaka:08} & SiO$_2$ & SiO$_2$ & BB84 & $-$ & 0.625 & 97~km & 0.82 \\
\midrule
2016 \cite{Ma:16} & Si & $-$ & BB84 & $-$ & 0.01 & 5~km & 0.95 \\
\midrule
2017 \cite{sibson2017integrated} & Si & SiO$_x$N$_y$ & COW & $-$ & 1.72 & 20~km & 916 \\
  & Si & $-$ & BB84 & $-$ & 1 & 20~km & 329 \\
\midrule
2017 \cite{NC_2017} & InP & SiO$_x$N$_y$ & BB84 & \checkmark & 0.56 & 20~km & 345 \\
 & & & COW & & 0.86 & 20~km & 311 \\
 & & & DPS & & 1.72 & 20~km & 565 \\
\midrule
2017 \cite{cai2017silicon} & Si & Si & BB84 & $-$ & 10 & 127~km & $-$ \\
\midrule
2018 \cite{choe2018silica} & $-$ & SiO$_2$ & BB84 & $-$ & 0.1 & 2~m & 415 \\
\midrule
2018 \cite{PhysRevX.8.021009} & Si & $-$ & BB84 & $-$ & 0.625 & 16.4~dB & 157 \\
\midrule
2019 \cite{paraiso2019modulator} & InP & Si & BB84 & \checkmark & 2 & 20~dB & 270 \\
 & & & DPS & & 2 & 20~dB & 400 \\
\midrule
2019 \cite{Geng:19} & Si & Si & BB84 & $-$ & 0.1 & 20~km & 85.7 \\
\midrule
2020 \cite{dai2020pass} & Si & Si & COW & $-$ & 1.27 & 20~km & 792 \\
  & Si & Si & DPS & $-$ & 2.54 & 20~km & 940 \\
\midrule
2020 \cite{Kong:20} & $-$ & Si & BB84 & $-$ & 0.01 & 20~km & 13.68 \\
\midrule
2021 \cite{beutel2021detector}$^{\dagger}$ & $-$ & Si$_3$N$_4$ & BB84 & $-$ & 2.6 & 2.5~dB & $2.50\times10^{3}$ \\
\midrule
2021 \cite{avesani2021full} & Si & $-$ & BB84 & $-$ & 0.05 & 145~m & 30 \\
\midrule
2021 \cite{DeMarco:21} & $-$ & SiO$_x$N$_y$ & BB84 & \checkmark & 2 & 14~dB & 500 \\
  &   &   & DPS &   & 2 & 14~dB & 400 \\
  &   &   & COW &   & 2 & 14~dB & $2.50\times10^{3}$ \\
\midrule
2021 \cite{paraiso2021photonic} & InP & SiO$_x$N$_y$ & BB84 & \checkmark & 1 & 50~km & 28 \\
\midrule
2022 \cite{JLT2022} & $-$ & Si & BB84 & $-$ & 2 & 20~km & 868 \\
\midrule
2022 \cite{zhu2022experimental} & Si & $-$ & BB84 & $-$ & 0.3125 & 40~dB & 0.296 \\
\midrule
2022 \cite{zhang2022polarization} & SiO$_2$ & SiO$_2$ & BB84 & $-$ & 1.25 & 42.7~dB & 4.9 \\
\midrule
2022 \cite{Beutel:22}$^{\dagger}$ & $-$ & Si$_3$N$_4$ & BB84 & $-$ & 3.35 & 10~dB & $1.22\times10^{4}$ \\
\midrule
2022 \cite{li2022quantum} & SiO$_2$/LiNbO$_3$ & $-$ & BB84 & $-$ & 0.15625 & 20~km & 10.041 \\
\midrule
2023 \cite{DU2023100039} & Si & Si & BB84 & $-$ & 0.05 & 100~km & 0.24 \\
\midrule
2023 \cite{li2023high} & Si & $-$ & BB84 & $-$ & 2.5 & 2.2~dB & $1.16\times10^{5}$ \\
\midrule
2023 \cite{Sax:23} & Si & SiO$_2$ & BB84 & $-$ & 2.5 & 39.5~dB & 9.4 \\
\midrule
2023 \cite{Wei:23} & Si & Si & BB84 & $-$ & 0.05 & 150~km & 0.866 \\
\midrule
2023 \cite{dolphin2023npj} & InP,Si$_3$N$_4$ & InP,Si$_3$N$_4$ & BB84 & \checkmark & 1 & 31.3~dB & 14.1 \\
\midrule
2024 \cite{luo2024silicon} & Si & $-$ & BB84 & $-$ & 2.5 & 100~km & $1.02\times10^{3}$ \\
\midrule
2025 \cite{PhysRevA.111.012608} & SiO$_2$ & SiO$_2$ & BB84 & $-$ & 0.625 & 18~dB & 1.85 \\
\midrule
2025 \cite{heo2025chip} & LiNbO$_3$ & LiNbO$_3$ & BB84 & $-$ & 0.01 & 32.16~km & 0.77 \\
\midrule
2025 \cite{Lin:25} & LiNbO$_3$ & LiNbO$_3$ & BB84 & $-$ & 2.5 & 4.1~dB & $1.10\times10^{4}$ \\
\midrule
2025 \cite{dolphin2025hybrid} & InP,Si$_3$N$_4$ & SiO$_2$ & BB84 & $-$ & 1 & 100~km & 15 \\
\midrule
2025 \cite{zhang2025multi} & SiO$_2$ & SiO$_2$ & BB84 & $-$ & 0.156 & 20~km & 80.46 \\
 & & & COW & & 0.156 & 20~km & 18.18 \\
\midrule
2026 \cite{zhang20265} & Si & $-$ & BB84 & $-$ & 5 & 200~km & 105 \\
\midrule
2026 \cite{han2026} & LiNbO$_3$ & $-$ & BB84 & $-$ & 2.5 & 100~km & $3.08\times10^{3}$ \\
\midrule
2026 \cite{honz2026monolithic} & SiGe & $-$ & BB84 & \checkmark & 0.1 & 45.9~km & 0.655 \\
\midrule
\textcolor{black}{2026} \cite{yang2026tfln}
  & TFLN
  & TFLN
  & BB84
  & $-$
  & 0.156
  & 10~km
  & 161 \\
\midrule
\textcolor{black}{2026} \cite{chen2026integrated}
  & Si
  & $-$
  & BB84
  & $-$
  & 3.33
  & 100~km
  & $2.82\times10^{3}$ \\
\end{longtable}

\footnotesize
\noindent
$^{\dagger}$ On-chip SNSPDs monolithically integrated with the decoding photonic circuit.
\normalsize

\begin{figure}[h]
\centering
\includegraphics[width=0.99\textwidth]{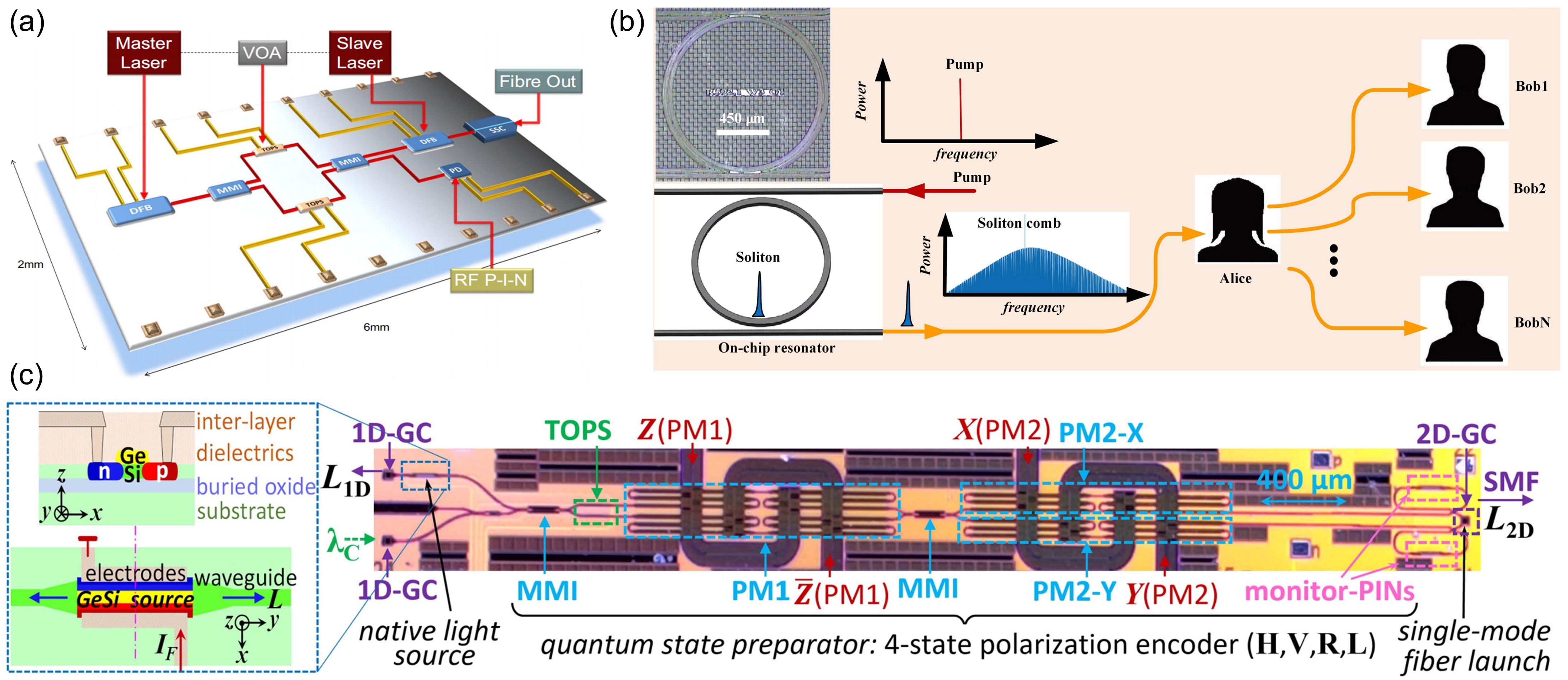}
\caption{ (a) Schematic of a modulator-free InP QKD transmitter employing direct laser intensity modulation for quantum-state preparation.~\cite{paraiso2019modulator} (b) Conceptual illustration of a dissipative Kerr soliton (DKS) comb-based QKD system for parallel wavelength-multiplexed quantum communication.~\cite{Wang2020DKS} (c) Monolithic all-silicon QKD transmitter integrating a SiGe light emitter and quantum-state encoder, including a schematic of the SiGe emitter structure.~\cite{honz2026monolithic}
 }\label{fig_On-chip_soucre}
\end{figure}

\paragraph{On-chip Light Source} 
A critical step toward fully \textcolor{black}{integrated photonic QKD transmitter} is the realization of on-chip light sources, which eliminates the need for bulky external lasers and enables compact, standalone transmitter modules. To date, the predominant approach has relied on monolithic or heterogeneous III--V integration, leveraging the intrinsic light-emission capability of InP-based materials. Paraïso \textit{et al.}~\cite{paraiso2019modulator} demonstrated an InP-based transmitter that eliminates the external intensity modulator by directly modulating the laser for quantum-state preparation, thereby reducing system complexity and footprint. \textcolor{black}{Using a CMOS-compatible process on a SOI wafer, Tavani \textit{et al.}~\cite{tavani2023fully} demonstrated the electrically driven erbium-doped silicon photonic nanodiode for few-photon emission at telecom wavelengths which suits arbitrary-statistic-tolerant QKD protocols.} More recently, Honz \textit{et al.}~\cite{honz2026monolithic} reported a monolithic SiGe QKD transmitter that co-integrates a germanium-on-silicon light emitter with a quantum-state encoder. This architecture removes the reliance on III--V gain materials while supporting broadband operation across 32 wavelength channels spanning the entire C-band, and was successfully validated over a 45.9~km field-deployed fiber link (see Fig. \ref{fig_On-chip_soucre}).

Beyond single-wavelength laser integration, microresonator-based optical frequency combs provide an attractive platform for wavelength-division-multiplexed (WDM) and multi-user QKD networks. By generating a large number of mutually phase-coherent carriers from a single on-chip pump laser, frequency combs can significantly reduce source complexity while enabling massively parallel quantum channels. Wang \textit{et al.}~\cite{Wang2020DKS} demonstrated a dissipative Kerr soliton (DKS) comb generated in a Si$_3$N$_4$ microresonator as a multi-wavelength QKD source, enabling proof-of-principle parallel WDM-QKD operation across multiple channels. Such comb-based sources are particularly promising for advanced protocols such as MDI-QKD and TF-QKD, where phase coherence among wavelength channels is a fundamental requirement.

\begin{figure}[h]
\centering
\includegraphics[width=0.99\textwidth]{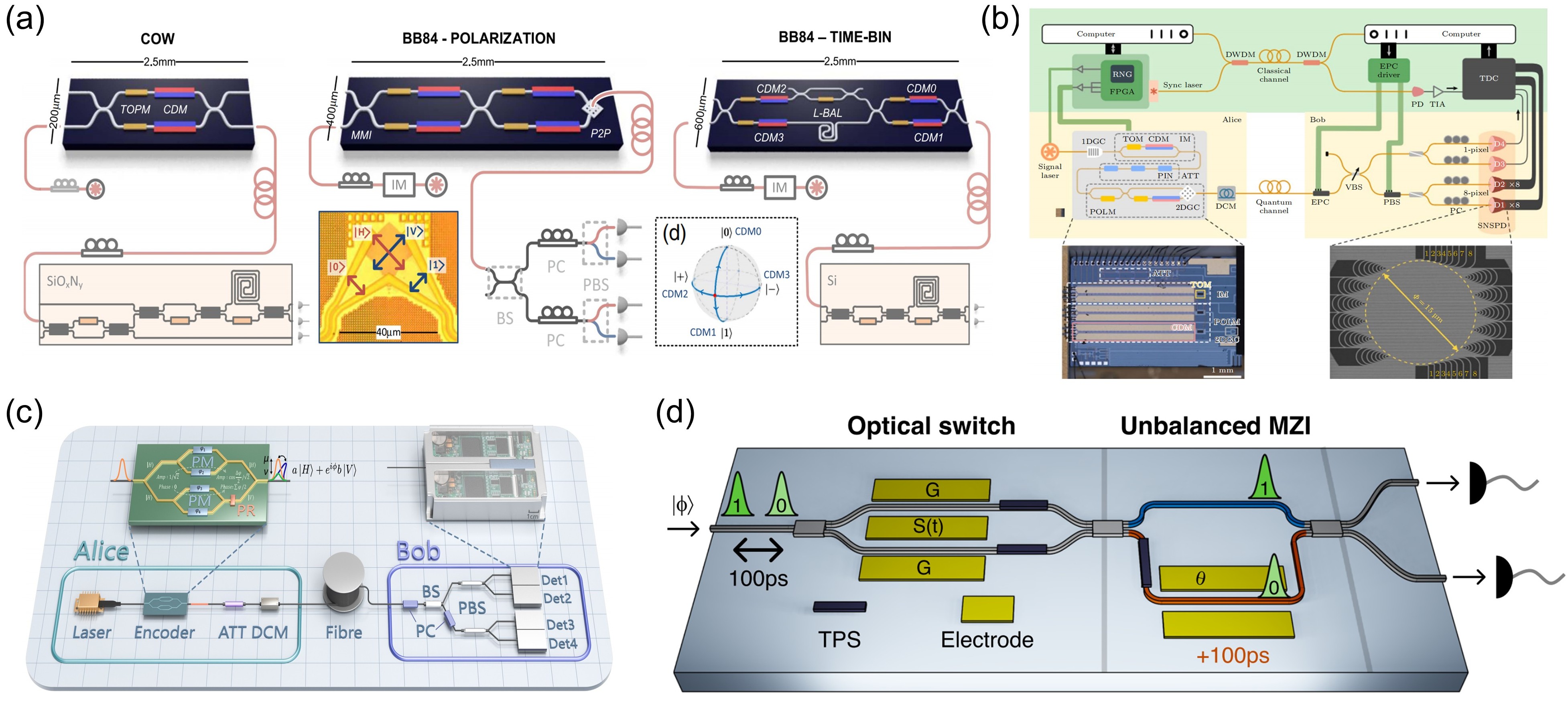}
\caption{(a) Integrated silicon-photonic transmitters supporting multiple QKD protocols, including COW, polarization-encoded BB84, and time-bin-encoded BB84.~\cite{sibson2017integrated} (b) Architecture of a high-speed QKD system employing a silicon-photonic transmitter.~\cite{li2023high} (c) QKD transmitter based on a dual-parallel lithium-niobate Mach--Zehnder modulator (DP-MZM) encoder.~\cite{han2026} (d) Schematic of a gigahertz-rate TFLN receiver for time-bin quantum communication.~\cite{bernardi2026gigahertz}
}\label{fig_On-chip_TX&RX}
\end{figure}

\paragraph{On-Chip Encoder}
Realizing high-speed and high-fidelity quantum-state encoding on a photonic chip is a key requirement for practical integrated QKD systems. An important milestone was reported by Ma \textit{et al.}~\cite{Ma:16}, who demonstrated the first active polarization-encoding QKD chip on a silicon-on-insulator (SOI) platform. By integrating polarization preparation, variable optical attenuation, and state control within a foundry-fabricated silicon photonic circuit, the work established the feasibility of silicon photonics as a scalable platform for quantum-state preparation.

Subsequently, Sibson \textit{et al.}~\cite{sibson2017integrated} demonstrated a reconfigurable silicon-photonic QKD encoder capable of supporting multiple protocols, including polarization-encoded BB84, time-bin based BB84, and coherent-one-way (COW), as shown in Fig.~\ref{fig_On-chip_TX&RX}(a). The chip employed a hybrid modulation architecture combining thermo-optic phase modulators (TOPMs) and carrier-depletion modulators (CDMs), where the TOPMs provided low-loss static phase biasing with a large tuning range, and the CDMs enabled high-speed state selection. Using this approach, the system operated at clock rates of 1~GHz for BB84 and 1.72~GHz for COW over 20~km of optical fiber, highlighting the versatility of silicon photonics for implementing diverse QKD protocols on a common hardware platform.

Subsequent efforts focused on expanding encoding functionality and improving integration. Li \textit{et al.}~\cite{li2022quantum} demonstrated a hybrid silica--lithium-niobate photonic chip capable of generating all four BB84 time-bin states, achieving an estimated asymptotic secure key rate of 10.041~kbps over 20~km. Zhu \textit{et al.}~\cite{zhu2022experimental} further integrated a silicon-photonic polarization-encoding chip with dedicated electronic driver circuits, demonstrating a finite-key secure key rate of 42.7~kbps over 100~km fiber and 295.5~bps under 40~dB emulated channel loss at a clock rate of 312.5~MHz while maintaining an intrinsic QBER as low as 0.41\%. This work represented an important step toward compact optoelectronic integration of QKD encoding modules.

Pursuing higher clock rates and secure-key throughput, Li \textit{et al.}~\cite{li2023high} employed a silicon-photonic polarization-encoding chip together with a custom multi-pixel superconducting nanowire single-photon detector (SNSPD) array, as shown in Fig.~\ref{fig_On-chip_TX&RX}(b). Operating at 2.5~GHz, the system achieved a secure key rate of 115.8~Mbps over 10~km of standard fiber, representing one of the highest reported key rates for integrated DV-QKD systems. 
For time-bin encoding, Yang \textit{et al.}~\cite{yang2025quantum} reported a heterogeneously integrated SOI-SiN photonic chip in which SiN waveguides were used to implement the delay line of an asymmetric Mach--Zehnder interferometer, thereby improving phase stability against temperature fluctuations.

More recently, integrated quantum-state encoding chips have continued to advance in both performance and functionality. Zhang \textit{et al.}~\cite{zhang20265} demonstrated silicon-photonic QKD over 200~km of optical fiber at a 5~GHz clock rate, achieving a secure key rate of 105~kbps and extending the transmission-distance frontier of integrated QKD transmitters. In parallel, Fan-Yuan \textit{et al.}~\cite{han2026} proposed a dual-parallel Mach--Zehnder interferometer (MZI) architecture that simultaneously performs polarization encoding and decoy-state modulation within a single electro-optic operation. Implemented on a LiNbO$_3$ platform and illustrated in Fig.~\ref{fig_On-chip_TX&RX}(c), the design simplifies the encoding circuitry while maintaining high modulation fidelity. Beyond enhancing performance and integration density, recent efforts have also focused on improving functionality and adaptability. Yan \textit{et al.}~\cite{yan2026reconfigurable} proposed a silicon-based reconfigurable encoding architecture in which shared modulators are multiplexed to support both polarization and time-bin phase encoding. This flexible design enables a single transmitter to accommodate multiple QKD protocols and application scenarios, thereby reducing hardware complexity and deployment cost.

\paragraph{On-Chip Decoder}
Compact, stable, and low-loss decoding circuits are equally important for the realization of practical integrated QKD systems. Early integrated QKD receivers were primarily implemented on silica-based planar lightwave circuit (PLC) platforms, whose ultra-low propagation loss, excellent fiber coupling efficiency, and long-term phase stability made them well suited for interferometric quantum-state analysis~\cite{Honjo:04,Takesue_2005,Tanaka:08}. Extending this platform to polarization-based QKD, Choe \textit{et al.}~\cite{choe2018silica} developed a silica PLC polarization-analysis module for free-space BB84 systems that resolved all four linear polarization states with a minimum extinction ratio of 17.6~dB, achieving a quantum bit error rate of 2.81\% and a sifted key rate of 415~kbps at a clock rate of 100~MHz.

As photonic integration technologies matured, integrated receivers evolved beyond fixed-function interferometers toward reconfigurable and multi-user architectures. Kong \textit{et al.}~\cite{Kong:20} demonstrated a silicon-photonic receiver employing time-division multiplexing to serve up to four QKD users using a single set of single-photon detectors, reducing hardware overhead in networked deployments. De Marco \textit{et al.}~\cite{DeMarco:21} developed a reconfigurable SiO$_x$N$_y$ receiver capable of decoding BB84, differential phase-shift (DPS), and COW protocols on the same integrated interferometric circuit without hardware modification. More recently, Zhang \textit{et al.}~\cite{zhang2025multi} demonstrated a multi-protocol PLC receiver supporting BB84 phase encoding, time-bin phase QKD, and COW operation on a single chip, highlighting the growing versatility of integrated quantum receivers.

For time-bin based QKD, Zhang \textit{et al.}~\cite{zhang2022polarization} developed a PLC-based asymmetric Faraday--Michelson interferometer for quantum-state analysis. By deploying identical interferometric chips at both the transmitter and receiver, the system intrinsically compensated polarization fluctuations without active feedback, achieving an average secure key rate of 1.34~Mbps over 50~km of fiber at a clock rate of 1.25~GHz under randomly varying polarization conditions. Addressing the complementary challenge of polarization-state analysis, Du \textit{et al.}~\cite{DU2023100039} demonstrated a silicon-photonic decoder based on polarization-to-path conversion with real-time polarization tracking, eliminating the need for off-chip polarization compensation and enabling stable long-distance operation.

In parallel, efforts have increasingly focused on integrating photonic decoding circuits with single-photon detection hardware. Dolphin \textit{et al.}~\cite{dolphin2025hybrid} combined low-loss silica waveguide receivers with GHz-gated InGaAs/InP SPAD arrays exhibiting negligible inter-pixel crosstalk to realize compact hybrid QKD receivers operating at room temperature. The system demonstrated secure key rates exceeding 2~Mbps at short distances and 15~kbps over 100~km, providing a scalable and cryogenic-free alternative to SNSPD-based receiver architectures.

More recently, Bernardi \textit{et al.}~\cite{bernardi2026gigahertz} demonstrated a TFLN quantum receiver for time-bin encoded states. As shown in Fig.~\ref{fig_On-chip_TX&RX}(d), the receiver employs an active switching architecture that eliminates the temporal post-selection loophole inherent to conventional time-bin measurements, enabling post-selection-free projective measurements at gigahertz rates. The system achieved finite-size secure key rates exceeding 25~kbps over 12~hours of continuous operation, representing a significant step toward high-speed \textcolor{black}{photonic-based} quantum receivers.

\begin{figure}[h]
\centering
\includegraphics[width=0.99\textwidth]{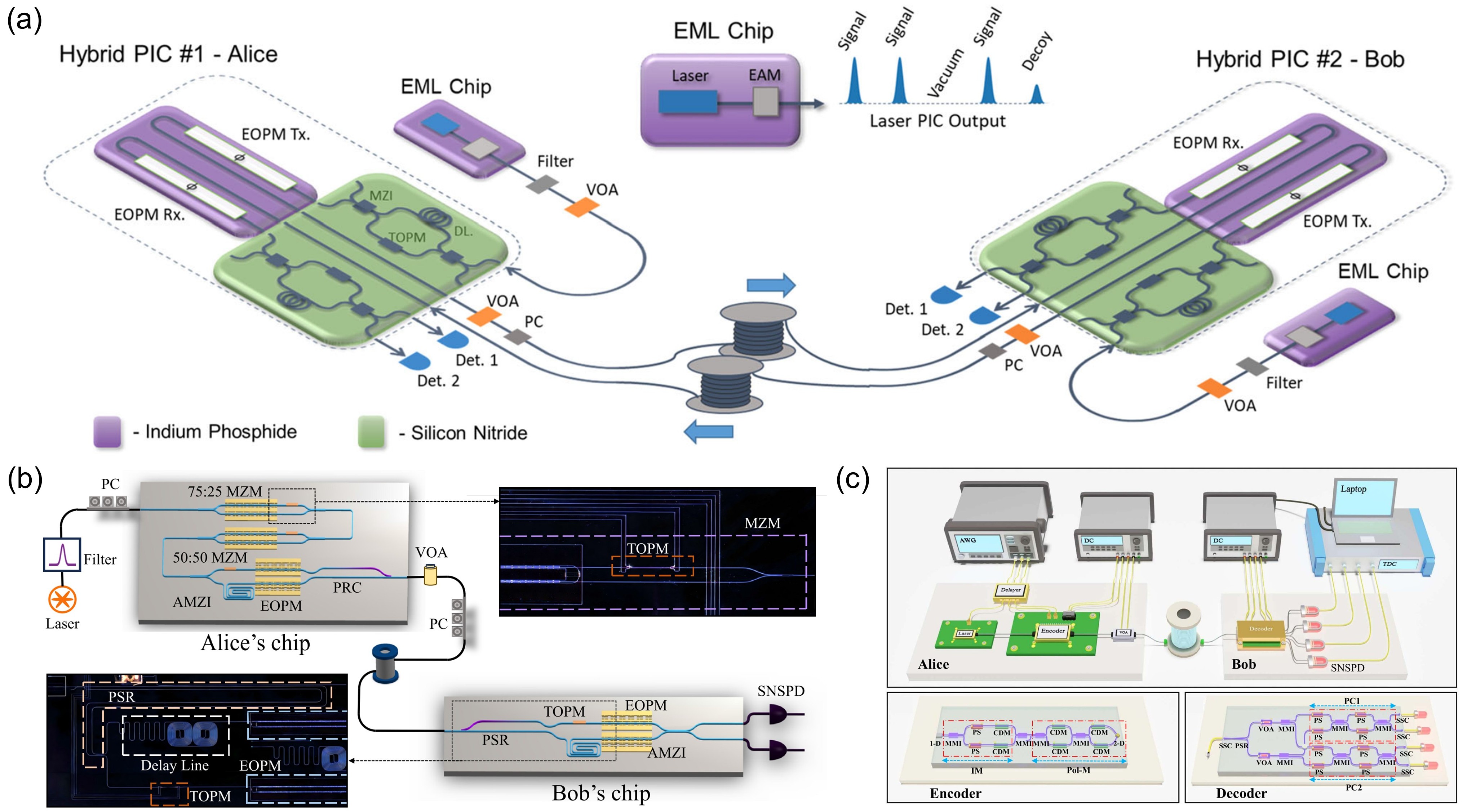}
\caption{(a) QKD system incorporating a hybrid InP/SiN photonic transceiver chip.~\cite{dolphin2023npj} (b) Dual-polarization time-bin quantum-state encoding and decoding chips implemented on a TFLN platform.~\cite{Lin:25} (c) Resource-efficient QKD system based on a silicon-photonic integrated circuit.~\cite{Wei:23}
}\label{fig_chip-to-chip-QKD}
\end{figure}

\paragraph{\textcolor{black}{QKD Link Demonstration Between Photonic Chips}}

Integrating encoding and decoding functions on photonic chips at both ends of a QKD link is a step beyond demonstrations of individual transmitters or receivers. Sibson \textit{et al.}~\cite{NC_2017} reported an early \textcolor{black}{photonic} chip-to-chip demonstration based on a hybrid InP/SiO$_x$N$_y$ platform.
Their InP transmitter incorporated a tunable DBR laser and electro-optic modulators, while the SiO$_x$N$_y$ receiver used thermo-optic phase shifters and reconfigurable delay lines for decoding. The system supported BB84, COW, and DPS at clock rates up to 1.7~GHz. Cai \textit{et al.}~\cite{cai2017silicon} developed a silicon photonic circuit configurable as a transmitter or receiver for polarization-based BB84, reporting a transmitter polarization extinction ratio above 30~dB at 10~Gbps and a receiver decoding extinction ratio above 20~dB. The maximum transmission distance of 127~km was theoretically estimated. Geng \textit{et al.}~\cite{Geng:19} subsequently demonstrated a silicon photonic time-bin QKD transceiver with thermal feedback to stabilize its on-chip interferometers.

Other chip-to-chip implementations explored protocol flexibility and different material platforms. Dai \textit{et al.}~\cite{dai2020pass} used a pass-block silicon photonic transmitter architecture compatible
with both COW and DPS, reporting estimated asymptotic secret-key rates of 792 and 940~kbps, respectively, for a 20~km emulated fiber link. Sax \textit{et al.}~\cite{Sax:23} paired a silicon photonic transmitter
with a polarization-independent aluminum borosilicate glass receiver fabricated by femtosecond laser micromachining, operating at 2.5~GHz. Extending their silicon polarization decoder~\cite{DU2023100039}, Wei
\textit{et al.}~\cite{Wei:23} demonstrated a \textcolor{black}{photonic} chip-to-chip system with qubit-assisted clock synchronization, achieving 866~bps over 150~km, as shown in Fig.~\ref{fig_chip-to-chip-QKD}(c).

Recent demonstrations have combined \textcolor{black}{photonic} chip-to-chip operation with higher key rates or more extensive functional integration. Dolphin \textit{et al.}~\cite{dolphin2023npj} combined InP electro-optic modulators and low-loss SiN interferometers in an edge-coupled transceiver assembly for bidirectional BB84 at 1~GHz. They reported a secret-key rate of 1.82~Mbps at 10~dB channel loss and positive key rates over 250~km of fiber, as shown in Fig.~\ref{fig_chip-to-chip-QKD}(a). Lin \textit{et al.}~\cite{Lin:25}
implemented dual-polarization time-bin encoding and decoding on TFLN, achieving 11.0~Mbps with a QBER of 0.53\% over 25~km, as shown in Fig.~\ref{fig_chip-to-chip-QKD}(b). Moving toward deployable terminals, Paraïso \textit{et al.}~\cite{paraiso2021photonic} combined an InP transmitter chip, a chip-based QRNG, and real-time FPGA control in CFP2-form-factor pluggable modules, paired with a silicon AMZI receiver
chip. The system interfaced with a 100~Gbps classical encryption layer and achieved a secret-key rate of 28~kbps over 50~km.

\begin{figure}[h]
\centering
\includegraphics[width=0.99\textwidth]{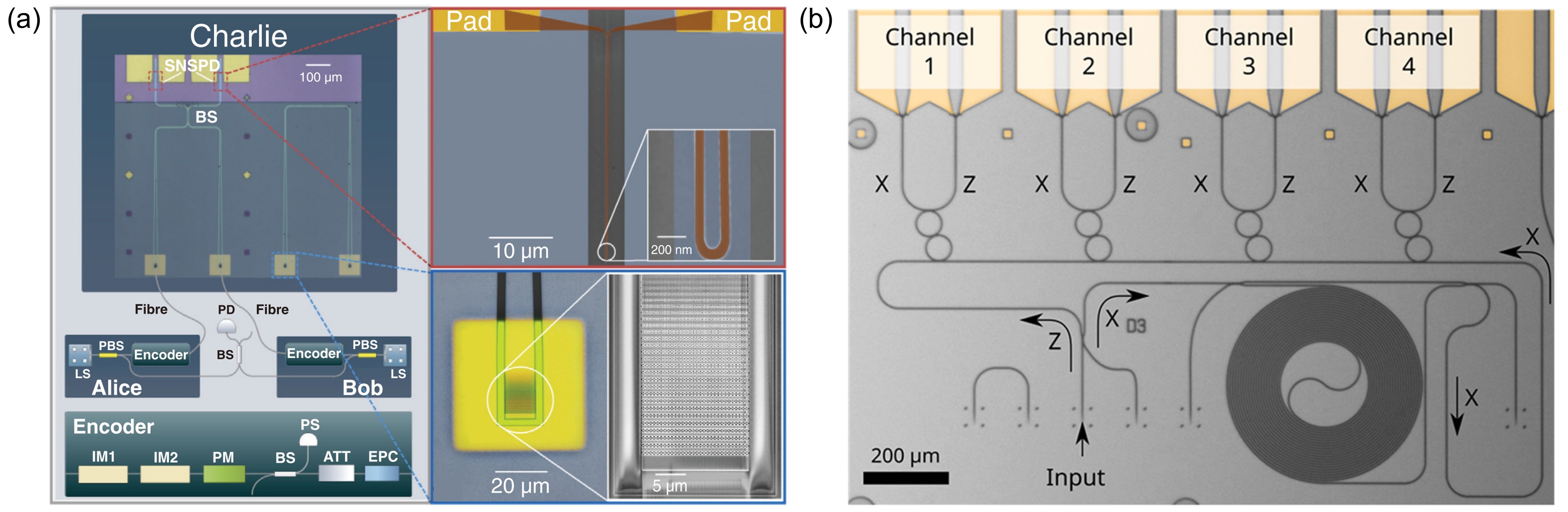}
\caption{(a) Integrated relay server for MDI-QKD based on superconducting silicon photonics.~\cite{zheng2021heterogeneously} (b) Integrated photonic chip on silicon nitride featuring a four-channel wavelength de-multiplexing circuit including waveguide-integrated SNSPDs.~\cite{Beutel:22}}\label{fig_On-chip-SNSPD}
\end{figure}

\paragraph{On-Chip Single-Photon Detector} 

Co-integrating single-photon detectors with on-chip decoding circuits is an important step toward compact QKD receivers, reducing the need for optical interfaces between the photonic circuit and external detectors. Beutel \textit{et al.}~\cite{beutel2021detector} demonstrated this approach by monolithically integrating waveguide-coupled SNSPDs with a QKD decoding circuit on a Si$_3$N$_4$ platform.

\textcolor{black}{Using a different integration strategy, Zheng \textit{et al.}~\cite{zheng2021heterogeneously} combined waveguide-integrated SNSPDs with silicon photonic circuits through heterogeneous integration, as shown in
Fig.~\ref{fig_On-chip-SNSPD}(a). The chip performed an optimal Bell-state measurement of time-bin-encoded qubits and served as an untrusted relay for MDI-QKD. Meanwhile, Beutel \textit{et al.} extended their Si$_3$N$_4$ receiver to four wavelength-division-multiplexed channels~\cite{Beutel:22}, co-integrating decoding and detection on a single chip operating at 3.35~GHz, as shown in Fig.~\ref{fig_On-chip-SNSPD}(b).} Together, these demonstrations illustrate how monolithic and heterogeneous
detector integration can support both multi-channel QKD receivers and integrated MDI-QKD relays.

\begin{figure}[h]
\centering
\includegraphics[width=0.99\textwidth]{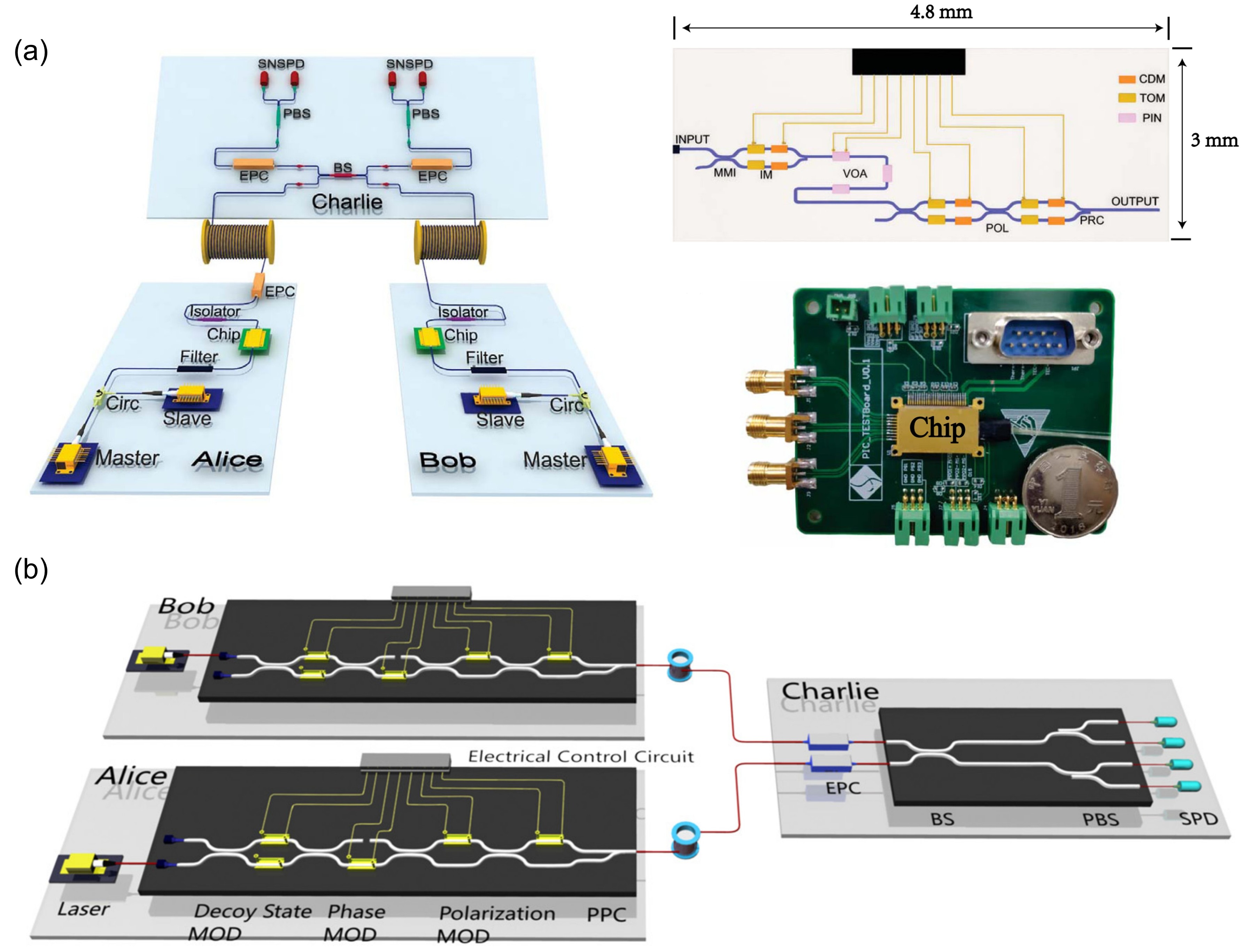}
\caption{(a) Silicon photonic chip-based MDI-QKD transmitter operating at 1.25~GHz.~\cite{wei2020high} (b) All-chip MDI-QKD system comprising two transmitter chips and one server chip.~\cite{cao2020chip}}\label{fig_MDI-works}
\end{figure}

\begin{figure}[h]
\centering
\includegraphics[width=0.99\textwidth]{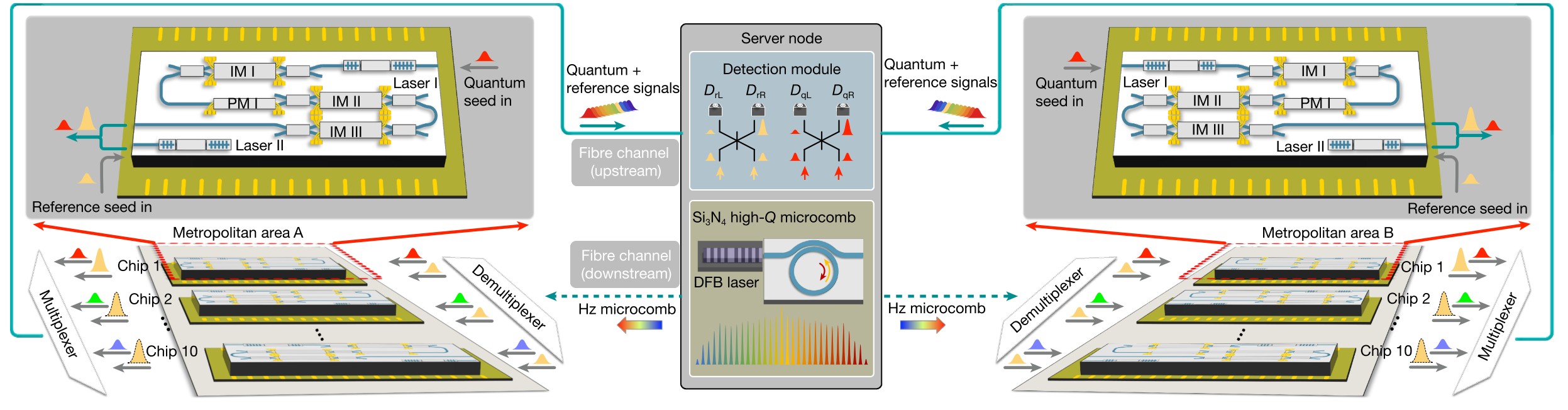}
\caption{ Scalable TF-QKD network comprising one server chip and 20 client photonic chips.~\cite{zheng2026large} }\label{fig_TF}
\end{figure}

\begin{table}[h]
\centering
\footnotesize
\caption{Performance summary of representative integrated MDI and TF-QKD systems.}
\setlength{\tabcolsep}{2pt}
\begin{tabularx}{\textwidth}{@{}l*{7}{>{\RaggedRight\arraybackslash}X}@{}}
\toprule
\textbf{Year Ref.} & \textbf{Source} & \textbf{Tx} & \textbf{Rx} & \textbf{Protocol} & \textbf{Clock Rate (GHz)} & \textbf{Distance/ Loss} & \textbf{SKR} \\
\midrule
2020 \cite{Semenenko:20} & InP & InP & $-$ & MDI & 0.25 & 100~km & 1~kbps \\
\midrule
2020 \cite{cao2020chip} & $-$ & Si & Si & MDI & $5\times10^{-4}$ & 50~km & 1.46~bps \\
\midrule
2020 \cite{wei2020high} & $-$ & Si & $-$ & MDI & 1.25 & 36~dB & 31~bps \\
\midrule
2021 \cite{li2021experimental} & $-$ & Si & $-$ & MDI & 1.25 & 24~dB & 137~bps \\
\midrule
2021 \cite{tan2021chip} & $-$ & Si & $-$ & MDI & 1.25 & 24~dB & 0.4~kbps \\
\midrule
2021 \cite{zheng2021heterogeneously} & $-$ & $-$ & Si/NbN & MDI & 0.125 & 24.0~dB & 6.166~kbps \\
\midrule
2024 \cite{du2024twin} & $-$ & InP & $-$ & TF & 1 & 80~dB & $\sim 3\times10^{-8}$bits per pulse \\
\midrule
2025 \cite{yan2025measurement} & Si$_3$N$_4$ & $-$ & $-$ & MDI & 0.1 & 30~dB & 267~bps \\
\midrule
2026 \cite{zheng2026large} & InP/Si$_3$N$_4$ & InP & $-$ & TF & 0.2 & 370~km & $\sim10^{-7}$bits per pulse \\
\midrule
\textcolor{black}{2026} \cite{zhang2026photonic}
  & InP/Si$_3$N$_4$
  & TFLN
  & $-$
  & TF
  & 1.25
  & 540~km
  & $9.38\times10^{-9}$~bits per pulse \\
\bottomrule
\end{tabularx}
\label{lab_MDI_TF}
\end{table}

\paragraph{Measurement-Device-Independent and Twin-Field QKD}

\textcolor{black}{The implementations discussed above mainly follow the prepare-and-measure (P\&M) framework, in which Alice sends quantum states to Bob for measurement. In conventional P\&M implementations, imperfections in Bob's detectors can create side channels unless they are adequately characterized and mitigated.
MDI-QKD addresses detector-side attacks by having Alice and Bob send states to an untrusted relay that performs a Bell-state measurement. TF-QKD also uses an untrusted intermediate node, but relies on single-photon interference rather than the two-photon interference of conventional MDI-QKD. Under the applicable security assumptions, its secure-key rate can scale with the square root of the overall Alice--Bob channel transmittance, surpassing the direct-transmission repeaterless bound \cite{liu2023experimental}.}

\textcolor{black}{The phase-stabilization requirements of these architectures differ. Asynchronous MDI-QKD and the related mode-pairing approach use the pairing of detection events to combine a favorable rate--loss scaling with relaxed phase-tracking requirements \cite{xie2022breaking,zeng2022mode}. Recent system experiments have demonstrated high-rate asynchronous MDI-QKD without optical reference light and mode-pairing QKD beyond the direct-transmission repeaterless bound \cite{shao2025high,zhang2025experimental}. Although these results are not chip-based QKD demonstrations, they identify source, synchronization, and signal-processing requirements relevant to future integrated implementations.}

A key prerequisite for chip-based MDI-QKD is the ability to achieve high-visibility quantum interference between photons from independent integrated sources. \textcolor{black}{Semenenko \textit{et al.}~\cite{semenenko2019interference} and Agnesi \textit{et al.}~\cite{agnesi2019hong} demonstrated Hong–Ou–Mandel interference between weak coherent pulses from independent integrated transmitters. Semenenko \textit{et al.} used InP transmitters operating at 431~MHz and obtained a visibility of $46.5\pm0.8\%$, whereas Agnesi \textit{et al.} used III–V-on-silicon waveguide-integrated lasers and obtained a visibility of $46\pm2\%$.} Building on these foundations, Semenenko \textit{et al.}~\cite{Semenenko:20} advanced to a complete chip-based MDI-QKD demonstration employing two independent InP transmitters with on-chip lasers, achieving secure key distribution over 100~km. Transitioning to silicon photonics for greater scalability and CMOS compatibility, Cao \textit{et al.}~\cite{cao2020chip} realized the first all-chip-based MDI-QKD system comprising two silicon photonic transmitter chips and one server chip, as shown in Fig.~\ref{fig_MDI-works}(b), generating polarization-encoded weak coherent states with extinction ratios exceeding 20~dB over a fiber distance equivalent to 50~km. Further advancing the symbol rate and transmission distance, Wei \textit{et al.}~\cite{wei2020high} demonstrated a 1.25~GHz silicon photonic chip-based MDI-QKD system with polarization encoding, as shown in Fig.~\ref{fig_MDI-works}(a), achieving a \textcolor{black}{finite-secure key} rate of 31~bps over a channel loss equivalent to 180~km, surpassing the state-of-the-art MDI-QKD performance at the time. Beyond point-to-point links, Yan \textit{et al.}~\cite{yan2025measurement} demonstrated an MDI-QKD system in a star network topology, where a central untrusted node performs Bell-state measurements while a frequency comb serves as a global synchronization master, precisely locking independent lasers from multiple users in frequency, enabling any two users within the network to share keys via the central relay while reducing deployment costs by centralizing the detection equipment.

Extending the distance reach of integrated QKD beyond the repeaterless bound, Du \textit{et al.}~\cite{du2024twin} demonstrated the first chip-based TF-QKD system, by exploiting optical injection locking to establish phase coherence between independent lasers integrated onto remote photonic chips, with complete phase control implemented on-chip via electro-optic phase modulators, achieving a quadratic key-rate improvement beyond 80~dB of channel attenuation in both finite-size and asymptotic regimes. Scaling this approach to a multi-user network, Zheng \textit{et al.}~\cite{zheng2026large} demonstrated a TF-QKD network built with integrated photonic devices, as shown in Fig.~\ref{fig_TF}, leveraging silicon photonics, indium phosphide, and TFLN platforms, where monolithically integrated high-speed modulators and on-chip phase-control components enable long-distance transmission surpassing the fundamental rate-loss limit. By co-propagating quantum and phase-reference signals over WDM, the system demonstrates a scalable architecture for metropolitan and inter-city quantum backbone deployment.

\textcolor{black}{Zhang \textit{et al.}~\cite{zhang2026photonic} subsequently demonstrated a four-user spine--leaf TF-QKD network using hybrid SiN--TFLN photonic transmitters. The network provided full connectivity between user pairs over fiber links of up to 540~km and operated at a clock rate of 1.25~GHz, further demonstrating the potential of integrated photonics for long-distance reconfigurable quantum networks.}

\begin{figure}[h]
\centering
\includegraphics[width=0.99\textwidth]{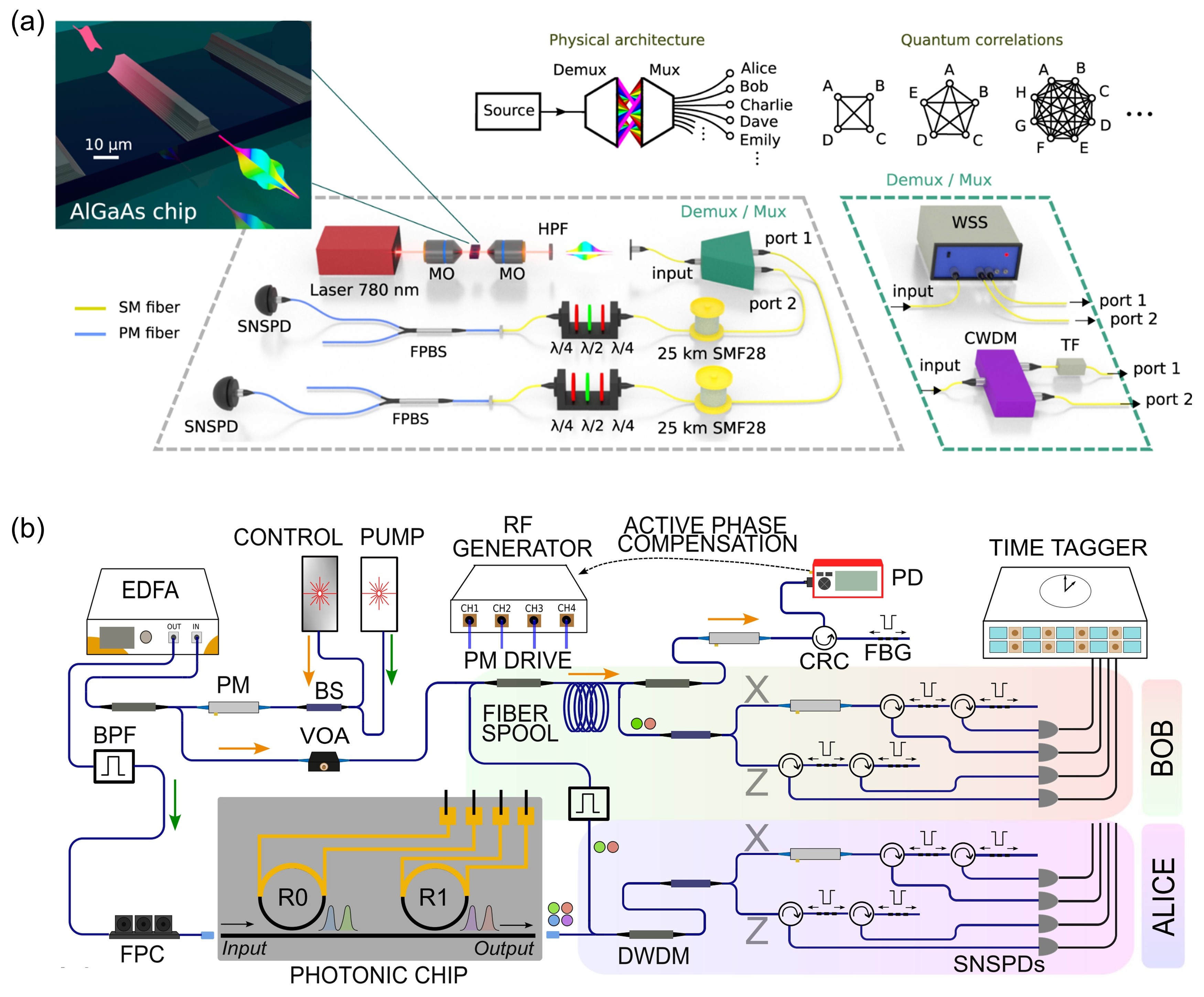}
\caption{(a) Reconfigurable entanglement distribution network based on an AlGaAs on-chip photon pair source with WDM multiplexing.~\cite{appas2021flexible} (b) Frequency-bin entanglement-based QKD using silicon photonic ring resonator sources.~\cite{tagliavacche2025frequency}}\label{fig_Entanglement-works}
\end{figure}

\paragraph{Entanglement-Based QKD}

\textcolor{black}{Entanglement-based QKD distributes entangled photon pairs to communicating parties, which measure their respective photons to generate correlated raw keys. On-chip photon-pair sources generate entanglement through nonlinear optical processes, primarily spontaneous four-wave mixing in third-order-nonlinear materials and spontaneous parametric down-conversion in second-order-nonlinear materials. Broadband or resonant implementations can supply multiple frequency channels for wavelength-multiplexed entanglement distribution among users. Recent demonstrations span microring-resonator-based frequency combs~\cite{hua2025bright}, waveguide-based photon-pair sources, and hybrid integrated platforms~\cite{thiel2024time}.}

Leveraging semiconductor entangled-photon sources for multi-user networks, Appas \textit{et al.}~\cite{appas2021flexible} demonstrated a reconfigurable entanglement distribution network, as shown in Fig.~\ref{fig_Entanglement-works}(a). The system combined an AlGaAs on-chip broadband source with flexible-grid WDM multiplexing, supporting up to eight users over symmetric and asymmetric metropolitan-distance fiber links and generating finite-size secure keys across multiple frequency channels.

Exploring another source architecture, Steiner \textit{et al.}~\cite{steiner2023continuous} demonstrated a bright quantum optical microcomb based on an AlGaAs microring resonator. With a bandwidth exceeding 300~nm and more than 20 time-energy-entangled frequency-mode pairs, the source required less than 110~$\mu$W of on-chip pump power. The authors performed continuous-wave time-bin QKD over 12~km of deployed fiber at a sifted key rate of 8~kbps and estimated that multiplexing more than 20 frequency modes could raise the aggregate key rate above 100~kbps for multi-user operation. Using frequency-bin entanglement, Tagliavacche \textit{et al.}~\cite{tagliavacche2025frequency} implemented BBM92 with photon pairs generated by two independent silicon photonic ring resonators, as shown in Fig.~\ref{fig_Entanglement-works}(b). Passive basis selection and adaptive phase rotation to compensate for thermally induced phase noise enabled stable secure key distribution over 26~km of fiber.

At a larger network scale, Liu \textit{et al.}~\cite{Liu202240userFC} demonstrated a 40-user fully connected QKD network without trusted nodes. Flexible wavelength-division and space-division multiplexing distributed energy-time-entangled photon pairs across 780 simultaneous links, with average pairwise secure key rates of $\sim$51~bps within subnets and $\sim$22~bps across subnets. Using an integrated source, Wen \textit{et al.}~\cite{Wen2022RealizingAE} built a fully connected four-user DWDM network based on a silicon-nitride microring resonator. Six photon-pair channels enabled all users to perform BBM92 simultaneously; one representative user pair achieved an average QBER of 3.08\% and a secure key rate of 205~bps over 12{,}000~s.

 \textcolor{black}{Beyond source integration, photonic circuits can also support entanglement measurements. Santagiustina \textit{et al.}~\cite{santagiustina2024experimental} implemented a ``hug'' interferometer on a silicon-nitride chip and demonstrated post-selection-loophole-free certification of time-bin and energy-time nonlocality. Although the experiment did not demonstrate QKD, it illustrates an integrated measurement capability relevant to Bell-test-based quantum communication.}

\paragraph{Summary}
From early passive planar lightwave circuit interferometers to multi-GHz chip-based quantum state encoders and decoders spanning silicon, InP, and lithium niobate platforms, integrated DV-QKD has undergone a rapid and systematic evolution in both performance and integration scale. Key technical hurdles, including high-speed quantum state modulation, low-loss on-chip decoding, and monolithic single-photon detector integration, have been progressively overcome, while system-level integration has matured from laboratory setups to compact, plug-and-play modules validated through field trials over deployed fiber and free-space links. Beyond foundational BB84, chip-based platforms now support MDI, TF, and entanglement-based protocols with multi-user network capability. Nevertheless, full monolithic integration of light source, encoding, decoding, and single-photon detection on a single chip, along with cost-effective scaling toward long-haul networks, remains an open challenge for future work.

%% file: my2.1.2_High-D_DV-QKD.tex
\begin{figure}[h]
\centering
\includegraphics[width=0.99\textwidth]{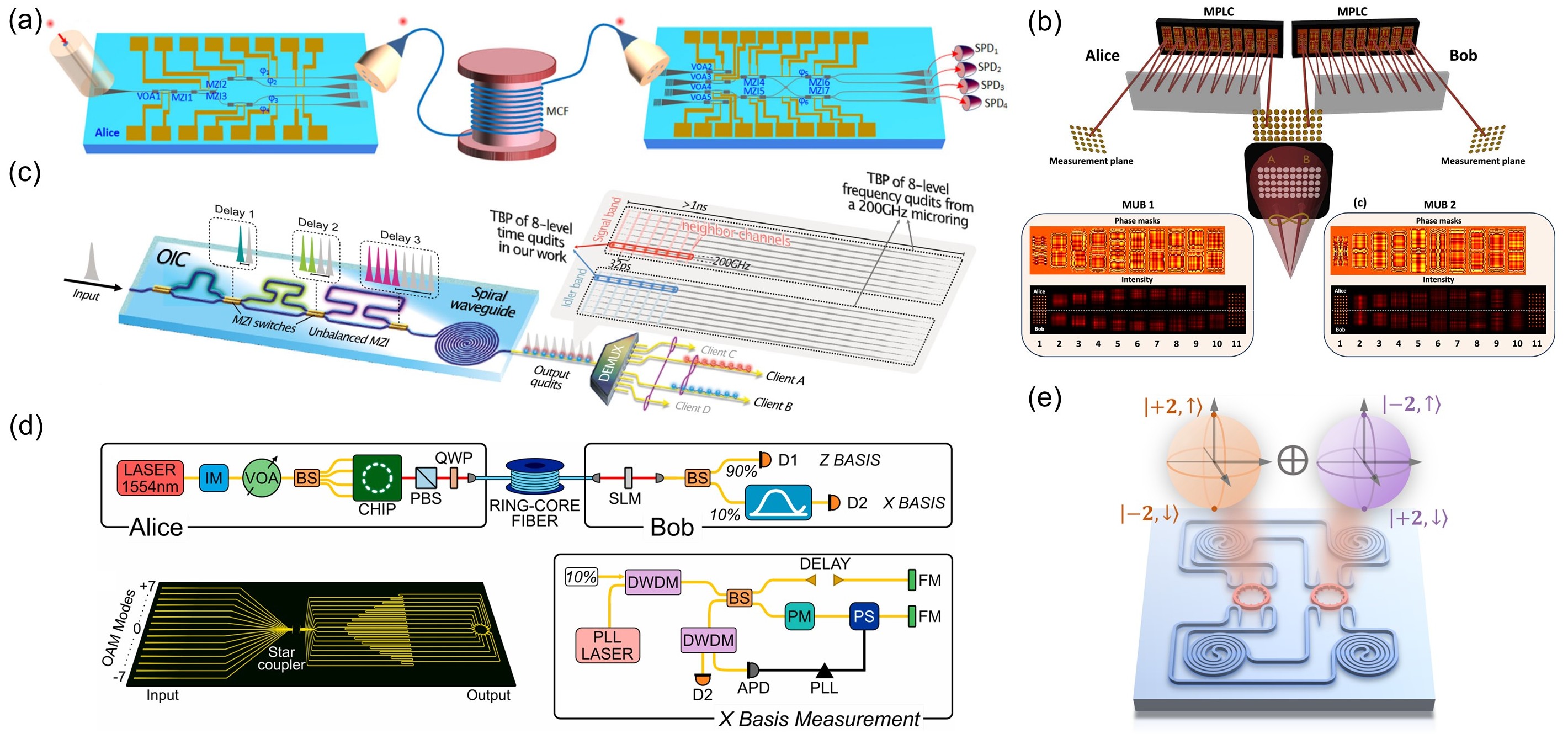}
\caption{(a) Schematic of the integrated components for the high-dimensional QKD protocol based on the multicore fiber~\cite{ding2017high}. (b) High-dimensional QKD using a multi-plane light converter as a reconfigurable spatial mode sorter, demonstrating five-dimensional and twenty-five-dimensional QKD~\cite{lib2025high}. (c) Scheme for the generation of d-level time-bin entangled photon states, based on a switchable cascade of unbalanced Mach-Zehnder interferometers followed by a spiral waveguide~\cite{yu2025quantum}. (d) Realization of OAM multiplexing, time-bin encoding quantum key distribution~\cite{2022Photonic}. (e) High-dimensional QKD using spin-orbit photon qudits generated by a non-Hermitian-physics-driven integrated microlaser~\cite{zhang2025high}.}\label{fig_HD_QKD}
\end{figure}

High-dimensional quantum key distribution (HD-QKD) exploits high-dimensional Hilbert spaces (qudits) to encode quantum information, offering enhanced information capacity and improved noise tolerance compared with conventional qubit-based protocols. Realizing such high-dimensional encoding in practice requires precise control over multiple photonic degrees of freedom, which is challenging in bulk-optics systems due to their sensitivity to phase fluctuations and limited scalability. Photonic integrated circuits provide a natural platform to overcome these limitations by enabling stable, compact, and reconfigurable manipulation of quantum states. In particular, integrated implementations of HD-QKD have been demonstrated across different physical degrees of freedom, each offering distinct advantages for scalable quantum communication.

Bacco \textit{et al.}~\cite{bacco2017space} demonstrated a silicon photonic chip-to-chip QKD system based on space-division multiplexing (SDM), where multicore fiber serves as the quantum channel and on-chip Mach-Zehnder interferometers encode qubits across spatial core pairs as mutually unbiased bases, enabling parallel and independent secure key generation across multiple users over a shared fiber link. Building on the same SDM platform, Ding \textit{et al.}~\cite{ding2017high} extended the approach toward high-dimensional encoding, as shown in Fig.~\ref{fig_HD_QKD}(a), exploiting a four-dimensional Hilbert space through on-chip spatial-mode superposition to increase the information capacity per photon, achieving quantum bit error rates below the security threshold and demonstrating the feasibility of integrated HD-QKD over multicore fiber. Lib \textit{et al.}~\cite{lib2025high} addressed the challenge of high-dimensional measurement complexity in the spatial mode domain by implementing a large-scale multi-plane light converter as a reconfigurable spatial mode sorter, as shown in Fig.~\ref{fig_HD_QKD}(b), demonstrating five-dimensional QKD with six mutually unbiased bases and twenty-five-dimensional QKD with two mutually unbiased bases within the same experimental setup, while proposing an error-robust mutually unbiased bases construction whose measurement complexity scales only as the square root of the encoded dimension.

Yu et al.~\cite{yu2025quantum} demonstrated an integrated time-bin HD-QKD platform capable of generating up to eight-dimensional entangled qudits, as shown in Fig.~\ref{fig_HD_QKD}(c). The scheme employs an on-chip interferometric cascade to realize high-dimensional time-bin entanglement while maintaining high repetition-rate operation. A high-dimensional BBM92 protocol is implemented over a 60 km fiber link, with stable system performance, highlighting the robustness of time-bin encoding in integrated quantum photonic systems.

Beyond spatial and temporal encoding, orbital angular momentum (OAM) provides an intrinsically high-dimensional degree of freedom for quantum communication. Zahidy et al.~\cite{2022Photonic} present a silicon photonic star-coupler-based device for on-chip generation and excitation of multiple OAM modes in ring-core fiber, as illustrated in Fig.~\ref{fig_HD_QKD}(d). By engineering the output phase profile, stable excitation of orthogonal OAM modes is achieved, enabling multiplexed quantum channels. Two-mode and three-mode HD-QKD transmission over an 800 m fiber link is experimentally demonstrated with low inter-modal crosstalk and stable operation over extended periods, indicating the potential of integrated OAM-based quantum communication. Building on the concept of orbital-based encoding, Zhang \textit{et al.}~\cite{zhang2025high} demonstrated high-dimensional QKD using spin-orbit photon qudits generated by a non-Hermitian-physics-driven integrated microlaser, as shown in Fig.~\ref{fig_HD_QKD}(e), where the four spin-orbit eigenstates share identical spatial-temporal structures, eliminating propagation dephasing and walk-off while enabling compact, energy-efficient qudit state reconfigurability with demonstrated long-term system stability.

Beyond single-link demonstrations, recent works have extended integrated HD-QKD toward multi-user network architectures. Zheng \textit{et al.}~\cite{zheng2023multichip} demonstrated a multichip multidimensional quantum entanglement network based on CMOS-compatible silicon nanophotonic chips, employing hybrid multiplexing to distribute multidimensional entangled states across chips connected by few-mode fibers with demonstrated entanglement retrievability in complex-medium channels. Crisan \textit{et al.}~\cite{crisan2026multi} demonstrated a reconfigurable frequency-bin entanglement-based QKD network using a silicon microresonator source supporting $d=2$ and $d=3$ Bell states across 21 parallel quantum channels, achieving 1374~bps with qutrits and an estimated range of 295~km with qubits over 21~hours of stable operation.

%% file: my2.2_Integrated_CV-QKD.tex
\begin{figure}[h]
\centering
\includegraphics[width=0.99\textwidth]{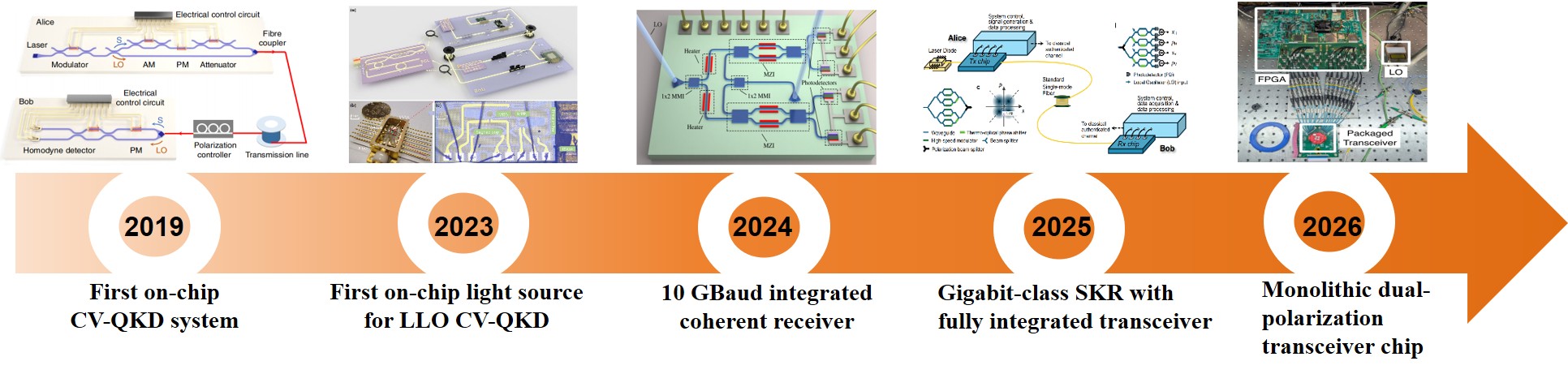}
\caption{Selected milestones in integrated CV-QKD, illustrating the field's progression from the first silicon photonic CV-QKD demonstration~\cite{zhang2019integrated}, through the integration of on-chip light sources~\cite{Li:23} and high-speed coherent receivers operating at 10~GBaud~\cite{Hajomer:24}, to fully \textcolor{black}{photonic-integrated} systems achieving gigabit-class secure key rates~\cite{ng2026gigabit} and monolithic dual-polarization transceiver 
integration~\cite{Fatkhiev2025CompactCQ}.}\label{fig_ADVCV}
\end{figure}

CV-QKD encodes information on the quadrature components of the optical field and employs coherent detection, making it naturally compatible with the component ecosystem of classical coherent optical communications and eliminating the need for single-photon detectors. Realizing CV-QKD on photonic integrated circuits combines these inherent advantages with the compactness, stability, and scalability of chip-scale coherent platforms, making it a compelling approach for practical quantum-secured communications. A key architectural distinction in integrated CV-QKD lies in the implementation of the local oscillator (LO): the in-line LO approach co-transmits the LO with the quantum signal over the same channel, while the local LO (LLO) approach generates the LO independently at the receiver, eliminating the security vulnerabilities associated with LO transmission at the cost of increased complexity in phase estimation and synchronization. These two architectures have jointly driven the evolution of integrated CV-QKD from early proof-of-concept demonstrations toward high-performance, practical systems. Fig.~\ref{fig_ADVCV} highlights selected key milestones in integrated CV-QKD, while Table~\ref{lab_CV} provides a more comprehensive summary of representative systems with their detailed parameters and performance metrics.

\begin{table}[htbp]
\centering
\renewcommand{\arraystretch}{1.3}
\caption{Performance summary of representative integrated CV-QKD systems.}
\label{lab_CV}
\begin{tabularx}{\textwidth}{lXXXXXX}
\toprule
\textbf{Year Ref.} & \textbf{Platform} & \textbf{On-chip Tx} & \textbf{On-chip Rx} & \textbf{Symbol Rate (GBaud)} & \textbf{Distance (km)} & \textbf{SKR (Mbps)} \\
\midrule
2019 \cite{zhang2019integrated} & Si & \checkmark & \checkmark & 0.01 & 0.002 & 0.25 \\
\midrule
2023 \cite{Li:23}$^\dagger$ & InP,SiN & $-$ & $-$ & 0.25 & 50 & 0.75 \\
\midrule
2024 \cite{bian2024continuous} & Si & $-$ & \checkmark & 1 & 28.6 & 1.38 \\
\midrule
2024 \cite{Pietri:24} & Si & $-$ & \checkmark & 0.1 & 23 & 0.22 \\
\midrule
2024 \cite{Hajomer:24} & Si & $-$ & \checkmark & 10 & 10 & 315 \\
\midrule
2025 \cite{liu2025continuous} & Si & \checkmark & \checkmark & 1.562 & 50.4 & 5.05 \\
\midrule
2025 \cite{ng2026gigabit} & Si & \checkmark & \checkmark & 40 & 10 & $1.213\times10^{3}$ \\
\midrule
2025 \cite{aldama2025integrated} & InP & \checkmark & $-$ & 0.016 & 11 & 0.078 \\
\midrule
2025 \cite{Fatkhiev2025CompactCQ} & Si & \checkmark & \checkmark & 0.25 & 25 & 1.9 \\
\midrule
2026 \cite{xu2026integrated} & Si & \checkmark & \checkmark & 1 & 50.4 & \textcolor{black}{4.65} \\
\midrule
\textcolor{black}{2026} \cite{hajomer2026chip}
  & Si
  & \checkmark
  & \checkmark
  & 16
  & 20
  & 289 \\

\midrule
\textcolor{black}{2026} \cite{cao2026quantum}
  & Si
  & \checkmark
  & \checkmark
  & 0.1
  & 50
  & 0.737 \\

\midrule
\textcolor{black}{2026} \cite{servello2026chip}
  & Si
  & \checkmark
  & $-$
  & 0.15625
  & 77
  & 0.003 \\
\bottomrule
\end{tabularx}
\par\smallskip
\footnotesize $^\dagger$ Integrated on-chip light source.
\end{table}
 
The in-line LO architecture, in which the quantum signal and LO are co-transmitted over the same channel and experience identical path disturbances, requires no independent phase recovery at the receiver, considerably simplifying the coherent detection scheme. In 2019, Zhang \textit{et al.}~\cite{zhang2019integrated} demonstrated the first chip-based CV-QKD system on an SOI platform, integrating phase modulators, amplitude modulators, and attenuators on a transmitter chip, and a homodyne detector with on-chip germanium photodiodes on a separate receiver chip. The system achieved an SKR of 0.25~Mbps over a 2~m fiber link, establishing for the first time the feasibility of a standard SOI platform for chip-based CV-QKD. A subsequent study by Li \textit{et al.}~\cite{PhysRevA.103.032611} further characterized the non-ideal behavior of silicon modulators in this context, establishing a physical model of carrier fluctuations in silicon electro-optic modulators and demonstrating that such carrier dynamics introduce excess noise that can threaten the practical security of chip-based CV-QKD systems, along with two preliminary defense strategies to mitigate this vulnerability. Beyond these component-level challenges, the in-line LO architecture carries an inherent security limitation: since the LO is transmitted over the open quantum channel, it is susceptible to manipulation by an eavesdropper, potentially compromising the security guarantees of the system. This fundamental vulnerability motivates the transition to the LLO architecture.
 

\begin{figure}[h]
\centering
\includegraphics[width=0.99\textwidth]{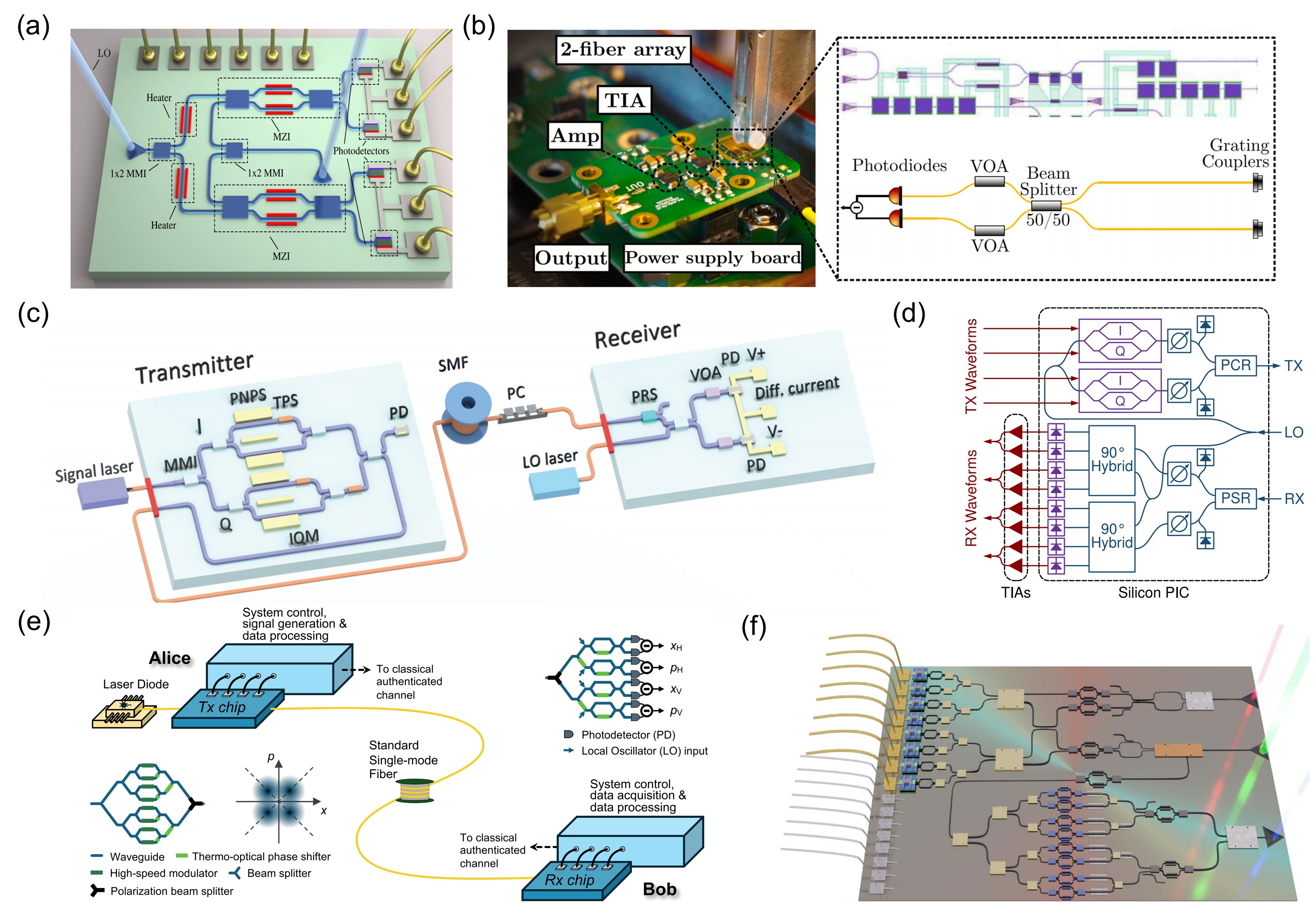}
\caption{LLO CV-QKD systems based on photonic integrated chips. (a) Hybrid integrated silicon photonic receiver with GaAs pHEMT transimpedance amplifier operating at 10~GBaud~\cite{Hajomer:24}. (b) Silicon photonic integrated CV-QKD receiver chip with frequency-multiplexed pilot-assisted phase estimation, showing the packaged PIC and on-chip layout~\cite{Pietri:24}. (c) Fully integrated silicon photonic LLO CV-QKD system with on-chip encoding and decoding employing 8-PSK discrete modulation~\cite{liu2025continuous}. (d) CV-QKD system based on a monolithically integrated silicon photonic dual-polarization transceiver chip~\cite{Fatkhiev2025CompactCQ}. (e) Fully integrated silicon photonic CV-QKD system with DP-QPSK discrete modulation achieving gigabit-class secure key rates at 40~GBaud~\cite{ng2026gigabit}. (f) Monolithic SOI CV-QKD transceiver enabling simultaneous bidirectional operation over a single fiber via frequency division duplexing~\cite{xu2026integrated}.}\label{fig_CV2}
\end{figure}

The LLO architecture eliminates the LO transmission vulnerability by generating the reference signal independently at the receiver, at the cost of increased complexity in phase estimation. Li \textit{et al.}~\cite{Li:23} demonstrated the first integrated CV-QKD system incorporating on-chip light sources under the LLO architecture, realizing tunable lasers through hybrid integration of an RSOA with an external SiN cavity, achieving an SKR of 0.75~Mbps over 50~km, confirming that hybrid-integrated on-chip light sources can meet the coherence and stability requirements of LLO CV-QKD operation. On the receiver side, Bian \textit{et al.}~\cite{bian2024continuous} demonstrated a silicon photonic integrated homodyne receiver with a shot-noise clearance of 7.42~dB, achieving an SKR of 1.38~Mbps over 28.6~km. At the high-speed frontier, Hajomer \textit{et al.}~\cite{Hajomer:24} demonstrated hybrid integration of a silicon photonic phase-diverse receiver with a custom GaAs pHEMT transimpedance amplifier operating at 10~GBaud and achieving an SKR of 0.315~Gbps over 10~km, as shown in Fig.~\ref{fig_CV2}(a), demonstrating that hybrid integration of silicon photonic receivers with low-noise transimpedance amplifiers enables simultaneous high-speed operation and shot-noise-limited detection required for CV-QKD. Pietri \textit{et al.}~\cite{Pietri:24} further validated silicon photonic receiver integration in a CV-QKD system employing a frequency-multiplexed pilot scheme for phase estimation, achieving an asymptotic SKR of 220~kbps at an emulated distance of 23~km, as shown in Fig.~\ref{fig_CV2}(b).

\textcolor{black}{More recent demonstrations have further advanced the speed, transmission distance, and system integration of chip-based CV-QKD. Hajomer \textit{et al.}~\cite{hajomer2026chip} demonstrated 16-GBaud CV-QKD using a silicon-photonic transmitter and a phase-diverse silicon receiver hybridized with GaAs pHEMT transimpedance amplifiers, achieving asymptotic and finite-size secure key rates of 0.289 and 0.246~Gbps, respectively, over 20~km. Cao \textit{et al.}~\cite{cao2026quantum} developed silicon-photonic transmitter and receiver chips employing time- and polarization-multiplexed quantum and pilot signals, achieving secure key rates of 2.55~Mbps over 25~km and 0.737~Mbps over 50~km, together with stable operation over 12~h at 50~km. Complementing these transmitter--receiver integration efforts, Servello \textit{et al.}~\cite{servello2026chip} developed a compact transmitter module combining a micro-optic external-cavity laser with a silicon-photonic dual-polarization IQ modulator and demonstrated real-time CV-QKD over 102~km, while reducing the optical volume of the transmitter by approximately 95\%.}

Building on receiver-side integration demonstrated above, recent efforts have extended chip-scale integration to both transmitter and receiver simultaneously, pushing integrated CV-QKD toward full system-level integration at the performance frontier. Liu \textit{et al.}~\cite{liu2025continuous} implemented a silicon photonic LLO CV-QKD system with both transmitter and receiver chips, employing a high-speed silicon photonic IQ modulator and an integrated heterodyne detector with 8-PSK discrete modulation, as shown in Fig.~\ref{fig_CV2}(c), achieving an asymptotic SKR of 5.05~Mbps over 50.4~km at 1.5625~GBaud. Targeting system compactness and stability, Fatkhiev \textit{et al.}~\cite{Fatkhiev2025CompactCQ} reported a CV-QKD system based on a monolithically integrated dual-polarization silicon photonic transceiver chip co-packaged with transimpedance amplifiers, as shown in Fig.~\ref{fig_CV2}(d), achieving an SKR of 1.9~Mbps with excess noise as low as 0.005~SNU over 25~km using PS-64-QAM modulation with polarization multiplexing, demonstrating that polarization-multiplexed monolithic transceiver integration is achievable within a compact, stable chip-scale package. Ng \textit{et al.}~\cite{ng2026gigabit} further pushed the key rate boundary by introducing dual-polarization QPSK (DP-QPSK) discrete modulation on an SOI platform, leveraging polarization-division multiplexing to double channel utilization and achieving an SKR of 1.213~Gbps over 10~km at 40~GBaud, marking the entry of integrated CV-QKD into the gigabit-per-second regime. Xu \textit{et al.}~\cite{xu2026integrated} demonstrated a monolithic SOI CV-QKD transceiver enabling simultaneous bidirectional operation over a single fiber, employing a frequency division duplexing strategy combined with pilot-aided DSP to suppress crosstalk and backscattering, achieving an asymptotic secure key rate of 4.65~Mbps over 50.4~km and a finite-size secure key rate of 1.41~Mbps over 65.5~km, providing a hardware-ready foundation for uni-transceiver quantum key distribution ring network deployments in metropolitan infrastructure.

From the first on-chip in-line LO demonstration to gigabit-rate fully \textcolor{black}{photonic}-integrated LLO transceivers, integrated CV-QKD has undergone a rapid evolution across both architecture and performance. The transition from in-line LO to LLO resolved fundamental security vulnerabilities, while advances in high-speed silicon photonic modulators and low-noise integrated coherent receivers have been the primary drivers in improving secure key rates and extending transmission distances in chip-scale CV-QKD systems. With silicon photonics as the dominant platform, integrated CV-QKD is well positioned for deep convergence with classical coherent optical communication infrastructure, paving the way for cost-effective, high-speed quantum-secured metropolitan networks.

%% file: my2.3_Comparative_Analysis_of_Integrated_DV-_and_CV_-_QKD.tex


Within the context of photonic integration, both DV- and CV-QKD have witnessed significant progress, yet the two paradigms exhibit distinct and complementary characteristics.
 
 
The most fundamental distinction between the two approaches lies in their encoding and detection schemes, which in turn drive differences across nearly every other system dimension. DV-QKD encodes information in discrete degrees of freedom of single photons (e.g., polarization or time-bin), where the single-photon regime is approximated by heavily attenuating coherent laser pulses combined with decoy-state modulation, necessitating single-photon detectors that typically require cryogenic cooling or gated operation, remaining a primary bottleneck for chip-scale integration. CV-QKD, by encoding information on the quadrature amplitudes of coherent states and employing balanced homodyne or heterodyne detection at room temperature, eliminates this requirement and naturally inherits the component ecosystem of classical coherent optical communications, including IQ modulators, and coherent receiver architectures with DSP-based signal processing.


\textcolor{black}{These differences in encoding and detection impose protocol-dependent requirements on the light source. In polarization-encoded prepare-and-measure DV-QKD, a shared optical phase reference between the transmitter and receiver is generally unnecessary. Phase-encoded DV-QKD, however, requires phase stability between the interfering optical paths, while conventional MDI-QKD requires photons from independent transmitters to be sufficiently indistinguishable for two-photon interference. TF-QKD typically places more stringent demands on the relative phase of the fields arriving at the central node, although asynchronous MDI-QKD and mode-pairing approaches can relax phase-tracking requirements. CV-QKD also requires careful control of laser phase noise: particularly in LLO architectures, frequency drift and phase noise between the separately generated signal and local oscillator contribute to quadrature-measurement excess noise. Residual noise after phase estimation and DSP compensation can reduce the achievable secure-key rate.}

\textcolor{black}{Both DV- and CV-QKD require parameter estimation, information reconciliation, and privacy amplification to distill a secret key. In practical DV-QKD, post-processing may also include basis sifting, decoy-state estimation where applicable, and error-rate estimation. CV-QKD systems based on coherent detection typically require additional digital signal processing, such as equalization, frequency-offset compensation, and phase recovery, before estimating channel transmittance and excess noise. The computational burden therefore depends on the specific protocol and implementation, but high-speed coherent signal processing and reconciliation remain important challenges for real-time integrated CV-QKD systems.}
 
These fundamental differences ultimately manifest in distinct performance profiles across transmission distance. At short-to-medium distances, integrated CV-QKD has demonstrated SKRs exceeding 1~Gbps~\cite{ng2026gigabit} over metropolitan distances, enabled by GBaud-class symbol rates and polarization-division multiplexing on silicon photonic platforms, while integrated DV-QKD achieves a peak rate of 115.8~Mbps with a custom multi-pixel SNSPD array~\cite{li2023high}, representing the highest rate reported for chip-based DV-QKD to date. The picture reverses at longer distances: as channel transmittance decreases, the excess noise referred to the channel input is amplified by the reciprocal of the total efficiency, progressively eroding the CV-QKD key rate, and chip-based CV-QKD demonstrations currently extend to 50~km~\cite{liu2025continuous}. In contrast, the insensitivity of the DV-QKD noise floor to channel loss supports chip-based key distribution beyond 200~km~\cite{zhang20265}, and discrete-component systems have further extended the distance frontier to beyond 1000~km via the twin-field protocol~\cite{liu2023experimental} and to intercontinental scales through satellite-based free-space links~\cite{chen2021integrated}, directions where photonic integration of DV-QKD components promises to extend chip-based secure communication to long distances and large-scale network deployments.

The two paradigms are therefore complementary rather than competing. CV-QKD is \textcolor{black}{particularly attractive} for high-rate, short-to-medium distance links in metropolitan networks, where telecom component compatibility and Gbps-class key rates offer decisive advantages. DV-QKD remains indispensable for long-distance secure networking, where its resilience to channel loss at low photon flux is unmatched. Looking ahead, heterogeneous quantum networks may integrate both paradigms, deploying CV-QKD for high-throughput metropolitan segments and DV-QKD for long-haul backbone links, collectively enabling scalable, cost-effective quantum-secured communication infrastructure.

%% file: my2.4_Material_platforms_for_QKD_integration.tex
Photonic integration platforms have become central to the development of large-scale quantum networks, providing the physical basis for the generation, manipulation, and detection of quantum states. For QKD, their effectiveness is primarily governed by the trade-off between optical loss, modulation capability, and state fidelity. Here, we comparatively examine several representative material systems, SOI, gallium arsenide (GaAs), InP, and TFLN, and discuss their respective roles in enabling integrated QKD, alongside complementary platforms such as SiN and silica.

\paragraph{Silicon-On-Insulator Platform}
SOI has emerged as one of the most mature and widely adopted platforms for integrated quantum photonics, primarily due to its full compatibility with CMOS fabrication processes. This compatibility enables wafer-scale manufacturing, high yield, and low cost, making silicon particularly attractive for large-scale deployment of QKD systems. In addition, the silicon photonics ecosystem offers a comprehensive device library, including low-loss waveguides, compact interferometric structures, and high-speed modulators. Silicon also supports heterogeneous integration with germanium, allowing efficient on-chip photodetection in the telecom band. From a nonlinear optics perspective, silicon exhibits a relatively strong third-order nonlinearity, which can be harnessed for spontaneous four-wave mixing to generate correlated and entangled photon pairs, making it a viable platform for integrated quantum light sources.

However, silicon is an indirect bandgap material and therefore cannot provide efficient on-chip laser sources. As a result, QKD systems based on silicon photonics must rely on either off-chip lasers or heterogeneous integration with III–V materials to realize fully integrated \textcolor{black}{photonic} transmitters. This limitation introduces additional complexity in packaging and system design.

\paragraph{III-V Platform}
III–V semiconductor platforms, particularly InP and GaAs, play a central role in integrated photonics due to their direct bandgap properties, enabling efficient light emission and amplification. InP has become a dominant platform for telecom photonic integrated circuits, supporting mature integration of lasers, semiconductor optical amplifiers, and high-performance InGaAs photodetectors. These capabilities make InP particularly well suited for highly integrated transmitter and detector functionalities in photonic systems. High-speed electro-optic modulation, including electro-absorption and Mach–Zehnder modulators, is well established in III–V platforms \cite{ogiso201980,baier2020integrated}. In addition, both InP and GaAs support second-order nonlinearities, while GaAs is particularly attractive for integrated quantum photonics, offering on-demand single-photon and entangled photon sources based on quantum dots\cite{santori2002indistinguishable,huber2017highly}. These capabilities make III–V platforms well suited for compact and functionally complete QKD implementations.

Compared to silicon-based platforms, III–V materials typically exhibit higher propagation loss and lower index contrast, which limit large-scale passive circuit integration. Consequently, they are often employed for active functionalities such as light sources and detectors, and integrated with other platforms to form hybrid photonic systems.

\paragraph{Thin-Film Lithium Niobate Platform}
TFLN has recently emerged as a leading platform for high-performance integrated photonics, owing to its strong Pockels effect and excellent nonlinear optical properties. It enables highly efficient electro-optic modulation with low $V_{\pi}L$ products \cite{chen2023high} and bandwidths exceeding 100 GHz \cite{xu2022dual}, making it well suited for high-speed quantum state encoding in QKD systems. In addition, TFLN waveguides can achieve ultra-low propagation loss below 0.1 dB/cm \cite{shams2022reduced}, which is critical for enabling low-loss propagation and scalable interferometric architectures in integrated quantum photonic circuits. Its large second-order nonlinearity further enables efficient frequency conversion via nonlinear effects, such as spontaneous parametric down-conversion, supporting on-chip generation and manipulation of nonclassical light. These features make TFLN attractive for high-fidelity state preparation and low-noise operations.

Despite these advantages, TFLN does not intrinsically support light emission or photon detection due to its large bandgap. As a result, it is typically integrated with III–V or silicon platforms to realize complete system functionality, serving as a high-performance modulation and nonlinear processing layer in hybrid photonic systems.

\paragraph{Silicon Nitride and Silica Platforms}
SiN and silica-based PLC platforms are widely recognized for their exceptional optical transparency and ultra-low propagation loss, where low loss is essential for preserving high-quality quantum interference and enabling scalable photonic circuits. Both platforms support sub-dB/m waveguide losses \cite{bauters2011ultra,bauters2011planar}, enabling long delay lines, high-quality-factor resonators, and large-scale interferometric circuits with minimal signal degradation.

SiN is particularly attractive due to its moderate third-order nonlinearity and the absence of two-photon absorption in the telecom band, enabling Kerr frequency comb generation and spontaneous four-wave mixing for correlated photon-pair sources\cite{chen2024ultralow}. In contrast, silica exhibits much weaker nonlinearity but offers excellent fiber compatibility and long-term stability, making it widely used in robust interferometric networks\cite{Honjo:04}. From a fabrication perspective, SiN benefits from CMOS compatibility and higher integration density, whereas silica PLC technology is highly mature but typically limited to larger device footprints.

As a result, SiN and silica are primarily employed as low-loss passive backbones in hybrid QKD systems, providing high-coherence photonic routing and interferometric functionality while relying on other platforms for active components.

\paragraph{Trade-offs among Integrated Photonic Platforms for QKD}

\begin{table}[h]
\caption{\textcolor{black}{Comparison of material platforms and representative device performance for integrated QKD.}}
\label{tab:material_tradeoffs}
\centering
\fontsize{7}{8.4}\selectfont
\setlength{\tabcolsep}{2.2pt}
\renewcommand{\arraystretch}{1.35}

\begin{tabularx}{\textwidth}{
@{}
>{\RaggedRight\arraybackslash}p{1.45cm}
*{6}{>{\RaggedRight\arraybackslash}X}
@{}}
\toprule
\textbf{Metric}
&\textbf{Silicon} \cite{siew2021review,silverstone2016silicon}
& \textbf{GaAs} \cite{dietrich2016gaas}
& \textbf{InP} \cite{smit2019past}
& \textbf{TFLN} \cite{boes2018status}
& \textbf{SiN} \cite{blumenthal2018silicon}
& \textbf{Silica} \cite{silverstone2016silicon}\\


\midrule
Waveguide loss
  & 100--300~dB/m \cite{siew2021review}
  & 250--350~dB/m \cite{dietrich2016gaas}
  & 100--400~dB/m \cite{smit2019past,dolphin2023npj}
  & $2.7\pm0.3$~dB/m \cite{zhang2017monolithic}
  & 3~dB/m \cite{bauters2011ultra}
  & $0.045\pm0.04$~dB/m \cite{bauters2011planar} \\

\midrule
Nonlinearity
  & SFWM\newline $(\chi^{(3)})$
  & SPDC\newline $(\chi^{(2)})$
  & SPDC\newline $(\chi^{(2)})$
  & SPDC\newline $(\chi^{(2)})$
  & SFWM\newline $(\chi^{(3)})$
  & SFWM\newline $(\chi^{(3)})$ \\

\midrule
Laser
  & No
  & Yes
  & Yes
  & No
  & No
  & No \\

\midrule
Modulation/
tuning
  & Plasma dispersion\newline
    $\sim$50~GHz \cite{kim2014compact}
  & Pockels effect\newline
    $>$40~GHz \cite{spickermann1996gaas}
  & Pockels effect\newline
    80~GHz \cite{ogiso201980}
  & Pockels effect\newline
    110~GHz \cite{xu2022dual}
  & Thermo-optic (Si-rich SiN)\newline
    15~kHz \cite{nejadriahi2021efficient}
  & Thermo-optic\newline
    $\sim$1~kHz \cite{suzuki2000monolithically} \\

\midrule
Photo-detector
  & Ge-on-Si PD/APD
  & PD/APD
  & InGaAs PD/APD
  & No
  & No
  & No \\

\midrule
Single-photon
detector
  & NbN SNSPD\newline
    (heterogeneous) \cite{zheng2021heterogeneously}
  & NbN SNSPD\newline
    (heterogeneous) \cite{sprengers2011waveguide}
  & InGaAs/InP SPAD
    \cite{dolphin2025hybrid}
  & MoSi SNSPD\newline
    (heterogeneous) \cite{colangelo2024molybdenum}
  & NbN SNSPD\newline
    (heterogeneous) \cite{kahl2015waveguide}
  & No \\

\midrule
Fiber\newline
coupling
  & Inverse taper\newline
    0.7~dB/facet \cite{cardenas2014high}
  & Ridge edge coupling\newline
    $2$--$2.5$~dB/facet \cite{dietrich2016gaas}
  & Vertical SSC\newline
    $<$1~dB/facet \cite{ueda2017compact}
  & Polymer-assisted inverse taper\newline
    0.5~dB/facet \cite{ying2021lowloss}
  & SSC edge coupling\newline
    0.66~dB/facet \cite{dolphin2023npj}
  & Segmented edge coupler\newline
    $<$0.59~dB/facet \cite{pan2025high} \\

\midrule
Fabrication
  & Mature CMOS
  & Established III--V
  & Mature III--V PIC
  & Developing wafer-scale
  & CMOS-compatible
  & Mature PLC \\

\bottomrule
\end{tabularx}

\par\smallskip
\footnotesize {Note:} Propagation-loss and modulation-bandwidth values are
representative experimentally demonstrated results. Fiber-coupling losses refer to the specified coupler configurations and fiber types and are not intrinsic properties of the material platforms. PD: photodiode; APD: avalanche photodiode; SPAD: single-photon avalanche diode; SSC: spot-size converter; CMOS: complementary metal--oxide--semiconductor;
PIC: photonic integrated circuit; PLC: planar lightwave circuit.

\end{table}

\textcolor{black}{Table~\ref{tab:material_tradeoffs} compares the material properties, representative device performance, and fabrication maturity of the main photonic platforms. Silicon combines high-index-contrast integration, high-speed modulation, and mature CMOS fabrication, whereas GaAs and InP offer the principal advantage of monolithic lasers and photodetectors. TFLN combines low propagation loss with strong second-order nonlinearity and high-speed electro-optic modulation, but lacks native light sources and detectors. SiN and silica provide substantially lower propagation loss and efficient fiber coupling, although their active functionality is largely limited to relatively slow thermo-optic modulation. These complementary characteristics mean that platform selection depends on the functions and performance required by a particular QKD implementation. The numerical values in the table represent specific experimental demonstrations rather than fundamental limits of the corresponding platforms.}

%% file: my2.5_Practical_Security_of_Integrated_QKD_Systems.tex
\textcolor{black}{The security of QKD depends on assumptions about the quantum states emitted
by the transmitter and the information accessible to an adversary. Photonic integration does not remove the need to validate these assumptions. Device nonidealities may correlate encoding choices with unintended optical properties, while light injected from the channel may alter calibrated source parameters. We discuss two related implementation-security issues: deviations in state preparation and optical leakage of encoding information.}

\paragraph{\textcolor{black}{State-preparation flaws and manipulation}}
\textcolor{black}{In high-speed SOI and InP modulators, changes in the imaginary part of the waveguide refractive index accompanying phase modulation can produce modulation-dependent loss. The resulting correlation between optical intensity and phase or polarization settings must be accounted for in the security analysis. Li et al.\cite{li2018secure} proposed a post-selection method to tolerate phase- and polarization-dependent loss. At the device level, Sibson et al.\cite{sibson2017integrated} mitigated this effect by using thermo-optic phase shifters to bias the interferometer and limiting the phase swing of carrier-depletion modulators to $\pi/2$. Huang et al.\cite{huang2022experimental} characterized polarization-dependent loss in fiber- and silicon-based polarization modulators and demonstrated decoy-state BB84 with rigorous finite-key security over fiber links of up to 75~km.}

\textcolor{black}{State preparation can also be altered by externally injected light. Huang et al.\cite{huang2020laser} showed that laser damage can permanently reduce the attenuation of certain fiber-optic attenuators, increasing the emitted mean photon number beyond its calibrated value. In an InP transmitter chip, Ruzhitskaya et al.\cite{ruzhitskaya2020laser} observed that the spot-size converter at the fiber--chip interface failed first, interrupting optical coupling and acting as an optical fuse that protected downstream components. This protective behavior remains to be assessed across other material platforms and packaging schemes. Beyond permanent damage, Kang et al.\cite{kang2025femtosecond} demonstrated that femtosecond-pulse injection can exploit two-photon absorption in silicon intensity modulators to manipulate decoy-state intensities, causing the secure key rate to be overestimated.}

\textcolor{black}{Lithium-niobate devices are also susceptible to illumination-induced changes through the photorefractive effect. Ye et al.\cite{ye2023induced} demonstrated controllable attenuation changes with only several nanowatts of injected light, while Lu et al.\cite{lu2023hacking} exploited this effect to recover the complete final key from an unprotected MDI-QKD system. Mao et al.\cite{mao2026hacking} extended the analysis to lithium-niobate waveguide variable optical attenuators (VOAs), showing numerically that low-power visible-light injection can invalidate key-rate estimation in one-way CV-QKD and CV-MDI-QKD.}

\paragraph{\textcolor{black}{Optical leakage of encoding information}}
\textcolor{black}{Encoding information may escape through optical fields other than the intended quantum signals. In a Trojan-horse attack, an eavesdropper injects probe light and measures its back-reflections to infer the transmitter's encoding settings. Tan et al.\cite{tan2021chip} found that an SOI polarization-encoded transmitter exhibited lower reflectivity than the fiber-based implementation tested, increasing the probe photon number required to obtain comparable information. In a subsequent preprint, J\"ohlinger et al.\cite{johlinger2024physical} investigated InP-based MDI-QKD chips and showed that a monitor photodiode combined with sufficient optical isolation can detect high-power probing. Their analysis also highlighted the importance of modulator placement and switching time relative to reflective components.
Optical leakage can also arise from emission generated within the chip. Li et al.\cite{li2026security} showed that electrically biased p--n-junction VOAs emit unintended luminescence near 1107~nm, spectrally separated from the C-band quantum signals. This parasitic emission creates a potential side channel outside the quantum-signal band.\\}

\textcolor{black}{Overall, integrated devices may give rise to deviations in state preparation and leakage of encoding information. Secure implementations should therefore quantify these effects, include residual flaws and leakage in the security analysis, and employ appropriate isolation, filtering, and monitoring.}

%% file: my2.6_Transition_from_chip-level_QKD_demonstration_to_field-deployable_QKD_terminal.tex
\textcolor{black}{Moving from a QKD photonic chip to a deployable terminal requires more than transferring a laboratory circuit into a package. Established processes from classical optical transceivers provide a practical foundation: laser and detector attachment, fiber-array coupling, wire bonding or flip-chip interconnection, thermal control, automated optical alignment, and wafer-level testing can all be adapted to quantum photonic modules \cite{luo2023recent}. These processes offer a route to repeatable assembly and scalable manufacturing, but their suitability must be evaluated using QKD-specific criteria. Packaging loss that is tolerable in a classical optical link can substantially reduce the secret-key rate or transmission reach of a QKD link. Likewise, alignment drift, polarization-dependent loss, parasitic reflections, and temperature-dependent circuit responses can alter the optical states or noise levels assumed in a security analysis.}

\textcolor{black}{At the transmitter, the relevant specification extends beyond the modulation bandwidth and output power commonly reported for classical devices. The laser, modulator, driver, and QRNG-to-modulator control chain must jointly prepare the intended quantum states and decoy intensities with sufficient accuracy and stability. Electrical waveform distortion, timing skew, modulator nonlinearity, and state-dependent loss may create unintended correlations between the encoded bit or basis and other observable properties of the emitted pulses. Optical leakage and back-reflections also require characterization, particularly when integrated sources, modulators, and fiber interfaces share a compact package. Consequently, the required driver voltage range, bandwidth, and timing precision should be set by the protocol and chip architecture, while residual preparation imperfections should be measured after packaging and incorporated into the applicable security model. Real-time FPGA or ASIC control and QRNG integration are further needed to sustain operation outside a laboratory setup \cite{paraiso2021photonic}.}

\textcolor{black}{At the receiver, the engineering priorities depend on the detection architecture. DV-QKD terminals using single-photon detectors must maintain detection efficiency, dark-count probability, timing response, and channel uniformity after optical and electrical assembly; SNSPD-based receivers additionally require reliable cryogenic and readout interfaces. Coherent CV-QKD receivers instead depend on balanced photodetection, low-noise transimpedance amplification, adequate common-mode rejection, linear data acquisition, and stable shot-noise calibration to estimate excess noise accurately. Across both approaches, wafer-level screening, assembly yield, environmental and aging tests, power consumption, and reproducible optical and electrical interfaces are needed to determine whether chip-level results translate into field-ready modules. Reporting these properties under representative operating conditions would make it easier to compare integrated QKD demonstrations and to identify which device improvements matter most for network deployment.}

%% file: my3_QKD_in_Network-PHY.tex

Advancing QKD technologies beyond lower-layer device and component development, and further integrating them into higher layers of optical networks, such as multi-node physical transmission, network control and scheduling, and service-layer operation, has become a major research direction in the field. Such integration is also a key prerequisite for enabling the scalable deployment and practical application of QKD technologies within existing network architectures and operational environments.

\begin{figure}[!t] 
\centering
\includegraphics[width=\textwidth]{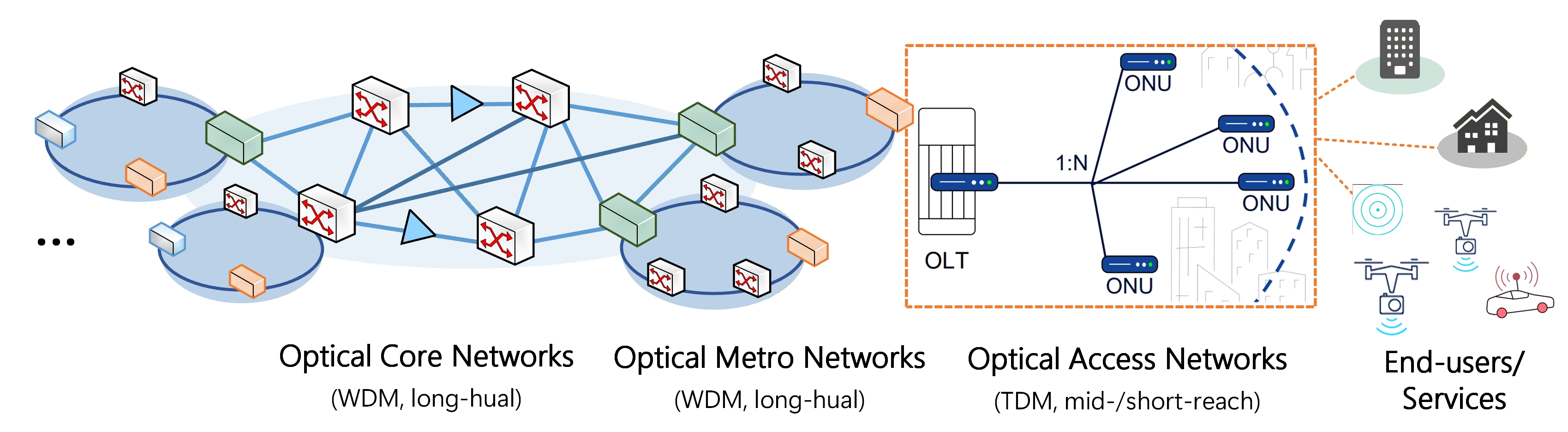}
\caption{Schematic of a general optical network hierarchy, including core, metro, and access network segments. Core networks interconnect cities through long-haul amplified fiber links, metro networks provide intra-city aggregation and connectivity, and PONs serve as cost-effective P2MP optical access networks close to end-users.}
\label{fig:NetworkAll}
\end{figure}

\begin{figure}[!t]   
\centering
\includegraphics[width=0.95\textwidth]{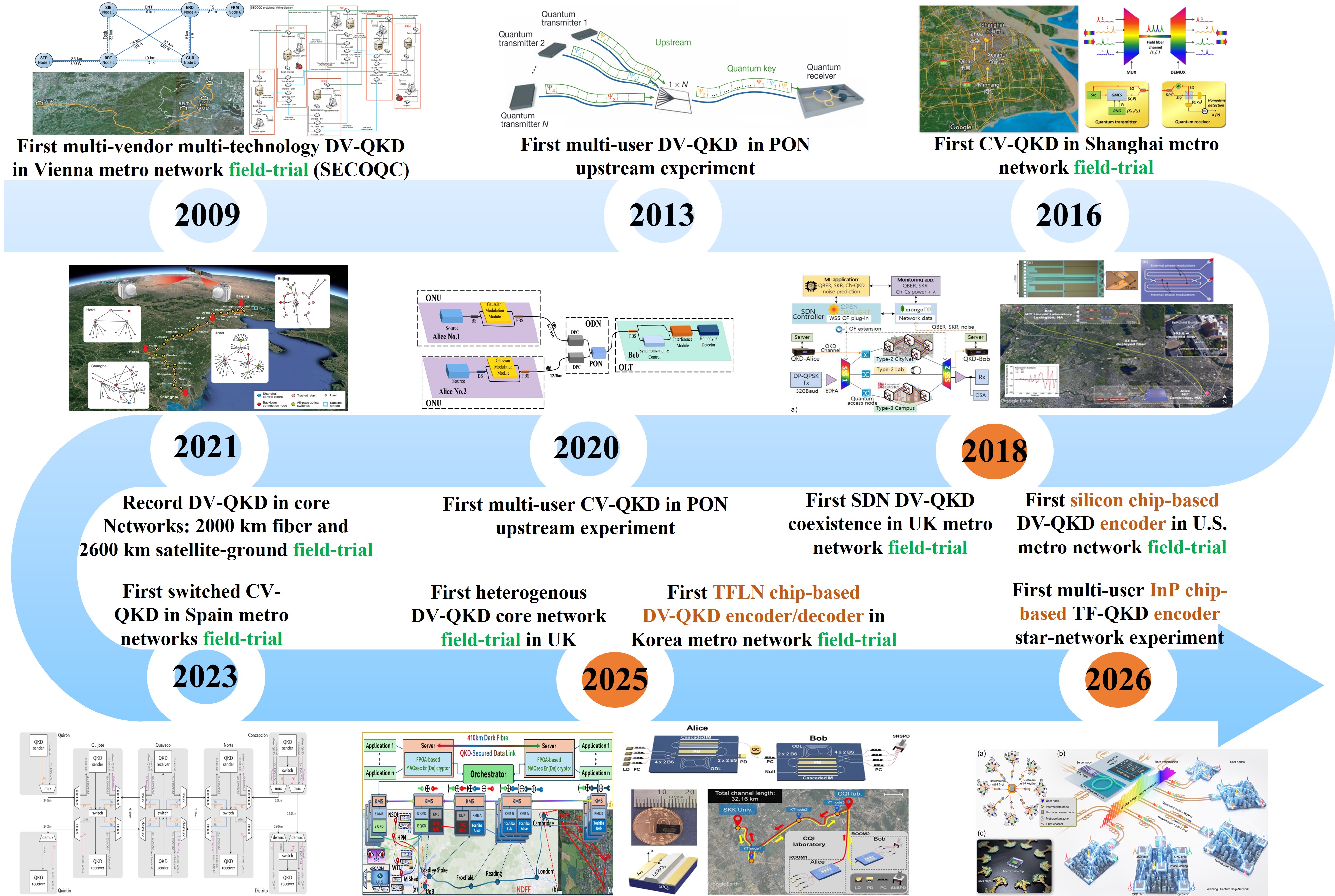}
\caption{Selected milestones of different QKD technologies integration into optical core networks, metro networks and passive optical networks. The networks illustrate from the first DV-QKD metro network field-trial (SECOQC) in 2009 \cite{peev_secoqc_2009} first DV-QKD in access networks in 2013 \cite{frohlich_quantum_2013}, first CV-QKD metro field-trial in 2016 \cite{huang_field_2016}, first SDN-enabled DV-QKD in UK metro networks re-configuration field-trial in 2018 \cite{ou2018FieldTrialMachine}, first CV-QKD transmission in access networks in 2020 \cite{huang_experimental_2020}, a recorded DV-QKD core networks field-trial with super long-haul fiber and free-space transmission in 2021 \cite{chen2021integrated}, a switched CV-QKD metro network field-trial in 2023 \cite{brunner_demonstration_2023}, and a heterogeneous DV-QKD core network field-trial in 2025 \cite{OFC2025}. Furthermore, the networks trial based on integrated QKD chips are firstly launched in 2018, where a first silicon chip-based DV-QKD encoder in the U.S. metro network field-trial \cite{PhysRevX.8.021009} was demonstrated; then in 2025, the first TFLN chip-based DV-QKD encoder and decoder pair was  demonstrated in the Korea metro network \cite{heo2025chip}; in 2026, the first multi-user InP chip-based TF-QKD encoders were tested in a lab star-network structure \cite{zheng2026large}.}
\label{fig:QKD-AllNetwork-Progress}
\end{figure}

Current optical networks are built upon a set of mature network architectures and enabling technologies, as briefly indicated in Fig. \ref{fig:NetworkAll}. These include inter-city core networks for long-haul transmission, typically supported by wavelength-division/dense wavelength-division multiplexing (WDM/DWDM) technologies and optical amplifiers; metro-scale networks for medium- to long-reach transmission, usually enabled by dynamic optical switching and optical add/drop multiplexing; and short- to medium-reach optical access networks, commonly implemented using PON architectures with large splitting ratios, multi-user connectivity, and stringent cost requirements. Accordingly, different optical network architectures, deployment scenarios, and associated enabling technologies require dedicated studies on QKD integration mechanisms and implementation strategies. As summarized in Fig. \ref{fig:QKD-AllNetwork-Progress}, recent progress has been made in integrating QKD into optical core, metro, and access networks. These developments are reviewed in the following subsections.

Although these developments have laid important foundations for practical QKD deployment in optical networks, network-level demonstrations based on integrated QKD remain scarce. Most chip-based QKD experiments still focus on point-to-point network link transmission between a single chip-based QKD transmitter–receiver pair, without sufficiently addressing network-level features such as network topology, multi-node routing/network reconfiguration functionality, or multi-user QKD interconnections. Further advances in this direction are therefore essential for enabling scalable manufacturing, compact system implementation, and cost-effective deployment of QKD technologies.


%% file: my3.0_QKD_Field-Trial.tex

The practical value of chip-based QKD ultimately depends on its ability to operate under real-world network conditions. Significant progress in field deployment has been demonstrated with discrete-component QKD systems, spanning metropolitan-scale networks, long-haul intercity twin-field links exceeding 500~km~\cite{Chen2021TF}, and the coexistence of QKD with Tb/s-class classical traffic over deployed fiber~\cite{Wu2025MCF}. Building on these advances, chip-based integrated QKD has also been validated under real-world conditions. Nevertheless, most reported chip-based QKD experiments are still restricted to point-to-point link transmission between a single QKD transmitter–receiver pair, mainly in the field-deployed optical metro network scenarios. Depending on the specific implementation, these demonstrations may employ an integrated QKD encoder or both integrated encoder and decoder, which can be referenced from Table \ref{lab_DV}.

\begin{figure}[!b]  
\centering
\includegraphics[width=0.99\textwidth]{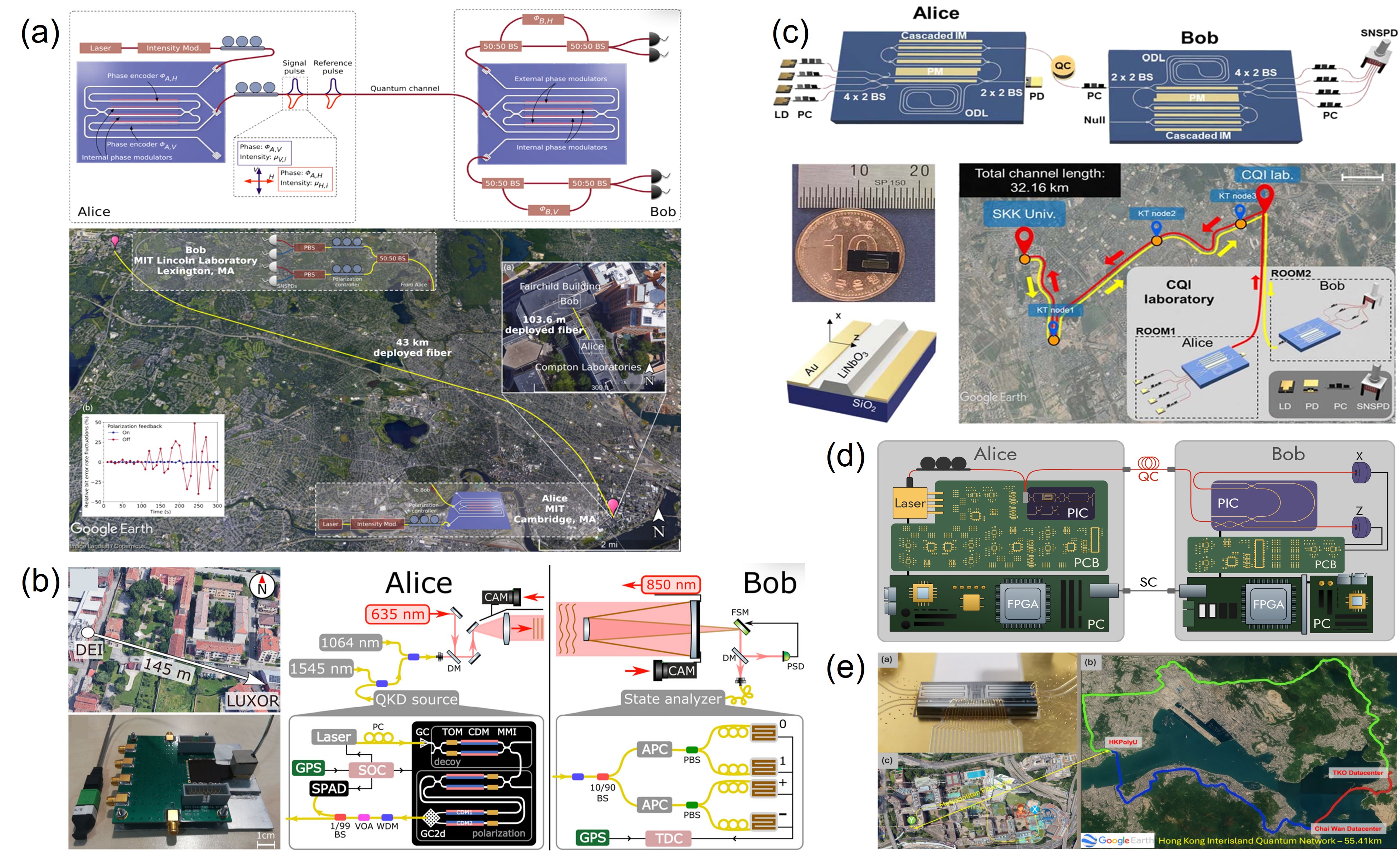}
\caption{Point-to-point field-trial of chip-based single QKD transmitter–receiver pair over deployed optical networks: (a) first integrated silicon-based DV-QKD encoder shows 43 km metro network dark fiber transmission in Massachusetts, USA \cite{PhysRevX.8.021009}; (b) first integrated silicon-based DV-QKD encoder in a 145-m free-space field link in Padua, Italy \cite{avesani2021full}; (c) first TFLN-based DV-QKD encoder and decoder transmission over a 32.16-km metro fiber link in Korea \cite{heo2025chip}; (d) schematic of the first PIC equipped DV-QKD encoder and decoder prototype, transmitting a in 4~km metro fiber in Geneva \cite{Pereira2026}; (e) chip-based DV-QKD encoder transmission in 55.41-km Hongkong metro network \cite{Wang2026HongKQ} .
}
\label{fig_Field-Deployed}
\end{figure}

In 2018, D. Bunandar \textit{et al.}~\cite{PhysRevX.8.021009} reported the first field-trial of a silicon-photonic polarization-based DV-QKD system over metropolitan fiber in Massachusetts, U.S., as shown in Fig.~\ref{fig_Field-Deployed}(a). With an integrated QKD encoder implementing the decoy-state BB84 protocol, the system achieved an SKR of 157~kbps over 43~km, confirming that integrated photonic chips can preserve quantum-state fidelity under real-world environmental perturbations. In 2021, M. Avesani \textit{et al.}~\cite{avesani2021full} further demonstrated the first silicon-photonic integrated DV-QKD encoder in a full-daylight free-space QKD experiment at 1550~nm. Fig.~\ref{fig_Field-Deployed}(b) shows, based on the polarization decoy-state BB84 protocol, the system operated over a 145-m outdoor link in Padua, Italy, and maintained stable performance for eight consecutive hours under direct sunlight. This is the first application of a silicon photonic chip to real-world daytime free-space QKD.

Very recently, in 2025, H. Heo \textit{et al.}~\cite{heo2025chip} extended chip-based DV-QKD to a monolithically TFLN platform comprising both encoder and decoder chips. As shown in Fig.~\ref{fig_Field-Deployed}(c), a field-trial of time-bin and phase decoy-state BB84 transmission between the integrated encoder and decoder was demonstrated over a 32.16-km metropolitan fiber link in Korea, passing through three commercial network nodes. The system achieved a QBER of 0.58\%, representing the first field demonstration of an integrated TFLN QKD chip.

In 2026, M. Pereira \textit{et al.}~\cite{Pereira2026} reported a photonic integrated circuit (PIC)-based time-bin decoy-state DV-QKD encoder–decoder prototype operating at 1.25~GHz, as shown in Fig.~\ref{fig_Field-Deployed}(d). The system was integrated into standard 19-inch rack units and achieved stable key exchange over 4~km of deployed Geneva metropolitan fiber for approximately 12 consecutive day–night cycles, marking an important step toward industrially deployable integrated QKD hardware. At the similar time, X. Wang \textit{et al.}~\cite{Wang2026HongKQ} deployed a silicon-photonic polarization-encoded DV-QKD system in the Hong Kong metro network as shown in Fig.~\ref{fig_Field-Deployed}(e). The system operated at 1.25~GHz using the decoy-state BB84 protocol and transmitted over a 55.41-km metropolitan fiber loop with 27.7~dB loss. With active polarization tracking, the silicon-on-insulator (SOI)-based QKD encoder chip achieved an SKR of 45.73~kbps during a continuous two-hour field test.

%% file: my3.1_QKD_in_Core.tex

\paragraph{QKD in Core Networks} 
Inter-city long-haul core networks represent one of the earliest network scenarios investigated for QKD deployment. They mainly target long-haul node interconnection across city boundaries. the coverage of which typically extending from hundreds to thousands of kilometers, depending on if they are accommodating regional/inter-city core networks of 100-1000 km, or long-haul core/national backbone networks of 1000-3000 km, or ultra-long-haul backbone link of over 3000 km. Therefore, it requires the system to overcome the severe link loss induced by hundreds of kilometers of fiber transmission, where trusted nodes are therefore commonly employed to extend the QKD transmission distance. In conventional long-haul core networks, optical amplifiers are widely used to support long-distance transmission of classical optical services. As a result, DV-QKD approach that better supports long-distance transmission dominates in the core network, and current QKD transmission are usually implemented by dedicated fiber deployments. Recent progress of QKD in core networks are summarized and compared in the Table \ref{Table:Core}. 


\begin{table}[!t]  
\centering
\caption{Performance summary of QKD in long-haul core networks}
\label{Table:Core}
\footnotesize
\setlength{\tabcolsep}{2pt}   
\newcolumntype{M}[1]{>{\RaggedRight\arraybackslash}m{#1}}

\begin{tabular}{@{}
M{0.7cm}   
M{0.9cm}   
M{1.0cm}   
M{1.1cm}   
M{2.0cm}   
M{1.5cm}   
M{2.5cm}   
M{2.3cm}   
@{}}

\toprule

\textbf{Year Ref.} & 
\textbf{Field Trial} & 
\shortstack[l]{\textbf{Nodes}\\\textbf{Num.}} &
\shortstack[l]{\textbf{QKD}\\\textbf{Multi-}\\\textbf{vendor}} & 
\shortstack[l]{\textbf{QKD}\\\textbf{Multi-}\\\textbf{technology}} & 
\shortstack[l]{\textbf{Link}\\\textbf{Coverage}\\\textbf{(km)}} & 
\shortstack[l]{\textbf{SKR}\\\textbf{(kbps)}}& 
\shortstack[l]{\textbf{Encrypted}\\\textbf{Service}} \\

\midrule

2021 \cite{chen2021integrated} &
China &
\shortstack[l]{32;\\2$^{a}$} &
$-$ &
\shortstack[l]{Decoy-state\\BB84} &
\shortstack[l]{$>$2000;\\$>$2600$^{a}$} &
\shortstack[l]{28.1-235.4;\\1.1-47.8$^{a}$} &
\shortstack[l]{Video, audio, text,\\fax, bank data}
\\[2pt]
\midrule

2025 \cite{OFC2025} &
UK &
6 &
2 &
\shortstack[l]{COW, BBM92,\\Decoy-state\\BB84} &
\shortstack[l]{23.6-128.6} &
\shortstack[l]{0.649-9.72} &
\shortstack[l]{Video, MRI-\\medical data}
\\[2pt]
\midrule

2026 \cite{zheng2026large} &
$-$ &
20 &
$-$ &
\shortstack[l]{TF-QKD$^{b}$} &
\shortstack[l]{204;\\370 } &
\shortstack[l]{$\sim$ 10$^{-5}$ bits/pulse$^{c}$;\\
$\sim 10^{-7}$-$10^{-6}$\\bits/pulse$^{d}$} &
$-$
\\[2pt]

\bottomrule         
\end{tabular}
\begin{tablenotes}
\footnotesize
\item[a]Space-to-ground optical node/link coverage/secure key rate.
\item[b]InP chip-based laser encoder.
\item[c, d]Estimated from Fig. 4e and Fig. 4f in \cite{zheng2026large}, respectively.
\end{tablenotes}
\end{table}

\begin{figure}[!b] 
    \centering           
    \includegraphics[width=\textwidth]{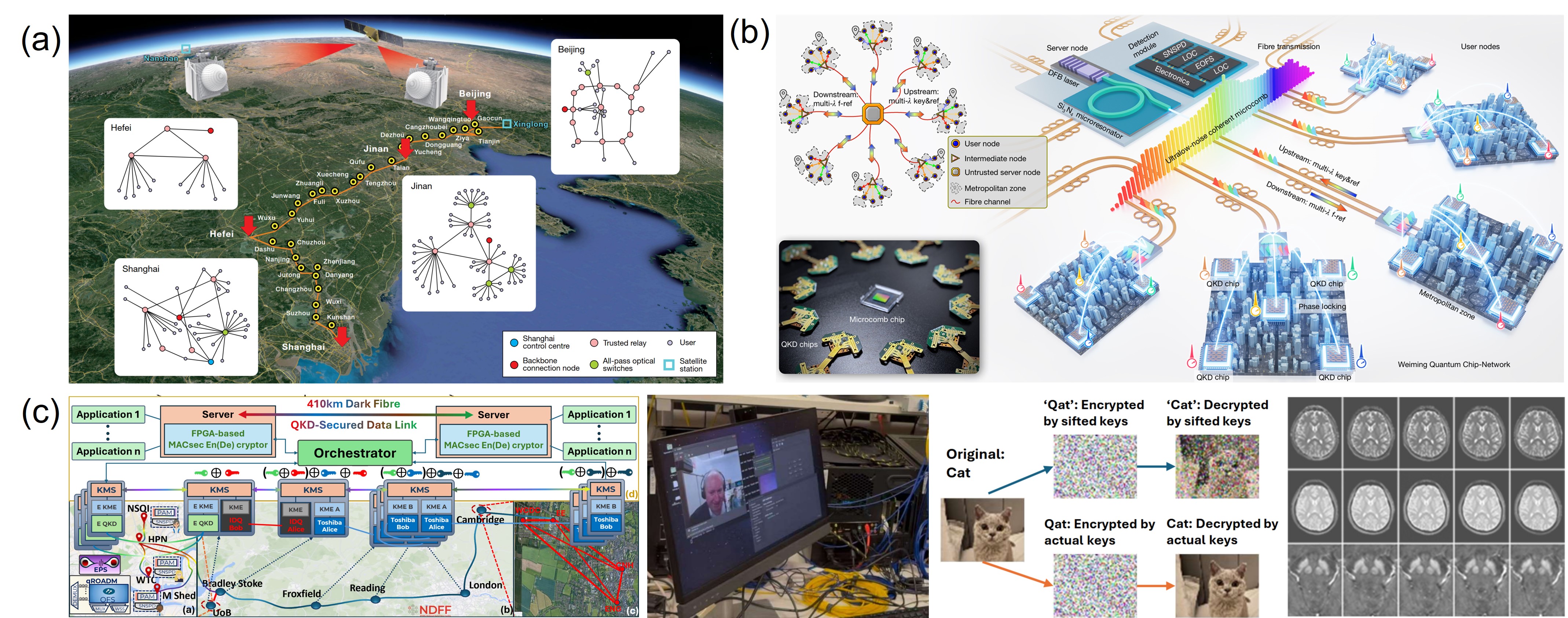} 
    \caption{QKD in core networks: (a) space–ground quantum inter-city network field-trial in China \cite{chen2021integrated}; (b) first integrated InP-based TF-QKD encoder chips for 10 user-pairs \cite{zheng2026large}; and (c) heterogeneous QKD inter-city connection field-trial with network orchestrator in UK \cite{OFC2025}.} 
    \label{fig:QKD-Core-all}    
\end{figure}

In 2021 as shown in Fig. \ref{fig:QKD-Core-all} (a), Y. Chen \textit{et al}. demonstrated the Decoy-state BB84 polarization-encoding QKD transmission in the world’s first space–ground quantum inter-city core network, which consists of a 2000-km fiber backbone link and a 2600-km satellite-to-ground free-space link \cite{chen2021integrated}. The fiber backbone interconnected four quantum metropolitan networks located in four different cities, comprising 32 trusted relay nodes and serving more than 150 user nodes. Encrypted video and voice communication services were also demonstrated in field trials, with their security assessed against photon-number-splitting and detector-blinding attacks.

In 2025, R. Yang \textit{et al}. demonstrated a nationwide inter-city field-deployed network in Fig. \ref{fig:QKD-Core-all} (c), interconnecting two quantum metropolitan networks in heterogeneous DV-QKD protocols \cite{OFC2025}, including Toshiba decoy-state BB84 and ID Quantique COW-based QKD systems. A centralized orchestrator-based control-layer key management system (KMS), compatible with ETSI-014 standard, was implemented to coordinate encryption, key refreshing, and key relay through trusted intermediate nodes, enabling secure multi-hop end-to-end key distributions over 410 km. Quantum-secured real-time video conferencing and 7.9 GB inter-city Magnetic Resonance Imaging (MRI) data transmission were also demonstrated, achieving up to 8.09 Gbps throughput, below $1\%$ frame loss, and 4.69 $ms$ latency.

In 2026, a very recent work by Y. Zheng \textit{et al}. shows the first InP chip-based TF-QKD encoders, targeting long-haul core network transmission in a star-topology in a lab-scale experiment \cite{zheng2026large}, shown in Fig. \ref{fig:QKD-Core-all} (b) . According to the TF-QKD principle, such network consists of a central node that performs server-like functions, while the remaining nodes operate as client nodes and establish independent links with the central node. This work showed for the first time, 10 pair of integrated TF-QKD encoders (at client nodes) transmission to one server node, and can support 10 user-pairs working on WDM wavelengths through the server node integrated micro-comb laser source, spanning over 204 km (2 $\times$ 102 km) and 370 (2 $\times$ 185 km) km fiber spool.

%% file: my3.1_QKD_in_Metro.tex

\paragraph{QKD in Metropolitan Networks} 
Compared with core networks, metropolitan networks place stronger emphasis on multi-node capabilities, including add/drop operations, optical switching, and reconfigurable optical add-drop multiplexer (ROADM)-based reconfiguration, rather than extensive amplification or ultra-large-scale traffic grooming. They generally span tens to hundreds of kilometers and mainly cover intra-city areas, serving as an intermediate layer between long-haul core networks and optical access, edge/city data-center, and metropolitan aggregation networks. Accordingly, QKD \textcolor{black}{incorporation} in metro networks should focus more on routing flexibility, node re-configurability, and cost-effective deployment.

\begin{table}[htbp]
\centering
\caption{Performance summary of QKD in metropolitan networks}
\label{Table:metro}
\footnotesize
\setlength{\tabcolsep}{2pt}        

\newcolumntype{M}[1]{>{\RaggedRight\arraybackslash}m{#1}}

\begin{tabular}{@{}
M{0.72cm}   
M{1.3cm}   
M{1.2cm}   
M{0.9cm}   
M{1.0cm}   
M{1.90cm}   
M{1.48cm}   
M{1.40cm}   
M{1.9cm}   
@{}}

\toprule

\textbf{Year Ref.} & 
\textbf{Field Trial} & 
\shortstack[l]{\textbf{Coexi-}\\\textbf{stence}} & 
\textbf{Nodes Num.} & 
\shortstack[l]{\textbf{QKD}\\\textbf{Multi-}\\\textbf{vendor}} & 
\shortstack[l]{\textbf{QKD}\\\textbf{Multi-}\\\textbf{technology}} & 
\shortstack[l]{\textbf{Link}\\\textbf{Coverage}\\\textbf{(km)}} & 
\shortstack[l]{\textbf{SKR}\\\textbf{(kbps)}} & 
\textbf{Encrypted Service} \\

\midrule

2009 \cite{peev_secoqc_2009} &
\shortstack[l]{Vienna\\Austria} &
$-$ &
\shortstack[l]{5\\1$^{a}$} &
3 &
\shortstack[l]{SARG04,\\BB84$^{b}$, COW,\\BBM92, GG02} &
\shortstack[l]{6-85;\\0.08$^{a}$} &
\shortstack[l]{0.6$^{c}$-8;\\17$^{a}$} &
\shortstack[l]{OTP-encrypted\\call, AES-\\encrypted video}
\\[2pt]
\midrule

2011 \cite{sasaki_field_2011} &
\shortstack[l]{Tokyo\\Japan} &
$-$ &
6 &
6 &
\shortstack[l]{SARG04,\\BB84, DPS,\\BBM92} &
\shortstack[l]{1-90} &
\shortstack[l]{0.25-30.4$^{d}$} &
\shortstack[l]{OTP-encrypted\\call and video}
\\[2pt]
\midrule

2016 \cite{huang_field_2016} &
\shortstack[l]{Shanghai\\China} &
3 &
4 &
$-$ &
\shortstack[l]{GMCS\\CV-QKD} &
\shortstack[l]{2.08-37.44} &
\shortstack[l]{0.25-10} &
$-$
\\[2pt]
\midrule

2018 \cite{ou2018FieldTrialMachine} &
\shortstack[l]{Bristol\\UK} &
8 &
3 &
$-$ &
\shortstack[l]{BB84} &
\shortstack[l]{1-8.6} &
\shortstack[l]{0.018-0.4} &
$-$
\\[2pt]
\midrule

2020 \cite{joshi_trusted_2020} &
\shortstack[l]{Bristol\\UK} &
$-$&
8 &
$-$ &
\shortstack[l]{BBM92}  &
\shortstack[l]{0.463-12.6} &
\shortstack[l]{$<0.3$} &
$-$
\\[2pt]
\midrule

2021 \cite{yang_all_2021} &
\shortstack[l]{Jinan\\China} &
$-$ &
5 &
$-$ &
\shortstack[l]{BB84} &
\shortstack[l]{0.005-21.46} &
\shortstack[l]{2.6-35.2} &
$-$
\\[2pt]
\midrule

2023 \cite{brunner_demonstration_2023} &
\shortstack[l]{Madrid\\Spain} &
Multiple &
7 &
$-$ &
\shortstack[l]{CV-QKD} &
\shortstack[l]{3.9-24.2} &
\shortstack[l]{0.01-17} &
$-$
\\[2pt]
\midrule

2026 \cite{zhu_lightgbm-assisted_2026} &
$-$ &
3 &
2 &
$-$ &
\shortstack[l]{BB84} &
\shortstack[l]{20-40} &
\shortstack[l]{$\sim$ 21} &
$-$
\\[2pt]
\midrule

2026 \cite{Wang2026HongKQ} &
\shortstack[l]{Hongkong\\China} &
$-$ &
3 &
$-$ &
\shortstack[l]{BB84$^{d}$} &
\shortstack[l]{55.41} &
\shortstack[l]{45.73} &
$-$
\\[2pt]
\midrule

2026 \cite{lecaron_quantum_2026} &
\shortstack[l]{Nice\\France} &
$-$&
4 &
$-$ &
\shortstack[l]{Energy-time\\entanglement} &
\shortstack[l]{19.2-48.2} &
\shortstack[l]{0.018-\\0.175} &
$-$
\\[2pt]

\bottomrule         
\end{tabular}
\begin{tablenotes}
\footnotesize
\item[a]Free-space optical node/link coverage/secure key rate.
\item[b]Decoy-state BB84 DV-QKD contains: phase-encoded and polarization encoded types.
\item[c]Estimated from Fig. 11 in \cite{peev_secoqc_2009}.
\item[d]Silicon chip-based encoder.
\end{tablenotes}
\end{table}

\begin{figure}[htpb]
\centering
\includegraphics[width=\textwidth]{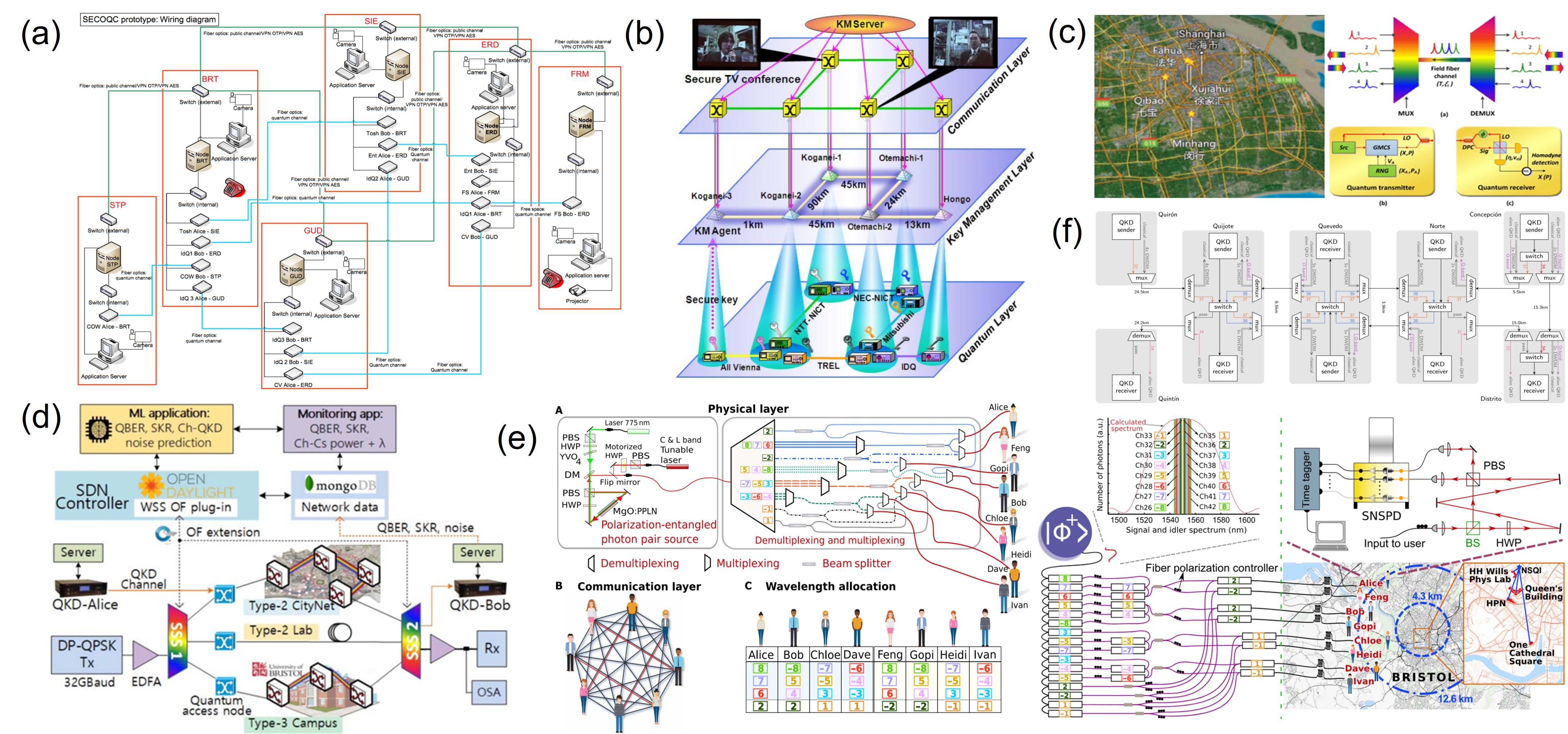}
\caption{DV- and CV-QKD in metro networks: (a) SECOQC multi-vendor multi-technology QKD network prototype in Vienna \cite{peev_secoqc_2009}; (b) layered key-management architecture of the Tokyo QKD network\cite{sasaki_field_2011}; (c) QKD-classical coexistence in Shanghai metro network\cite{huang_field_2016}; (d) QKD-classical coexistence in Bristol metro network\cite{ou2018FieldTrialMachine}; (e) trusted node–free 8-user QKD in Bristol metro network\cite{joshi_trusted_2020}; (f) switched CV-QKD metro network in Madrid\cite{brunner_demonstration_2023}.}
\label{fig:QKD-Metro-All}
\end{figure}

\textcolor{black}{As summarised in Tab. \ref{Table:metro},} the application of QKD in metropolitan-area networks was pioneered by M. Peev \textit{et al} as shown in Fig. \ref{fig:QKD-Metro-All} (a). through the Vienna SECOQC field trial in 2009 \cite{peev_secoqc_2009}. This trusted-node network comprised 5 fixed optical nodes and 1 free-space node, and demonstrated the first multi-vendor, multi-technology QKD metro network, integrating 6 QKD systems. The generated keys were used to support a one-time-pad (OTP)-encrypted conference call and an advanced encryption standard (AES)-256-encrypted video conference, with key refreshing every $20~\mathrm{s}$ and a key consumption rate of 36 bytes/s. Following a similar architecture, M. Sasaki \textit{et al}. deployed the Tokyo QKD network in 2011 \cite{sasaki_field_2011}, consisting of six nodes across four locations and incorporating heterogeneous QKD protocols. Building on the SECOQC three-layer decoupled architecture as shown as in Fig. \ref{fig:QKD-Metro-All} (b), the Tokyo network further introduced a centralized key management system, key management agents, and standardized application interface to support network-wide monitoring, resource scheduling, and multi-vendor interoperability. It also demonstrated an one-time pad (OTP)-encrypted live video conference at $128~\mathrm{kbps}$ over 45 km of field fiber using keys stored through the KMAs.

In 2016, D. Huang \textit{et al}. reported the first CV-QKD field trial in a four-node metropolitan network over commercial optical infrastructure \cite{huang_field_2016}. The network comprised 6 optical links and coexisted with three C-band classical channels via WDM multiplexing/de-multiplexing as in Fig. \ref{fig:QKD-Metro-All} (c). This work examined excess-noise in real metro-field environments, where 4 links achieved average SKRs of 0.25, 2, 6, and 10 kbps, respectively, while the other two failed to generate secure keys due to excessive noise. In 2020, S. K. Joshi \textit{et al}. demonstrated a fully connected QKD metro network across Bristol without active switching or trusted nodes \cite{joshi_trusted_2020}. From Fig. \ref{fig:QKD-Metro-All} (e), based on wavelength- and beam-splitter-multiplexed polarization-entangled photon pairs and the BBM92 protocol, the network enabled simultaneous secure connections among all 28 user pairs of eight users.‌ In 2021, Y. Yang \textit{et al}. proposed a post quantum computing PQC authenticated all-optical QKD metro network \cite{yang_all_2021}, enabling trusted relay nodes to be replaced by transparent all-optical switching nodes to reduce operation and maintenance costs while enhancing security. The field trial verified a 5-node metro network supporting 7 QKD user-pairs, implemented using commercial polarization-encoded decoy-state BB84 DV-QKD systems.

The intrinsic optical-switching functionality of metro networks was not demonstrated in the previous works over QKD systems. In 2023, CV-QKD modules were demonstrated in the Madrid field-trial network to support any-to-any switched QKD connectivity through ROADM or DWDM-based optical switching and reconfiguration \cite{brunner_demonstration_2023}. The network comprised 7 commercial nodes, with 5 QKD transmitter/receiver pairs enabling up to 36 operational QKD lightpaths via cascaded ROADMs as shown in Fig. \ref{fig:QKD-Metro-All} (f). Owing to the low classical launch powers below 0 dBm and mostly sub-10-km link distances, Raman noise was reported to be negligible.

Coexistence of QKD and classical optical signals over the same fiber is becoming a practical deployment approach, particularly in metro DWDM networks. However, dynamic add/drop operations of classical channels can induce time-varying noise and QoT fluctuations in coexisting QKD lightpaths, leading to QBER variations and degraded SKR, especially for statically configured QKD systems. To address this issue, Y. Ou \textit{et al}. first demonstrated a field-trial QKD-channel QoT prediction method in the Bristol metro DWDM network in 2018 \cite{ou2018FieldTrialMachine}, where a DV-QKD channel at ITU-T Channel 35 coexisted with eight 32-GBd DP-QPSK classical DWDM channels, as shown in Fig. \ref{fig:QKD-Metro-All} (d). More recently, X. Zhu \textit{et al}. proposed a fast QBER prediction and prediction-assisted adaptive multi-parameter optimization scheme for BB84 DV-QKD systems \cite{zhu_lightgbm-assisted_2026}. By adaptively optimizing the signal and decoy-state intensities together with the reconciliation FEC rate, the scheme reduced the average error-correction efficiency by 17.13 $\%$ to 1.22, approaching the ideal value of 1.0. In 2026, N. Lecaron \textit{et al}. demonstrated an energy–time entanglement QKD field trial in the Nice metro network, achieving an SKR of 175 bps under a total loss of 33.5 dB \cite{lecaron_quantum_2026}.

\paragraph{Summary} \textcolor{black}{The above reported works have mainly demonstrated the transmission link(s) establishment between a single pair or multiple fixed pairs of QKD transmitters and receivers, but have not yet demonstrated the links establishment among different QKD transmitter–receiver pairs, which is usually represented as a typical capability of a communication network that enables of multi-user interconnections or switching.  The current studies have so far} demonstrated multi-node QKD operation in inter-city core networks and metro networks from different network function perspective, such as trusted-node, optical switching, coexistence and adaptive network reconfigurations. This evolution continuously seeks an optimal balance among reducing hardware redundancy, expanding multi-user access scalability, and improving compatibility with classical communication infrastructures, thereby laying a solid technical foundation for future practical quantum metropolitan interconnection infrastructures with high capacity, low cost, and broad network inclusiveness. Meanwhile, the involvement of integrated QKD remains limited. At present, only the works \cite{zheng2026large, Wang2026HongKQ} have reported multi-node transmission demonstrations based on integrated QKD techniques. However, the star topology in \cite{zheng2026large} intrinsically required by the TF-QKD principle may restrict its compatibility with existing classical network topologies, making its practical networking scenarios an important direction for future study.

%% file: my3.2_QKD_in_PON.tex

Optical access networks are widely regarded as the “last-mile” segment of optical fiber networks, interconnecting end users with metro/core networks and playing a critical role in supporting diverse user-end applications and services. Passive optical network (PON) technology is widely adopted for cost-effective optical access deployment due to its passive point-to-multipoint (P2MP) architecture. Mainstream PON systems are required to cover a maximum transmission reach of 20-40 km, depending on different optical power budget classes and splitting ratios. As one of the most widely deployed fiber access infrastructures located close to end-users, PONs are capable of supporting various emerging intelligent network scenarios, such as fiber-to-the-industry , fiber-to-massive-IoT, and fiber-to-mobile-fronthaul/backhaul. Consequently, enhancing the security capabilities of PONs has become increasingly necessary to address the growing security risks introduced by the emerging intelligent applications and network scenarios. Accordingly, the integration of QKD technologies into PONs has attracted increasing research attention.

\begin{figure}[htbp]
\centering
\includegraphics[width=\textwidth]{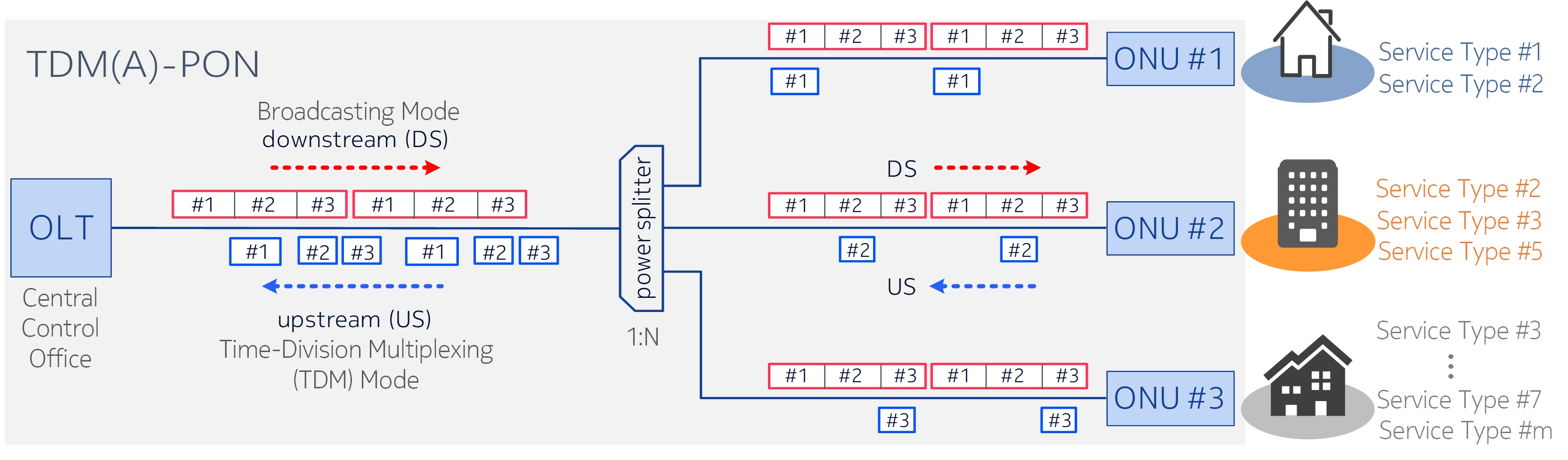}
\caption{The schematic of the mainstream TDM-PON in the P2MP physical-layer structure. In the downstream direction, the OLT broadcasts data to all ONUs, whereas in the upstream direction, ONUs communicate with the OLT in a TDM manner.}
\label{fig:PON-US/DS}
\end{figure}

Compare with other optical networks, PONs have been through multiple generations of technical evolutions while remaining high sensitivity to OPEX/CAPEX constraints, since their first ITU-T standardization in 1998 under G.983.1 BPON and their large-scale deployment from around 2004. Mainstream PONs generally adopt a P2MP tree topology, as shown in Fig. \ref{fig:PON-US/DS}, where a central optical line terminal (OLT) is connected to multiple remote optical network units (ONUs) through passive optical splitters. The OLT at the central office has a relatively complex structure and performs network control, management and scheduling functions, while the ONUs at the user-side are designed and anticipated with simpler structures and functions to support cost-effective large-scale deployment.

In the upstream direction, multiple ONUs share the OLT bandwidth through time-division multiplexing (TDM). In the downstream direction, PON data are broadcast from the OLT to all ONUs, with each ONU selectively receiving its intended traffic. Owing to the P2MP topology, stringent CAPEX/OPEX constraints, legacy compatibility requirements, heterogeneous service demands, and reach limitations of PONs, QKD integration in PONs differs significantly from that in backbone or metropolitan (D)WDM networks. Accordingly, this work reviews existing PON-QKD integration approaches according to the distinct transmission characteristics of downstream and upstream links.

\subsubsection{QKD in PON Upstream}\label{subsubsec-3.2.1}

In the upstream direction, transmission from multiple ONUs to the OLT follows a multipoint-to-point (MP2P) architecture, for which TDM is the mainstream multiplexing scheme. Accordingly, multi-user QKD transmission in the upstream direction must also be adapted to this TDM framework. In such an architecture, the QKD transmitters, i.e., Alice, are deployed at the ONU side, while the shared QKD receiver, i.e., Bob, is located at the OLT. This enables low-complexity and low-cost QKD transmitters at the ONUs, while centralizing the complex and expensive QKD receiver at the OLT, where higher system complexity and cost are more acceptable. The OLT-side Bob can then be shared by multiple ONU-side Alices through TDM. Table \ref{Table:pon-us} summarized the representative researches of DV- and CV-QKD in PON upstream with and without the coexistence of classical PON services channels.

\begin{table}[htbp]
\centering
\caption{Performance summary of QKD in PON upstream networks}
\label{Table:pon-us}
\footnotesize
\setlength{\tabcolsep}{0.8pt}        

\newcolumntype{M}[1]{>{\RaggedRight\arraybackslash}m{#1}}

\begin{tabular}{@{}
M{1.3cm}   
M{2.45cm}   
M{0.9cm}   
M{0.9cm}   
M{2.1cm}   
M{0.9cm}   
M{1.1cm}   
M{1.1cm}   
M{1.0cm}   
M{0.9cm}   
@{}}

\toprule

\shortstack[l]{\textbf{Year}\\\textbf{Ref.}} & 
\shortstack[l]{\textbf{QKD}\\\textbf{Protocol}} & 
\shortstack[l]{\textbf{QKD}\\\textbf{Type}} & 
\shortstack[l]{\textbf{QKD}\\\textbf{User}$^{a}$} & 
\shortstack[l]{\textbf{Coexist-}\\\textbf{ence}} & 
\shortstack[l]{\textbf{PON}\\\textbf{User}} & 
\shortstack[l]{\textbf{Split-}\\\textbf{ter}} & 
\shortstack[l]{\textbf{Max}\\\textbf{Link}\\\textbf{(km)}} & 
\shortstack[l]{\textbf{Link}\\\textbf{Loss}\\\textbf{(dB)}} & 
\shortstack[l]{\textbf{SKR$/$}\\\textbf{User}\\\textbf{(kbps)}} \\ 

\midrule

2013 \cite{frohlich_quantum_2013} &                
\shortstack[l]{Phase BB84} &                      
DV &                                               
2--1 &                                             
$-$ &                                                
$-$ &                                                
1:8 &                                              
\shortstack[l]{19.9} &                             
13.8 &                                            
\shortstack[l]{45.3} \\                       

\shortstack[l]{} &                
\shortstack[l]{} &                      
\shortstack[l]{} &                                               
\shortstack[l]{} &                                             
\shortstack[l]{} &                                                
\shortstack[l]{} &                                                
1:16 &                                              
\shortstack[l]{} &                             
$\sim$17.1 &                                            
\shortstack[l]{$\sim$10$^{b}$} \\                       

\shortstack[l]{} &                
\shortstack[l]{} &                      
\shortstack[l]{} &                                               
\shortstack[l]{} &                                             
\shortstack[l]{} &                                                
\shortstack[l]{} &                                                
1:32 &                                              
\shortstack[l]{} &                             
$\sim$20.2 &                                            
\shortstack[l]{$\sim$1$^{b}$} \\                       

\shortstack[l]{} &                
\shortstack[l]{} &                      
\shortstack[l]{} &                                               
\shortstack[l]{} &                                             
\shortstack[l]{} &                                                
\shortstack[l]{} &                                                
1:64 &                                              
\shortstack[l]{} &                             
$\sim$23.6 &                                            
\shortstack[l]{$\sim$0.1$^{b}$} \\                       

2015 \cite{frohlich_quantum_2015}&                 
\shortstack[l]{Phase BB84} &                      
DV &                                               
2--1 &                                             
\shortstack[l]{GPON} &                             
\shortstack[l]{8} &                                
2:8 &                                              
\shortstack[l]{20} &                               
\shortstack[l]{$\sim$16.4} &                      
\shortstack[l]{$\sim$30$^{c}$} \\                

\shortstack[l]{} &                                 
\shortstack[l]{} &                                 
\shortstack[l]{} &                                 
\shortstack[l]{} &                                 
\shortstack[l]{} &                                 
\shortstack[l]{} &                                 
2:16 &                                            
\shortstack[l]{} &                               
\shortstack[l]{$\sim$19.9} &                            
\shortstack[l]{$\sim$15$^{c}$} \\                        

\shortstack[l]{} &                                 
\shortstack[l]{} &                                 
\shortstack[l]{} &                                 
\shortstack[l]{} &                                 
\shortstack[l]{} &                                 
\shortstack[l]{} &                                 
2:32 &                                            
\shortstack[l]{} &                               
\shortstack[l]{$\sim$23.5} &                            
\shortstack[l]{$\sim$6$^{c}$} \\                        

\shortstack[l]{} &                                 
\shortstack[l]{} &                                 
\shortstack[l]{} &                                 
\shortstack[l]{} &                                 
\shortstack[l]{} &                                 
\shortstack[l]{} &                                 
2:64 &                                            
\shortstack[l]{} &                               
\shortstack[l]{$\sim$26.8} &                            
\shortstack[l]{$\sim$2$^{c}$} \\                        

\shortstack[l]{} &                                 
\shortstack[l]{} &                                 
\shortstack[l]{} &                                 
\shortstack[l]{} &                                 
\shortstack[l]{} &                                 
\shortstack[l]{} &                                 
2:128 &                                            
\shortstack[l]{} &                               
\shortstack[l]{$\sim$30} &                            
\shortstack[l]{0.5} \\                        

2020 \cite{vokic_differential_2020}&               
\shortstack[l]{DPS} &                              
DV &                                               
1--1 &                                             
\shortstack[l]{GPON} &                             
\shortstack[l]{2} &                                
2:16 &                                             
\shortstack[l]{13.5} &                             
\shortstack[l]{$-$} &                      
\shortstack[l]{0.36} \\                  

{} &                                               
{} &                                               
{} &                                               
{} &                                               
\shortstack[l]{NG-PON2} &                          
\shortstack[l]{19} &                               
2:16 &                                             
\shortstack[l]{} &                             
\shortstack[l]{$-$} &                      
\shortstack[l]{0.51} \\                       

2025 \cite{wang_integration_2025}&                 
\shortstack[l]{Polarization BB84} &
DV &                                               
1--1 &                                             
\shortstack[l]{Coherent PON} &                    
\shortstack[l]{32} &                               
1:32 &                                             
\shortstack[l]{20} &                               
\shortstack[l]{$-$} &            
\shortstack[l]{0.175} \\                         

2026 \cite{wang_seamless_2026}&                    
\shortstack[l]{Polarization BB84} &            
DV &                                               
1--1 &                                             
\shortstack[l]{Coherent PON,\\NG-PON2} &     
\shortstack[l]{32} &                               
1:32 &                                             
\shortstack[l]{20} &                               
\shortstack[l]{$-$} &                      
$<$0.125$^{d}$ \\                                                

2020 \cite{huang_experimental_2020}&               
GMCS &                                             
CV &                                               
2--1 &                                             
\shortstack[l]{$-$} &                                
\shortstack[l]{$-$} &                                
1:2 &                                              
\shortstack[l]{12.3} &                             
\shortstack[l]{$\sim$12$^{e}$} &            
\shortstack[l]{22.19} \\                      

2023 \cite{wang_experimental_2023}&                
\shortstack[l]{GMCS} &                             
CV &                                               
2--1 &                                             
\shortstack[l]{$-$} &                                
\shortstack[l]{$-$} &                                
1:2 &                                              
\shortstack[l]{25} &                               
8 &                                             
\shortstack[l]{175} \\                        

2023 \cite{xu_round-trip_2023}&                    
GMCS &                                             
CV &                                               
2--1 &                                             
\shortstack[l]{$-$} &                                
\shortstack[l]{$-$} &                                
1:8 &                                              
\shortstack[l]{30} &                               
\shortstack[l]{$-$} &                    
\shortstack[l]{0.6} \\                         

2024 \cite{xu_integrated_2024}&                    
GMCS &                                             
CV &                                               
3--1 &                                             
\shortstack[l]{$-$} &                                
\shortstack[l]{$-$} &                                
1:8 &                                              
\shortstack[l]{10} &                               
\shortstack[l]{$-$} &                    
\shortstack[l]{0.7} \\                        

2025 \cite{xu_ofdm-based_2025}&                    
GMCS &                                             
CV &                                               
4--1 &                                             
\shortstack[l]{$-$} &                                
\shortstack[l]{$-$} &                                
1:8 &                                              
\shortstack[l]{5} &                               
\shortstack[l]{$-$} &                    
\shortstack[l]{3120} \\                        

\shortstack[l]{} &                    
\shortstack[l]{} &                                             
\shortstack[l]{} &                                               
\shortstack[l]{} &                                             
\shortstack[l]{} &                                
\shortstack[l]{} &                                
\shortstack[l]{} &                                              
\shortstack[l]{25} &                               
\shortstack[l]{} &                    
\shortstack[l]{870} \\                        

\shortstack[l]{} &                    
\shortstack[l]{} &                                             
\shortstack[l]{} &                                               
\shortstack[l]{} &                                             
\shortstack[l]{} &                                
\shortstack[l]{} &                                
\shortstack[l]{} &                                              
\shortstack[l]{40} &                               
\shortstack[l]{} &                    
\shortstack[l]{87.39} \\                        

\bottomrule         
\end{tabular}
\begin{tablenotes}
\footnotesize
\item[a] Number of ONU-Alice to number of OLT-Bob.
\item[b-e]Estimated from Fig. 4(c) in \cite{frohlich_quantum_2013}, Fig. 3(b) in \cite{frohlich_quantum_2015}, Fig. 3(b, d, f, h) in \cite{wang_seamless_2026} and Fig. 2(a) in \cite{huang_experimental_2020}.
\end{tablenotes}
\end{table}

\begin{figure}[htbp]
\centering
\includegraphics[width=\textwidth]{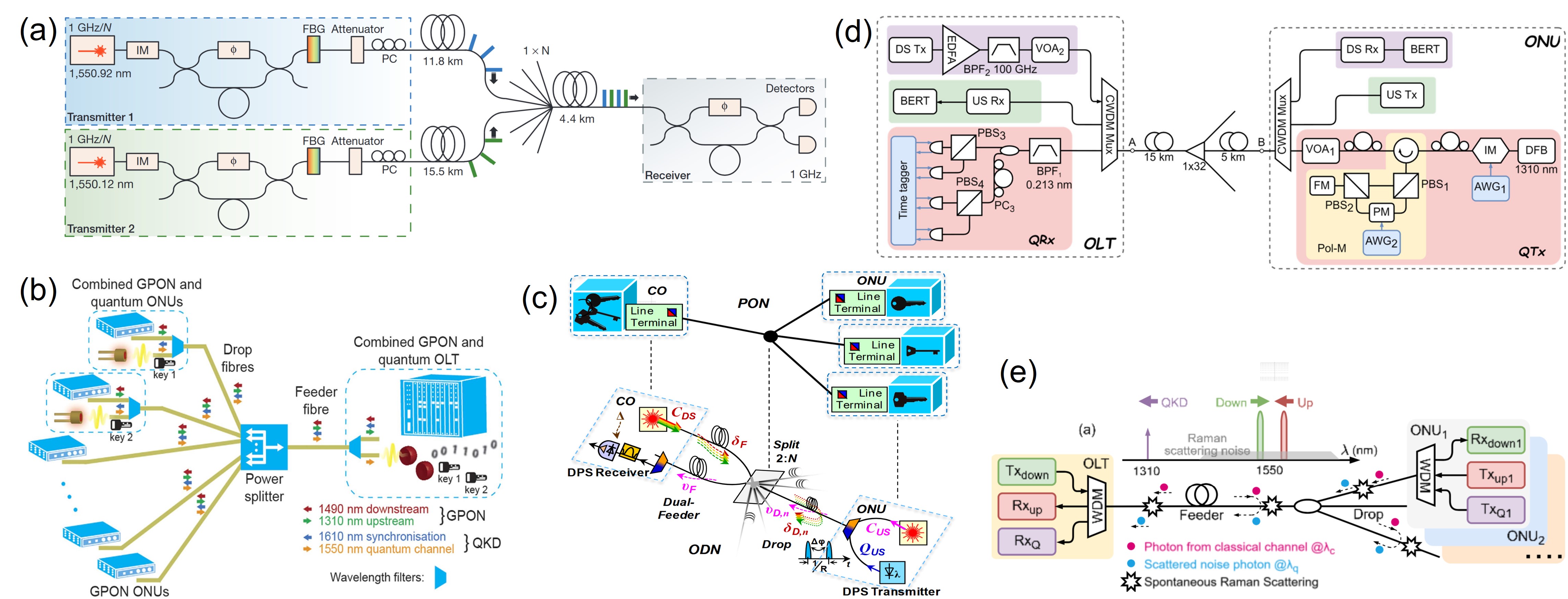}
\caption{Schematic of DV-QKD in PON upstream, (a) first   phase-encoded decoy-state BB84 QKD over PON; (b) first co-fiber transmission of full-power GPON signals with two QKD users in a 2:128 dual-feeder PON; (c) DPS-QKD coexistence in a dual-feeder PON \cite{vokic_differential_2020}; (d) O-band QKD coexistence in a single-feeder 32-user coherent PON \cite{wang_integration_2025}; (e) O-band QKD coexistence in hybrid coherent-PON and NG-PON2\cite{wang_seamless_2026}.}
\label{fig:QKD-PON US-DV All}
\end{figure}

\paragraph{DV-QKD in PON Upstream}
In 2013, B. Fröhlich \textit{et al}. from Toshiba Research Europe first proposed and experimentally demonstrated a phase-encoded decoy-state BB84 DV-QKD scheme over an upstream PON \cite{frohlich_quantum_2013}. Fig. \ref{fig:QKD-PON US-DV All}(a) shows the QKD-only experiment supported two ONU-side Alices sharing one OLT-side Bob in a 1:8 PON architecture, achieving an average SKR of 45.3~kbps over 19.9 km with a total channel loss of 14 dB. Simulations further indicated that positive secure key generation could be maintained under a 1:64 splitting ratio, making this work an early milestone for multi-user QKD-PON studies.

Subsequent studies from Fig. \ref{fig:QKD-PON US-DV All}(b) investigated co-fiber coexistence between QKD and classical PON upstream/downstream channels, with dual-feeder PON architectures adopted to mitigate Raman scattering from classical PON signals. In 2015, B. Fröhlich \textit{et al}. experimentally demonstrated the first co-fiber transmission of full-power GPON signals with two QKD users in a 2:128 dual-feeder access architecture \cite{frohlich_quantum_2015}. One of the feeder fibers carried QKD channels and the other carried classical GPON traffic, while co-fiber transmission was limited to the short drop-fibers near the users. With 8 emulated full-power classical GPON users, the system achieved a per-user SKR of 0.5 kbps over 20 km with 30 dB total loss. In 2020, N. Vokić \textit{et al}. further demonstrated DPS QKD over a dual-feeder PON architecture with one ONU-side Alice and one OLT-side Bob \cite{vokic_differential_2020}. By using a low-cost directly modulated laser for phase modulation at the ONU, the scheme reduced transmitter complexity and supported coexistence with up to 19 carrier-grade classical channels, achieving an SKR of 0.51 kbps over 13.5 km, as in Fig. \ref{fig:QKD-PON US-DV All}(c).

To improve compatibility with future PON infrastructure and reduce deployment cost, coherent PON has been considered as a promising platform for QKD integration. In coherent PON, both upstream and downstream classical signals are allocated in the C-band, naturally leaving the O-band available for QKD transmission and providing strong spectral isolation. In addition, the high receiver sensitivity and reduced launch power enabled by coherent transmission help mitigate Raman noise. Nevertheless, EDFA amplification for classical coherent channels may introduce additional background noise to the QKD channel, which is typically absent in conventional IM/DD PON systems.

In 2025, J. Wang \textit{et al}. first demonstrated the integration of O-band polarization-encoded decoy-state BB84 QKD with C-band coherent PON \cite{wang_integration_2025}. Fig. \ref{fig:QKD-PON US-DV All}(d) shows the experiment validated an upstream one-ONU-Alice to one-OLT-Bob co-transmission scheme over a 20-km, 32-user single-feeder PON, without modifying the existing PON infrastructure or reducing the carrier-grade launch power of classical signals. An SKR of 175 bps was achieved over 20 km with approximately 24 dB link loss under a 1:32 splitting ratio, even with classical launch powers up to 9.2 dBm. In 2026, the same group further extended this scheme in Fig. \ref{fig:QKD-PON US-DV All}(e) to a wavelength-stacked multi-PON scenario by adding four 10-Gb/s NG-PON2 channels multiplexed with the coherent PON channels \cite{wang_seamless_2026}. Despite increasing the total downstream classical launch power to 13.1 dBm, positive key generation was still maintained without additional fiber, PON-architecture modification, or attenuation of classical services.

\begin{figure}[htbp]
\centering
\includegraphics[width=\textwidth]{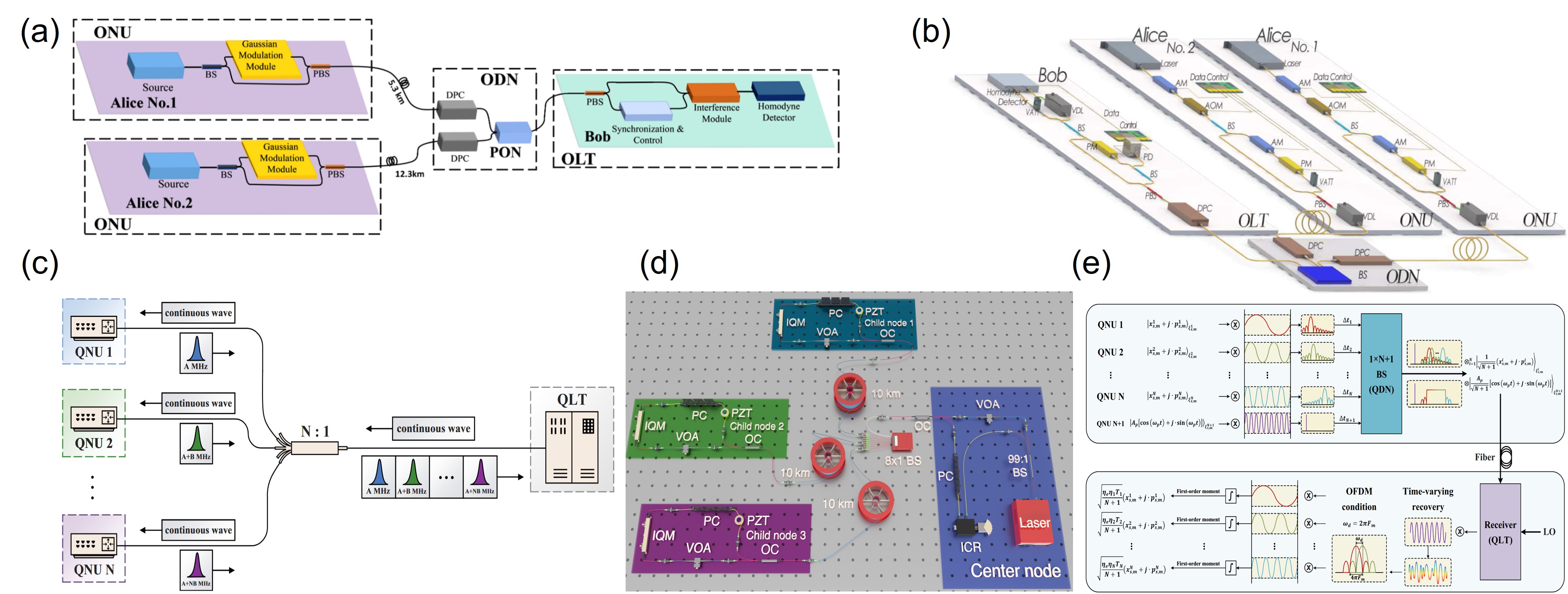}
\caption{Schematic CV-QKD in PON upstream: (a) first CV-QKD in PON upstream with two ONU-side Alices by one OLT-side Bob\cite{huang_experimental_2020}; (b) two-ONU-Alice to one-OLT-Bob multiplexed detection using ODLs \cite{wang_experimental_2023}; (c-d) round-trip multi-user CV-QKD in electrical-domain FDM techniques \cite{xu_round-trip_2023}; (e) multi-user CV-QKD in electrical-domain OFDM techniques \cite{xu_ofdm-based_2025}.}
\label{fig:QKD-PON US-CV All}
\end{figure}

\paragraph{CV-QKD in PON Upstream}
While the aforementioned DV-QKD PON schemes mainly considered co-fiber transmission with classical optical services, upstream CV-QKD PON studies have primarily focused on QKD-only transmission. In 2020, Y. Huang \textit{et al}. first experimentally demonstrated a GG02 GMCS CV-QKD upstream access network with a two-ONU-Alice to one-OLT-Bob architecture \cite{huang_experimental_2020}. From Fig. \ref{fig:QKD-PON US-CV All}(a), optical delay lines were employed to control the arrival times of different users’ quantum signals at the shared OLT-side Bob, enabling a fixed time division multiplexed reception of two QKD users and achieving per-user SKRs of 55 kbps and 22 kbps over 5.3 km and 12.3 km, respectively. In 2023, X. Wang \textit{et al}. further improved the system repetition rate using a similar GMCS CV-QKD upstream PON configuration show in Fig. \ref{fig:QKD-PON US-CV All}(b)\cite{wang_experimental_2023}, achieving finite-size SKRs of approximately 225 kbps and 175 kbps over 15 km and 25 km, respectively. 

Apart from TDM-based multi-user access, Y. Xu \textit{et al}. from Shanghai Jiao Tong University proposed round-trip electrical-domain frequency division multiplexing (FDM) multi-band CV-QKD upstream PON schemes from 2023 to 2025 \cite{xu_round-trip_2023,xu_integrated_2024,xu_ofdm-based_2025}. In these schemes shown in Fig. \ref{fig:QKD-PON US-CV All}(c-e), a single laser source at the OLT-side Bob is broadcast downstream to multiple ONU-side Alices, which apply user-specific electrical-domain subcarrier modulation and send the modulated optical signals back upstream to the shared Bob, enabling laser-source-free ONU modules and FDM-based multi-user reception in the electrical RF domain. The initial demonstrations supported three ONU-side Alices, achieving average per-user SKRs of approximately 0.7 kbps over 30 km \cite{xu_round-trip_2023} and 0.7 Mbps over 10 km \cite{xu_integrated_2024}. In 2025, the scheme was further extended using electrical-domain OFDM to more tightly allocate RF subcarriers, demonstrating simultaneous four-user upstream transmission with a finite-size SKR of 0.87 Mbps per user over 25 km and indicating the theoretical feasibility of supporting seven users under the Nyquist limit \cite{xu_ofdm-based_2025}.

\subsubsection{QKD in PON Downstream}\label{subsubsec-3.2.2}
A downstream PON network adopts a point-to-multi-point (P2MP) passive optical distribution architecture, corresponding to the OLT-to-ONU direction. In this architecture, quantum signals centrally prepared at the OLT are distributed through a passive optical splitter and broadcast indiscriminately to multiple distributed ONU terminal, while each of the ONUs will selectively receive the corresponding frames from the overall broadcasted data. Table \ref{Table:pon-ds} summarized the DV- and CV-QKD researches conducted in PON downstream with and without the coexistence of classical PON services channels.

\begin{table}[htbp]
\centering
\caption{Performance summary of QKD in PON downstream networks}
\label{Table:pon-ds}
\footnotesize
\setlength{\tabcolsep}{0.8pt}        

\newcolumntype{M}[1]{>{\RaggedRight\arraybackslash}m{#1}}

\begin{tabular}{@{}
M{1.7cm}   
M{2.35cm}   
M{0.9cm}   
M{0.9cm}   
M{1.5cm}   
M{0.8cm}   
M{1.0cm}   
M{0.9cm}   
M{1.1cm}   
M{1.4cm}   
@{}}

\toprule

\shortstack[l]{\textbf{Year}\\\textbf{Ref.}} & 
\shortstack[l]{\textbf{QKD}\\\textbf{Protocol}} & 
\shortstack[l]{\textbf{QKD}\\\textbf{Type}} & 
\shortstack[l]{\textbf{QKD}\\\textbf{User}$^{a}$} & 
\shortstack[l]{\textbf{Coexist-}\\\textbf{ence}} & 
\shortstack[l]{\textbf{PON}\\\textbf{User}} & 
\shortstack[l]{\textbf{Split-}\\\textbf{ter}} & 
\shortstack[l]{\textbf{Max}\\\textbf{Link}\\\textbf{(km)}} & 
\shortstack[l]{\textbf{Link}\\\textbf{Loss}\\\textbf{(dB)}} & 
\shortstack[l]{\textbf{SKR$/$}\\\textbf{User}\\\textbf{(kbps)}} \\ 

\midrule

2018 \cite{sun_experimental_2018} &       
\shortstack[l]{Polarization BB84} &      
DV &                                      
1--1 &                                    
GPON &                                    
2 &                                       
1:4-64$^{b}$ &                          
\shortstack[l]{24} &                      
\shortstack[l]{$\sim$9.0} &            
\shortstack[l]{2.7} \\                     

2021 \cite{wang_practical_2021} &         
\shortstack[l]{Polarization BB84} &       
DV &                                      
1--3 &                                    
\shortstack[l]{10G-EPON} &                
\shortstack[l]{3} &                       
1:64 &                                    
\shortstack[l]{21} &                      
\shortstack[l]{26.5} &                    
\shortstack[l]{2.1} \\                     

2023 \cite{pan_experimental_2023} &       
\shortstack[l]{GMCS} &                    
\shortstack[l]{CV} &                      
\shortstack[l]{1--4} &                    
\shortstack[l]{-} &                       
\shortstack[l]{-} &                       
1:4 &                                     
\shortstack[l]{18} &                      
\shortstack[l]{$\sim$12.0} &              
\shortstack[l]{3040} \\                    

2024 \cite{qi_experimental_2024} &        
GMCS &                                    
CV &                                      
1--4 &                                    
\shortstack[l]{-} &                       
\shortstack[l]{-} &                       
1:4 &                                     
\shortstack[l]{10} &                      
\shortstack[l]{$\sim$8} &                 
\shortstack[l]{525} \\                     

2024 \cite{li_experimental_2024} &        
\shortstack[l]{GMCS} &                    
CV &                                      
1--4 &                                    
\shortstack[l]{-} &                       
\shortstack[l]{-} &                       
1:4 &                                     
\shortstack[l]{15} &                      
\shortstack[l]{5.8} &                     
\shortstack[l]{1304} \\                    

2024 \cite{Hajomer_CV_QPON_2024} &                                         
GMCS &                                    
CV &                                      
1--8 &                                    
\shortstack[l]{-} &                       
\shortstack[l]{-} &                       
1:8 &                                     
\shortstack[l]{11} &                      
\shortstack[l]{$\sim$13.8} &              
\shortstack[l]{53.1--549.2} \\             

2025 \cite{zhang_experimental_2025} &    
\shortstack[l]{PS-QAM64} &
CV &                                      
1--2 &                                    
\shortstack[l]{-} &                       
\shortstack[l]{-} &                       
1:4 &                                     
\shortstack[l]{11} &                      
\shortstack[l]{9.1} &                     
\shortstack[l]{0.0146\\bit/channel} \\          

2025 \cite{Pan_QAN_2025} &          
\shortstack[l]{GMCS} &                    
CV &                                      
1--16 &                                   
\shortstack[l]{-} &                       
\shortstack[l]{-} &                       
1:16 &                                    
\shortstack[l]{$\sim$6} &                 
\shortstack[l]{15.1} &                    
\shortstack[l]{2086} \\                                       

{} &               
{} &                                      
{} &                                      
1--4 &                                    
\shortstack[l]{-} &                       
\shortstack[l]{-} &                       
1:2 &                                     
\shortstack[l]{15} &                      
\shortstack[l]{10.9} &                    
\shortstack[l]{12050} \\                   

\bottomrule         
\end{tabular}
\begin{tablenotes}
\footnotesize
\item[a] Number of OLT-Alice to number of ONU-Bob.
\item[b] The exact splitting ratio ranging options are 1:4/8/16/32/64, but positive SKR at the maximum link coverage was reported only for 1:4.
\end{tablenotes}
\end{table}

\begin{figure}[htbp]
\centering
\includegraphics[width=\textwidth]{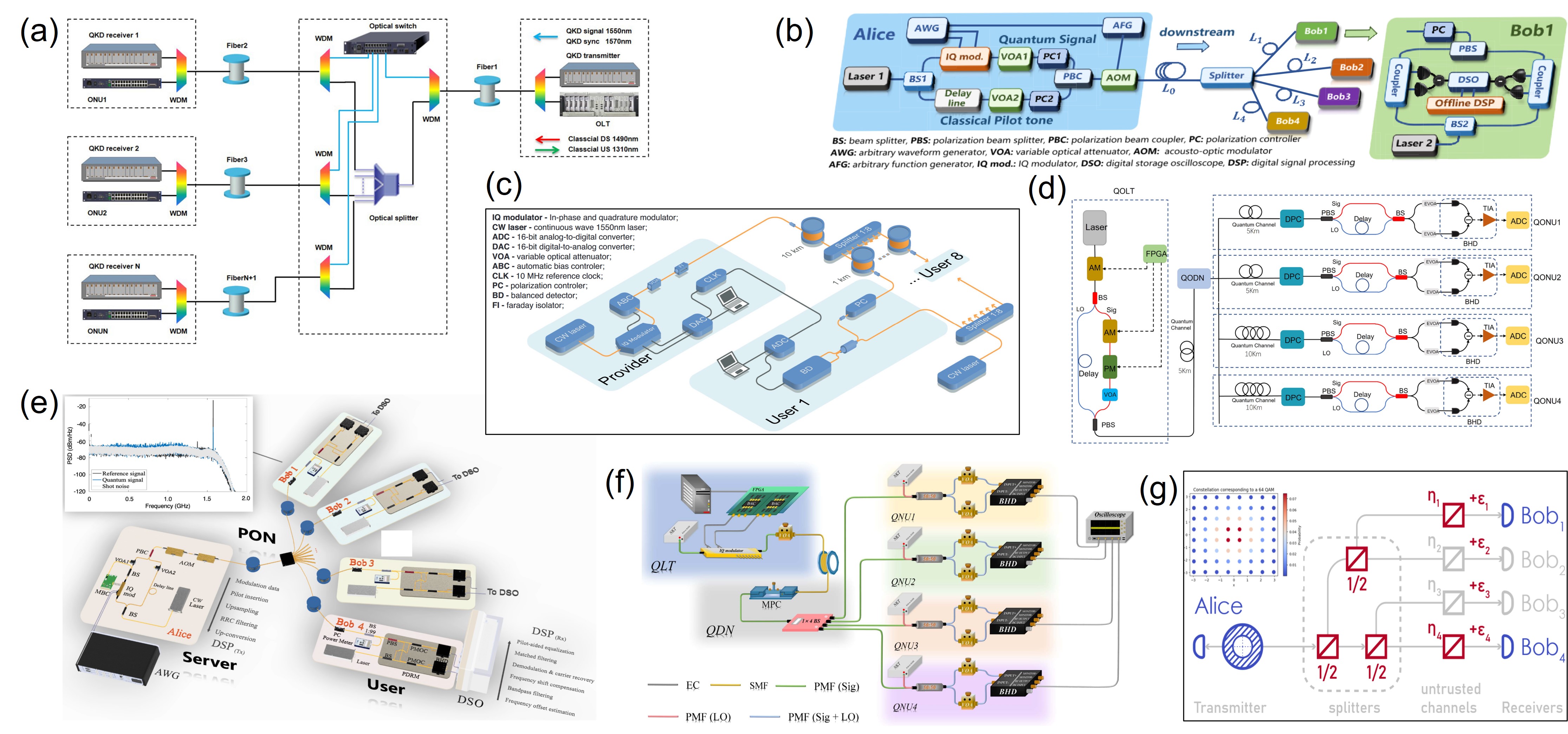}
\caption{Schematic of broadcast DV- and CV-QKD in PON downstream, (a)  one OLT-side Alice to one ONU-side Bob DV-QKD co-transmitted with commercial GPON channels \cite{sun_experimental_2018}; (b) DV-QKD communication link with one OLT-side Alice and three ONU-side Bobs validating three coexistence schemes \cite{wang_practical_2021}; (c) one OLT-side Alice broadcasting to multiple ONU-side Bobs  \cite{Hajomer_CV_QPON_2024}; (d) LLO-based CV-QKD using at multiple receiver terminals \cite{qi_experimental_2024}; (e) one OLT-side Alice and multiple ONU-side Bobs CV-QKD system \cite{Pan_QAN_2025}; (f) LLO-based CV-QKD with FPGA-based high-resolution ADC/DAC \cite{li_experimental_2024}; (g) CV-QKD untrusted and trusted broadcast protocols for PON downstream security concerns \cite{zhang_experimental_2025}.}
\label{fig:QKD-PON DS All}
\end{figure}

\paragraph{DV-QKD in PON Downstream}
Downstream DV-QKD PON coexistence with classical channels was first investigated by W. Sun \textit{et al}. in 2018 using a decoy-state BB84 scheme \cite{sun_experimental_2018}. Fig. \ref{fig:QKD-PON DS All} (a) shows the work demonstrated one OLT-side Alice to one ONU-side Bob QKD transmission coexisting with 1-Gb/s GPON downstream traffic over the same fiber infrastructure. A WDM-assisted bypass structure was introduced to route the quantum signal around the power splitter, thereby avoiding splitter-induced loss, while placing the QKD transmitter at the OLT side helped reduce Raman noise at the receiver. The system achieved an SKR of 4.2 kbps over 22 km with a GPON splitting ratio up to 1:64. In 2021, B. Wang \textit{et al}. from the same group extended this approach to a one-OLT-Alice to three-ONU-Bob downstream DV-QKD PON shown in Fig. \ref{fig:QKD-PON DS All} (b) \cite{wang_practical_2021}. Three coexistence schemes, including single-feeder full coexistence, dual-feeder coexistence, and dual-power-splitter coexistence, were experimentally validated with 10G-EPON traffic over 21 km, achieving an average per-user SKR of 1.5 kbps under approximately 13 dB loss. These bypass-structure schemes mainly demonstrate QKD–PON coexistence with classical services, while mature support for concurrent multi-user quantum access over existing PON infrastructures remains to be further developed.

\paragraph{CV-QKD in PON Downstream}
Compared with DV-QKD studies that targeted the coexistence transmission problem, downstream CV-QKD PON studies have mainly explored broadcast-mode multi-user access with one OLT-side Alice and multiple ONU-side Bobs without co-transmission with classical channels. In 2023, Y. Pan \textit{et al}. first demonstrated a one-to-four downstream broadcast CV-QKD system \cite{pan_experimental_2023}, and later extended the architecture through simulation to one OLT-side Alice serving 16 ONU-side Bobs \cite{Pan_QAN_2025}. This series of work relied on narrow-linewidth CW lasers, a high-bandwidth IQ modulator, high-precision ADC and DAC modules, shot-noise calibration, and DSP equalization to support multi-user CV-QKD operation. In 2024, D. Qi \textit{et al}. further investigated a one-to-four downstream CV-QKD PON using local-local-oscillator (LLO)-based coherent detection at multiple ONU-side Bobs \cite{qi_experimental_2024}, together with a reformulated security model for the broadcast architecture, as shown in Fig. \ref{fig:QKD-PON DS All} (d). Z. Li \textit{et al}. subsequently enhanced this system in Fig. \ref{fig:QKD-PON DS All} (f) with a high-speed Analog-to-Digital converter (ADC) and digital-to-analog converter (DAC) daughter card, a high-gain broadband balanced homodyne detector, and an FPGA-based coherent platform with 10-bit ADC and 12-bit DAC modules \cite{li_experimental_2024}. 

In 2024, A. A. E. Hajomer \textit{et al}. first proposed trusted and untrusted broadcast protocols to address security concerns in downstream broadcast-mode CV-QKD PON architectures \cite{Hajomer_CV_QPON_2024}. From Fig. \ref{fig:QKD-PON DS All} (c), the two trust models impose different costs on key reconciliation and privacy amplification, leading to different achievable SKRs. Based on these protocols, the authors experimentally demonstrated a downstream CV-QKD access network with one OLT-side transmitter and eight receiver-side users. The system employed LLO-based RF heterodyne detection, $<100$-Hz-linewidth CW lasers, high-bandwidth optoelectronic components, and 16-bit DAC/ADC modules, together with refined frequency-offset estimation, polarization tracking, and high-order digital equalization for signal recovery and impairment compensation.

In 2025, R. Zhang \textit{et al}. from the same group further demonstrated the first multi-user CV-QKD system based on probabilistically shaped QAM64 modulation \cite{zhang_experimental_2025}. This work verified the feasibility of a non-GMCS CV-QKD scheme in a downstream access architecture with one OLT-side transmitter and two receiver-side users, shown in Fig. \ref{fig:QKD-PON DS All} (g). Under extremely low signal-to-noise ratio (SNR) conditions, the system improved error-correction performance and showed potential for hardware simplification, reducing the dependence of the OLT-side transmitter on high-performance ADC/DAC conversion and sampling hardware.

\subsubsection{Summary}\label{subsubsec-3.2.3}
Most existing studies on QKD in PONs still rely on discrete optical components or module-level implementations, rather than chip-based QKD encoders, decoders, or highly integrated photonic platforms. CV-QKD demonstrations, although partly benefiting from coherent optical communication modules, still typically require fiber-interconnected modules. \textcolor{black}{Meanwhile, the above reported works have demonstrated transmission from multiple QKD transmitters to a single QKD receiver, as well as from a single QKD transmitter to multiple QKD receivers, reflecting a certain degree of progress toward multi-user network interconnection in PONs. However, these studies still mainly represent preliminary demonstrations of fixed multi-user interconnections, while more network-oriented functionalities, such as link allocation and switching among multiple users, require further investigation.} In addition, many downstream quantum PON schemes require non-negligible modifications to existing PON infrastructures. DV-QKD approaches often introduce additional optical switching, filtering, or bypass structures to mitigate splitter loss and suppress classical-channel crosstalk. CV-QKD approaches are more compatible with the broadcast nature of downstream PONs, but they still rely on narrow-linewidth lasers, high-bandwidth IQ-modulators, high-speed and high-resolution ADC/DAC converters, coherent receivers, and advanced DSP algorithms. Regarding coexistence with classical PON channels, DV-QKD studies have more extensively validated co-fiber transmission with classical PON services and assessed the impact of high-power classical signals on QKD performance. Meanwhile, CV-QKD PON studies have rarely addressed co-fiber coexistence with classical PON traffic, leaving this as an important topic for future investigation.

%% file: my4.1.1_SDN_Control_of_QKD_Nodes.tex

\begin{table}[htbp]
\centering
\caption{Performance summary of SDN-enabled QKD networks}
\label{Table:sdn qkd-node}
\footnotesize
\setlength{\tabcolsep}{2pt}        

\newcolumntype{M}[1]{>{\RaggedRight\arraybackslash}m{#1}}

\begin{tabular}{@{}
M{1.3cm}   
M{2.1cm}   
M{3.9cm}   
M{1.4cm}   
M{1.2cm}   
M{1.2cm}   
M{1.1cm}   
@{}}

\toprule

\multirow{2}{*}{\shortstack{\textbf{Year}\\\textbf{Ref.}}} &
\multirow{2}{*}{\textbf{QKD Types}} & 
\multirow{2}{*}{\shortstack[l]{\textbf{Coexisted}\\ \textbf{Channels}}} & 
\multicolumn{4}{c}{\shortstack[l]{\textbf{SDN-controlled Objects}}}
\\
\cmidrule{4-7} &
&
&
\shortstack[l]{\textbf{QKD}\\ \textbf{Para-}\\ \textbf{meters}}& 
\shortstack[l]{\textbf{Classical}\\ \textbf{Optical}\\ \textbf{Tx$/$Rx}}&
\shortstack[l]{\textbf{Classical}\\ \textbf{Optical}\\ \textbf{Switch}}&
\shortstack[l]{\textbf{KMS$/$}\\ \textbf{Encrypt}\\ \textbf{Devices}} \\

\midrule

2017 \cite{aguado2017SecureNFV} &
\shortstack[l]{DV-QKD} &
$-$ &
$-$ &
$-$ &
\checkmark &
\checkmark
\\[2pt]
\midrule

2018 \cite{ou2018FieldTrialMachine} &
\shortstack[l]{DV-QKD} &
\shortstack[l]{DWDM} &
$-$ &
\checkmark &
\checkmark &
$-$
\\[2pt]
\midrule

2019 \cite{hugues-salas2019MonitoringPhysicalLayer} &
\shortstack[l]{DV-QKD BB84} &
$-$ &
$-$ &
$-$ &
\checkmark &
$-$
\\[2pt]
\midrule

2019 \cite{tessinari2019FieldTrial} &
\shortstack[l]{DV-QKD BB84} &
\shortstack[l]{C-band 4×100 Gb/s, BVTs} &
$-$ &
\checkmark &
\checkmark &
\checkmark
\\[2pt]
\midrule

2019 \cite{aguado2019EngineeringSoftwareDefined} &
\shortstack[l]{CV-QKD} &
\shortstack[l]{C-band 17×100 Gb/s} &
$-$ &
$-$ &
\checkmark &
\checkmark
\\[2pt]
\midrule

2020 \cite{wang2020EndtoEndQuantum} &
\shortstack[l]{DV-QKD} &
\shortstack[l]{WDM} &
$-$ &
\checkmark &
\checkmark &
\checkmark
\\[2pt]
\midrule

2020 \cite{lopez2020DemonstrationSoftware} &
\shortstack[l]{CV-QKD} &
\shortstack[l]{C-band 100 Gb/s, 16×10 Gb/s} &
$-$ &
$-$ &
\checkmark &
\checkmark
\\[2pt]
\midrule

2021 \cite{tessinari2021DemonstrationDynamic} &
\shortstack[l]{DV-QKD} &
$-$ &
$-$ &
$-$ &
$-$ &
\checkmark
\\[2pt]
\midrule

2022 \cite{alia2022DynamicDVQKD} &
\shortstack[l]{DV-QKD BB84} &
\shortstack[l]{C-band 4×100 Gb/s, BVTs} &
$-$ &
\checkmark &
\checkmark &
\checkmark 
\\[2pt]
\midrule

2023 \cite{tessinari2023SoftwareDefinedQuantum} &
\shortstack[l]{$-$} &
$-$ &
$-$ &
$-$ &
\checkmark &
\checkmark
\\[2pt]
\midrule

2024 \cite{martin2024MadQCIHeterogeneous} &
\shortstack[l]{CV- \& DV-QKD} &
\shortstack[l]{C-band Multiple} &
$-$ &
$-$ &
\checkmark &
\checkmark
\\[2pt]
\midrule

2025 \cite{moreolo2025SDNEnabledFlexible} &
\shortstack[l]{CV-QKD GMCS} &
\shortstack[l]{C-band S-BVTs, 10G-XFP} &
\shortstack[l]{Wavelength} &
\checkmark &
$-$ &
$-$
\\[2pt]

\bottomrule         
\end{tabular}
\end{table}

Software-defined networking (SDN) has become a key paradigm in modern telecommunication networks, providing flexible, programmable, and service-oriented network control. In contrast to conventional distributed control architectures, SDN introduces a logically centralized controller that can dynamically allocate and reconfigure virtualized network resources to support heterogeneous services with isolation, elasticity, and on-demand provisioning. Through standardized protocols and open interfaces, SDN also facilitates the introduction of emerging devices, services, and technologies into existing network infrastructures. This capability is becoming increasingly relevant as telecommunication networks evolve to support AI-driven traffic growth, dynamic service demands, and more stringent security requirements. In this context, exploiting SDN to incorporate QKD into the control-layer functions of optical networks has become an important direction toward practical classical–quantum network convergence.

Compared with the extensive studies on the physical-layer deployment of QKD in optical networks, research on the control-layer incorporation, abstraction, and orchestration of QKD remains relatively less mature. Table \ref{Table:sdn qkd-node} summarized these representative research works conducted in optical networks, where SDN controls the network nodes that contains QKD modules, and facilitate the QKD network functions. 

\begin{figure}[htbp]
\centering
\includegraphics[width=\textwidth]{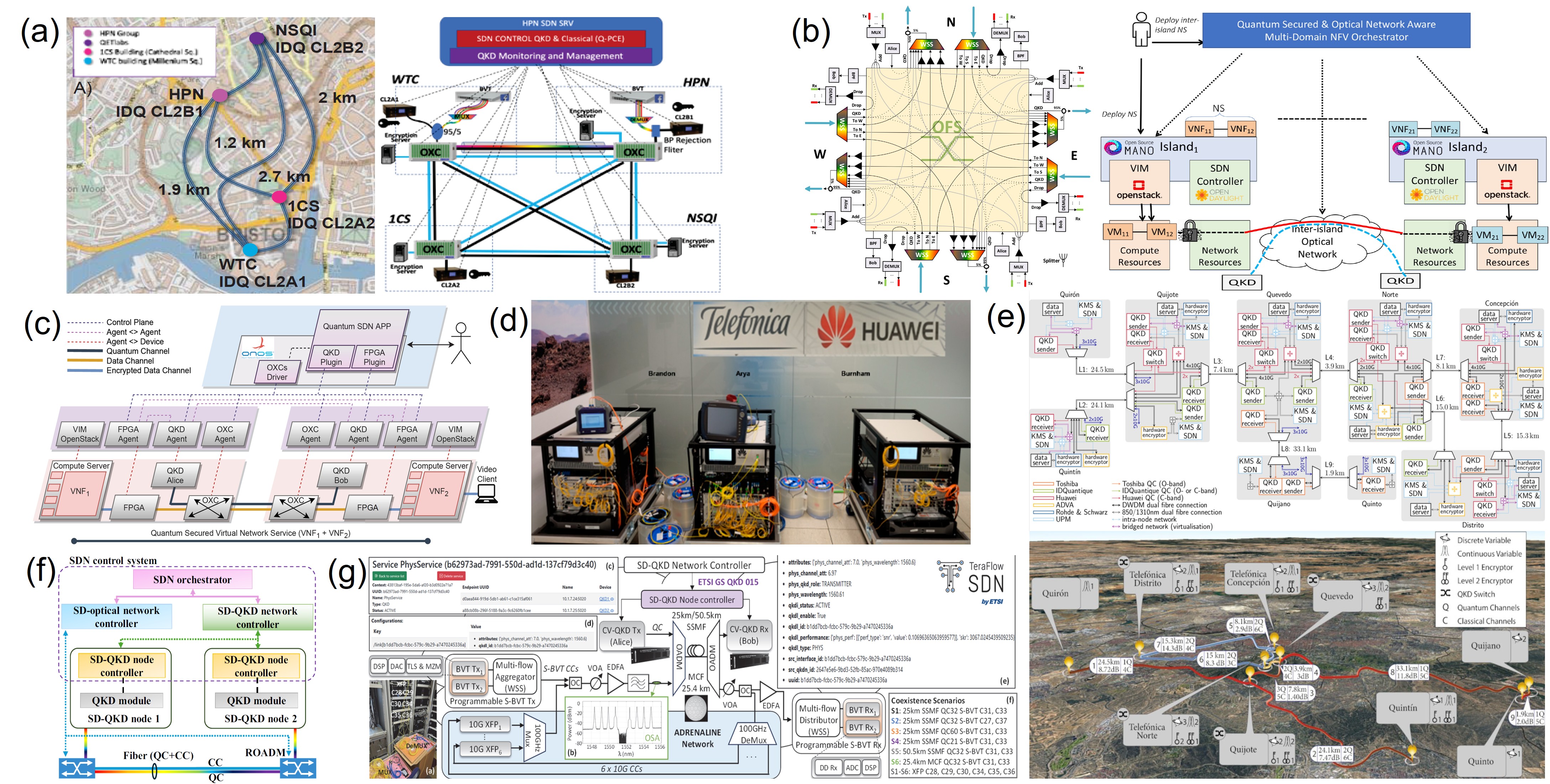}
\caption{Summary of control-layer integration of QKD into optical networks: (a) first field-trial of an SDN-controlled fully-meshed DV-QKD metro network with reconfigurations \cite{tessinari2019FieldTrial}; (b) SDN-controlled quantum-secured cross-domain orchestration with SDN-controlled q-ROADM structure \cite{wang2020EndtoEndQuantum}; (c) SDN agents development and standardized QKD control interface \cite{tessinari2021DemonstrationDynamic}\; (d) first SDN-enabled CV-QKD network architecture into production-level \cite{aguado2019EngineeringSoftwareDefined}; (e) SDN-enabled heterogeneous network (MadQCI) for multi-vendor multi-technology QKD control \cite{martin2024MadQCIHeterogeneous}; (f) physical-layer parameters for SDN \cite{iqbal2025SDNenabledCVQKD}; (g) integration TeraFlowSDN controller with CV-QKD system and classical S-BVT \cite{moreolo2025SDNEnabledFlexible}.}
\label{fig:SDN_QKD All}
\end{figure}

In 2019, R. S. Tessinari \textit{et al}. demonstrated the first field-trial of an SDN-controlled, fully-meshed dynamic DV-QKD metro network across four optical nodes in Bristol, UK \cite{tessinari2019FieldTrial}. Each optical cross-connect switch node was equipped with a commercial BB84 DV-QKD terminal and a low-loss fiber optical switch, enabling any-to-any quantum-channel connectivity, as shown in Fig. \ref{fig:SDN_QKD All}(a). The coexistence of QKD channels with $4\times100$-Gb/s classical service channels was also validated. The SDN controller coordinated optical switches, QKD terminal ports, and encryption/application servers to perform QKD-aware path computation, quantum-secured channel establishment, service encryption, and quantum-channel rerouting under link failures or Denial-of-Service attacks. In 2020, R. Wang \textit{et al}. from the same group extended SDN-controlled QKD networking toward end-to-end quantum-secured cross-domain 5G service orchestration \cite{wang2020EndtoEndQuantum}. Fig. \ref{fig:SDN_QKD All}(b) shows an SDN-controlled quantum ROADM (q-ROADM), composed of optical wavelength-selective switches and optical fiber switches, was used for wavelength assignment and port mapping, enabling co-routing of quantum and classical channels over shared fiber links and supporting quantum-aware key exchange between selected domains. In 2022, O. Alia \textit{et al}. further advanced this line of work by demonstrating a trusted-node-free metro-network configuration supporting the coexistence of DV-QKD and $4\times100$-Gb/s polarization-multiplexed quadrature phase-shift keying (PM-QPSK) channels across four optical nodes \cite{alia2022DynamicDVQKD}, with intelligent coordination and dynamic scheduling of quantum and classical channels.

Notably, across these works, the SDN controller mainly provided network-level orchestration, optical-path reconfiguration, QKD-resource coordination, and service-level security management. These functions were largely realized by controlling conventional optical-network elements, such as optical switches, wavelength-selective switches, and ROADMs, together with the development of higher-layer key-management and encryption services. However, the SDN controller was not extended to directly control the internal functions of the QKD modules, such as quantum encoding, decoding, detection, or protocol-level operations. This limits its capability to support deeper integration of QKD modules into the classical optical network control plane, and consequently constrains the extent to which joint classical–QKD network optimization and performance enhancement can be achieved. Therefore, the following works intended to address the above problem by starting to extend a SDN agent within the SDN controller for the future potentially interfacing and control the possible QKD modules. 

To address this limitation, subsequent studies have started to develop SDN agents and standardized QKD control interfaces at the optical node, aiming to provide a potential pathway for future SDN controllers to interface with, monitor, and coordinate QKD modules more directly through standardized management protocols. In 2021, R. S. Tessinari \textit{et al}. proposed an SDN-enabled QKD-node architecture in which SDN controllers and agents were implemented as secure application entities within QKD nodes \cite{tessinari2021DemonstrationDynamic}. Based on standardized ETSI QKD interfaces and NETCONF/RESTCONF protocols, the SDN agents enabled the monitoring and management of QKD nodes, key management system (KMS) functions, and optical switching resources. The architecture was experimentally demonstrated in a four-node SDN quantum network with continuous monitoring of network-wide SKR and QBER, as shown in Fig. \ref{fig:SDN_QKD All}(c). In 2023, the author further developed an SDN-QKD integration architecture in which the SDN controller and agents were designed as secure application entities compliant with the latest ETSI standards \cite{tessinari2023SoftwareDefinedQuantum}. Based on this architecture, partial encryption of text messages was introduced to reduce QKD-key consumption and achieved up to 72.7\% savings in key material, helping to mitigate key-material starvation in long-distance and low-SKR QKD scenarios.

In 2019, A. Aguado \textit{et al}. initially proposed and experimentally validated a software-defined CV-QKD network architecture for integrating quantum and classical communications into a single production-level telecommunication infrastructure \cite{aguado2019EngineeringSoftwareDefined}, as shown in Fig. \ref{fig:SDN_QKD All}(d). By introducing an SDN-compatible QKD-node abstraction that hides the complexity of the underlying QKD hardware, the scheme enabled network-level management and optimization of QKD nodes, links, key resources, applications, and quantum/classical coexistence. In 2020, D. R. Lopez \textit{et al}. further validated this architecture in a real-world operator production environment, where it was deployed and continuously operated for three months \cite{lopez2020DemonstrationSoftware}. The experiment demonstrated the co-propagation of a CV-QKD channel with one 100-Gb/s and sixteen 10-Gb/s classical optical channels over the same fiber infrastructure, under centralized SDN control with logically integrated QKD agents for optical-path switching and key scheduling. 

In 2024, V. Martin \textit{et al}. presented, for the first time, a heterogeneous and scalable SDN-QKD network (MadQCI) in Madrid, Spain, targeting to integrates QKD into existing commercial optical networks using disaggregated components, ETSI-standard interfaces, and SDN-based control \cite{martin2024MadQCIHeterogeneous}. As shown in Fig. \ref{fig:SDN_QKD All}(e), the network includes 28 multi-vendor multi-technology QKD modules, covering both DV-QKD and CV-QKD technologies, deployed across 9 production sites and 2 network domains. Quantum and classical signals share the same fiber infrastructure with commercial traffic, while SDN-controlled optical switching enables flexible sender–receiver pairing and increases the number of possible direct quantum links. The architecture also supports key management, key forwarding, multi-domain border-node operation, quantum random number generation service integration, and encryption at open systems interconnection layers-1,-2 and -3. By operating continuously over several years and supporting realistic use cases, this work demonstrates a practical blueprint for scalable, multi-vendor, and service-oriented QKD deployment in future quantum-safe telecommunication networks.

In parallel, M. S. Moreolo \textit{et al}. and M. Iqbal \textit{et al}. explored the potential of CV-QKD in future 6G optical networks, focused on the CV-QKD compatibility with classical optical channels, SDN-based coordinated control, management architecture, and network resource sharing strategies. In 2024, M. S. Moreolo \textit{et al}. first conducted a simulation study\cite{moreolo2024ContinuousVariableQuantum} discussing dynamic configuration of QKD wavelength and power of classical channels to feasibly optimize spectral resource allocation to avoid cross-talks, and the sustainable integration of QKD into 6G networks. In 2025, M. Iqbal \textit{et al}. also conducted a simulation study to  provided a detailed physical-layer study of CV-QKD/classical-channel coexistence in DWDM systems \cite{iqbal2025SDNenabledCVQKD}, identifying the key parameters that should be exposed to SDN control, as shown in Fig. \ref{fig:SDN_QKD All}(f). Building on these insights, M. S. Moreolo \textit{et al}. conducted an experimental validation, completed the first standardized integration of an open-source TeraFlowSDN controller with a commercial CV-QKD system as well as a programmable classical optical sliceable transceivers (S-BVT), featuring the coexistence of CV-QKD with S-BVT and 10G XFP modules, as shown in Fig. \ref{fig:SDN_QKD All}(g). This work enables SDN-enabled reconfiguration of parameters such as the wavelength and attenuation of the quantum channel by controller in the laser sources for QKD, as well as the wavelength and power of classical channels in standard single-mode fiber and multi-core fiber, respectively \cite{moreolo2025SDNEnabledFlexible,Moreolo:26}. 

In summary, in most existing studies, QKD is accommodated in the network indirectly through SDN control of conventional optical-network elements. For instance, an SDN controller may configure the wavelength of classical optical transmitters and receivers to reserve spectral resources for QKD channels, or control optical switches and ROADMs to enable QKD-aware routing, path reservation, and quantum/classical channel co-propagation. These approaches have provided valuable demonstrations of QKD-aware network operation; however, the control plane mainly interacts with classical optical-network components, while the QKD modules themselves are typically treated as external or weakly programmable key-generation resources. Only a few recent works have begun to explore this direction, for example by enabling SDN-based configuration of selected QKD-module parameters such as the operating wavelength of a CV-QKD system. 

A deeper level of SDN interaction with QKD modules could provide a stronger foundation for joint classical–quantum network optimization. If QKD-specific parameters, operational states, and configurable functions can be properly abstracted and exposed to the control plane through standardized interfaces, SDN could coordinate QKD resources and classical optical resources in a more unified manner. This would enable more effective wavelength allocation, route planning, coexistence management, key-resource scheduling, and service-level optimization. Therefore, moving from QKD-aware control of classical optical-network elements toward standardized control of QKD modules remains a promising research direction for future classical–quantum optical networks.

%% file: my5_Discussion_and_Conclusion.tex
The rapid development of integrated photonics has established a clear pathway toward scalable QKD deployment. While early studies mainly focused on demonstrating individual integrated components, recent efforts have increasingly shifted toward system-level implementation, field deployment, compatibility with existing optical infrastructures, and coexistence with classical channels over shared fiber links. Accordingly, increasing attention is being directed toward how different integration strategies can meet the requirements of practical deployment, rather than merely demonstrating the on-chip integration of key QKD functionalities. Meanwhile, photonic integration also introduces hardware-specific security concerns, such as thermal crosstalk, modulation nonidealities, optical leakage, and chip-level side channels. Developing security models that explicitly account for these integrated-hardware effects therefore requires further systematic investigation.

Beyond device-level demonstrations, network-level validation of integrated QKD remain limited but is emerging as a necessary research step. Such studies represent a critical intermediate stage in QKD miniaturization and productization, as they can provide feedback for optimizing chip design, device packaging, and system-level performance. Further progress is also expected to extend integrated QKD toward higher-layer network functions, with emphasis on how QKD can support service-level security, satisfy quality of service (QoS) requirements, and enhance overall optical-network protection under realistic CAPEX/OPEX constraints.

Meanwhile, the relative positioning of DV-QKD and CV-QKD is still being actively discussed from both technical and deployment perspectives. DV-QKD is more mature in terms of photonic integration and field validation, whereas CV-QKD is advancing rapidly due to its compatibility with coherent optical communication technologies, devices, and platforms. These two paradigms may ultimately be complementary, with their adoption depending on transmission and security requirements, network architecture, deployment constraints, and CAPEX/OPEX considerations. Application-oriented evaluation frameworks under realistic operating conditions are therefore needed to guide future QKD deployment.

This review has surveyed the detailed evolution of integrated QKD across both DV-QKD and CV-QKD paradigms, covering integrated transmitters and receivers, representative photonic material platforms, field-deployed demonstrations, quantum-classical coexisted communications, and the incorporation of QKD into the network control plane. Looking ahead, advances in heterogeneous integration, photonic–electronic co-integration, advanced packaging, and network interoperability are expected to accelerate the maturation of integrated QKD technologies. As research progresses from individual devices toward complete systems and network-level deployment, integrated photonics     will play an increasingly important role in enabling scalable, cost-effective, and practical quantum-secure optical communication networks. The continued convergence of quantum and classical photonic technologies may ultimately establish integrated QKD as a key enabling technology for future secure optical networks.